\documentclass[aps,prl,twocolumn,superscriptaddress,nofootinbib]{revtex4-2}
\usepackage{amsmath,amssymb,amsthm,xcolor,hyperref,cleveref}
\newcommand{\Ftwo}{\mathbb F_2}
\newcommand{\proofdeferred}{\begin{proof}See Sec.~\ref{sec:deferred}.\end{proof}}%

\definecolor{unreviewed}{RGB}{110,60,150}%
\newcommand{\dr}[1]{#1}
\newcommand{\sm}[1]{#1}%
\newtheorem{theorem}{Theorem}
\usepackage{graphicx}
\usepackage{tikz}%
\usetikzlibrary{backgrounds,decorations.pathreplacing,arrows.meta,positioning}%

\newcommand{\Stay}{\mathsf{Stay}}
\newcommand{\Grow}{\mathsf{Grow}}
\usepackage{enumitem}
\usepackage{aliascnt}%
\newaliascnt{lemma}{theorem}\newtheorem{lemma}[lemma]{Lemma}\aliascntresetthe{lemma}
\newaliascnt{proposition}{theorem}\newtheorem{proposition}[proposition]{Proposition}\aliascntresetthe{proposition}
\newaliascnt{corollary}{theorem}\newtheorem{corollary}[corollary]{Corollary}\aliascntresetthe{corollary}
\theoremstyle{definition}
\newaliascnt{definition}{theorem}\newtheorem{definition}[definition]{Definition}\aliascntresetthe{definition}
\newaliascnt{remark}{theorem}\newtheorem{remark}[remark]{Remark}\aliascntresetthe{remark}
\crefname{lemma}{Lemma}{Lemmas}\crefname{proposition}{Proposition}{Propositions}
\crefname{corollary}{Corollary}{Corollaries}\crefname{definition}{Definition}{Definitions}
\crefname{remark}{Remark}{Remarks}

\NewCommandCopy{\vcite}{\cite}

\begin{document}

\title{In situ cultivation in high-rate processor codes via quotients}
\author{Gideon Lee}
\affiliation{Pritzker School of Molecular Engineering, University of Chicago}
\date{\today}

\begin{abstract}
Processors built on high-rate quantum low-density parity-check codes typically require magic states transferred from a separate magic state factory. In this work, we instead cultivate a magic state in a small code and grow it in place into any odd-degree lift of that code. Growth into a larger code can lower the fault distance in general. We give an explicit protocol and prove that growing along a lift does not. A processor code can therefore prepare its own magic states whenever one of its
quotients supports cultivation. This gives a general recipe for checking when a processor code is cultivatable, and searching for cultivatable codes otherwise. As an instance of delivery into a processor code, we directly cultivate a
magic state into the Gross code, which we validate via the full non-Clifford simulation. We give further examples in mitten codes and
two-block codes.
\end{abstract}

\maketitle

\paragraph*{Introduction --} Non-Clifford gates dominate the cost of many proposed fault-tolerant architectures
\vcite{Bravyi_PRA_2005_magic_states} \vcite{Fowler_PRA_2012_surface_codes,Gidney_Quantum_2021_rsa_8_hours,Lee_PRXQ_2021_thc,Beverland_arXiv_2022_practical_advantage,Gidney_arXiv_2025_rsa_million,Zhou_ISCA_2025_transversal_atoms,Yang_arXiv_2026_rascql,Cain_arXiv_2026_shor_10000,Webster_arXiv_2026_pinnacle}.  Surface code based
architectures may use the surface code for both the processor and source of magic via cultivation \vcite{Gidney_arXiv_2024_cultivation,Sahay_PRXQ_2026_fold_cultivation}\sm{ }\vcite{Vaknin_arXiv_2025_surface_cultivation,Claes_arXiv_2025_twoqubit,Chen_arXiv_2025_rp2,Hirano_arXiv_2025_latsurg,Liao_arXiv_2026_escapehw}, which has been demonstrated experimentally~\vcite{Rosenfeld_arXiv_2025_cultexp}.  Conversely,
the typical high-rate architecture assumes separate processor codes and sources of magic states~\vcite{Yoder_arXiv_2025_tour_de_gross,Stein_arXiv_2024_heterogeneous}.
The reason for this is that processor codes and magic-state sources typically require different
things: the former looks for high rate and distance, ease of surgery and the like, whereas the latter simply looks
for an efficient way to prepare magic states. Both these things seem to be rare properties, and as a
result one usually fills the two roles with different codes. In this paradigm, a transfer procedure between magic state factory and processor code is needed, and it can dominate the process.  For chip-based
architectures, this is an inter-module transfer through long-range couplers between chips \vcite{Yoder_arXiv_2025_tour_de_gross}.  Even for movement-based architectures, adapters between codes are
costly~\vcite{Yoder_arXiv_2025_tour_de_gross,Stein_arXiv_2024_heterogeneous}\sm{,} and may cost comparable or more spacetime volume than even the preparation of the magic state~\vcite{Yoder_arXiv_2025_tour_de_gross}.

The central claim of this work is that this separation need not exist: many processor codes already
contain magic within them, in the form of quotients in which magic states can be cultivated. Furthermore, containment of magic is an easily searchable criterion, and cultivators are not confined to surface and color codes. Many potential processor codes, including the Gross code, have quotients in which magic states can be cultivated. This suggests that cultivation can be as much a design criterion for a processor code as more traditional desiderata. Of course, containing magic is not enough. One also needs an explicit protocol that grows these magic states while preserving fault distance. Moving a magic state into a larger code is where cultivation protocols can lose fault distance: certain unitary transformations fail to preserve it, and growth between checks need extra rounds to keep it (see e.g.\ Refs.~\vcite{Gidney_arXiv_2024_cultivation, Sahay_PRXQ_2026_fold_cultivation} for further discussion). In this work we provide such a protocol, and prove that it preserves fault distance when performed along a lift. 

\bigskip

\paragraph*{Lifts -- } Let $C$ be a CSS code with check matrices $H_X$ and $H_Z$. The familiar Tanner graph has vertices associated with checks and qubits, and an edge wherever a check acts on a qubit \vcite{Tanner_IEEEIT_1981_recursive}. More generally, we can instead associate a \textit{Tanner multigraph} $\widehat T$ with $C$ \vcite{Thorpe_IPN_2003_protographs,Hirasaki_arXiv_2026_lifting_lp}. This has the same vertices, but allows for parallel edges, with a check acting on a qubit when they are joined by an odd number of edges. Accordingly $H_X$ and $H_Z$ are then the parities of the biadjacency matrix of the Tanner multigraph. We define a lift in the usual sense of a graph cover \vcite{Gross_DiscreteMath_1977_graph_coverings,Guemard_IEEEIT_2025_lifts_css}. A \textit{lift} of $C$ of degree $h$ is an $h$-sheeted cover of a Tanner multigraph of $C$, i.e.\ we replace each vertex with a fiber of $h$ vertices, and every edge by $h$ edges that join the fibers along some permutation matrix. We call each index of a fiber a \textit{sheet}. The lifted code is $\widetilde{C}$, with $h$ copies of the qubits and checks of $C$ corresponding to the fibers, and check matrices given by the parities of the lifted multigraph. The special case where $\widehat T$ is the Tanner graph itself is a \textit{strict} lift, in which case the lifted and unlifted code have the same check weight. 

\suppressfloats[t]%
\begin{table}[t]
\caption{Cultivating one magic state at physical error rate $10^{-3}$: the cultivation code and the escape code, the distance $d$ of the former, the logical error per delivered state, and the expected spacetime volume per
delivered state in active qubits times gate steps, with convention taken from Ref.~\vcite{Sahay_PRXQ_2026_fold_cultivation}. The rows of Ref.~\vcite{Gidney_arXiv_2024_cultivation} are as
re-costed in Ref.~\vcite{Sahay_PRXQ_2026_fold_cultivation}, Fig.~2(b).
$^{b}$Clifford proxy of the check. $^{c}$The full non-Clifford circuit. For both, the $95\%$ interval is shown shown. Note rows $b$ and $c$ use different postselection rules. $^{a}$The Clifford-proxy fault distance of these circuits is 4 \vcite{Sahay_PRXQ_2026_fold_cultivation,Hetenyi_PRL_2026_cultivation_gauging}, as is ours.}
\label{tab:numerics}
\small
\setlength{\tabcolsep}{1.8pt}
\begin{tabular}{lcccc}
\hline
& code & $d$ & error & volume \\
\hline
Ref.~\vcite{Gidney_arXiv_2024_cultivation} & $[[7,1,3]]\!\to\!$ surface & 3 & $2\times10^{-6}$ & $5.5\times10^{4}$ \\
Ref.~\vcite{Sahay_PRXQ_2026_fold_cultivation} & $[[13,1,3]]\!\to\!$ surface & 3 & $2\times10^{-6}$ & $5.7\times10^{3}$ \\
This work$^{b}$ & $[[48,8,4]]\!\to\!$ Gross & 4 & $7.6^{+5.0}_{-2.2}\times10^{-7}$ & \dr{$2.6\times10^{4}$} \\
\dr{This work$^{c}$} & \dr{$[[48,8,4]]\!\to\!$ Gross} & \dr{4} & \dr{$1.1^{+1.3}_{-0.7}\times10^{-6}$} & \dr{$2.8\times10^{4}$} \\
Ref.~\vcite{Gidney_arXiv_2024_cultivation} & $[[19,1,5]]\!\to\!$ surface & $5^{a}$ & $1\times10^{-9}$ & $4.2\times10^{5}$ \\
Ref.~\vcite{Sahay_PRXQ_2026_fold_cultivation} & $[[41,1,5]]\!\to\!$ surface & $5^{a}$ & $1\times10^{-9}$ & $3.6\times10^{4}$ \\
\hline
\end{tabular}
\end{table}

\medskip

Of course, not every lift is a valid code, as the lifted checks are not guaranteed to commute. Most lifted constructions impose some kind of condition to ensure validity \vcite{Panteleev_STOC_2022_good_codes,Breuckmann_IEEEIT_2021_balanced_product,Guemard_IEEEIT_2025_lifts_css,Symons_arXiv_2025_bb_covering_graphs,Okada_arXiv_2026_pair_partition,Hirasaki_arXiv_2026_lifting_lp}, from the orthogonality conditions of Ref.~\vcite{Kasai_arXiv_2026_orthogonality_barrier} to the more primitive selection of left and right group algebra elements for two-block codes \vcite{Lin_PRA_2024_2bga}. We keep the treatment of lifts to the minimum needed for our results. A systematic account, including frameworks for obtaining and classifying valid lifts via topological complexes, will appear in the companion paper \vcite{Lee_inprep_lift_everything}. In this work, we will assume a valid lift throughout, as \Cref{thm:growth} requires. An important fact about lifts is that they induce two maps, the \textit{copy} map $\tau$ and the \textit{sum} map $\pi$. Associating the vertices of the base and lifted graphs with vectors over $\mathbb F_2$, the copy map copies a vector on the base graph to every element of each fiber, whereas the sum map sums a vector on the lifted graph over every element of the fiber. The copy and sum maps commute with the check matrices, $\widetilde{H} \tau = \tau H$ and $\pi \widetilde{H} = H \pi$ for $H = H_X, H_Z$, with $\pi \tau = h I$, so that $\omega(\tau x, \tau z) = h\, \omega( x, z )$ over $\mathbb{F}_2$ for the symplectic product of an $X$-type and $Z$-type operator. This immediately implies that when $h$ is odd, the copy $\tau L$ of a logical operator $L$ of $C$ is a logical operator of $\widetilde{C}$. In other words, the lift inherits the logical qubits of $C$ \vcite{SM}. Note that this observation has been independently made for many different classes of codes, all of which may be regarded as graph covers \vcite{Symons_arXiv_2025_bb_covering_graphs,Yang_arXiv_2026_gala,Hirasaki_arXiv_2026_lifting_lp,Guemard_arXiv_2025_moderate_length_lifts,Li_arXiv_2026_cohomological_invariants,Li_arXiv_2026_almost_good_nonclifford}.

\medskip

\begin{figure}[t]
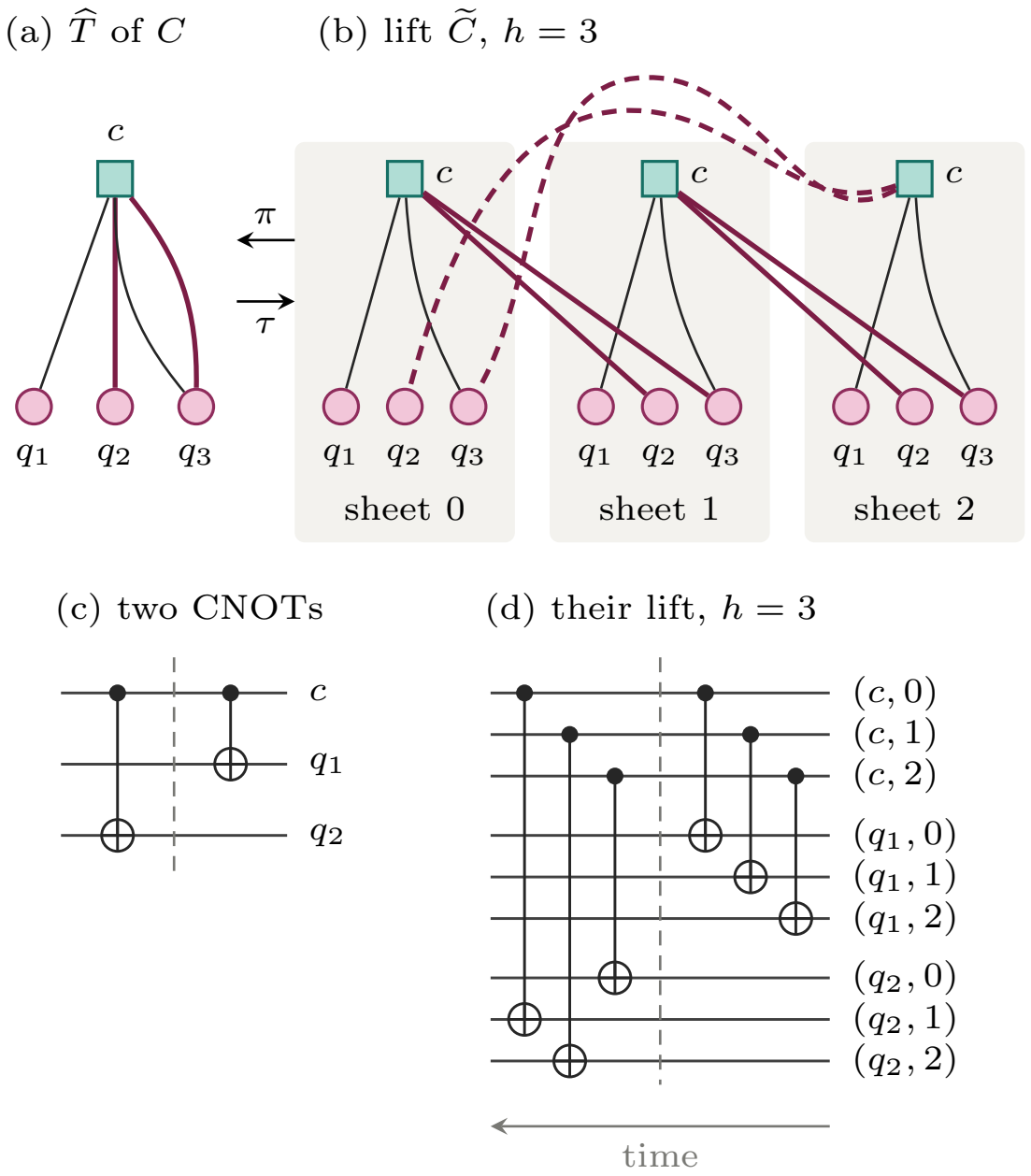

\centering
\input{figures/fig_style}%
\begin{tikzpicture}[x=0.82cm,y=-0.62cm,
  wrap/.style={fig twist,densely dashed},
  panel/.style={fill=figBand,draw=none,rounded corners=2pt}]
  \node[fig tag] at (-0.4,-1.7) {(a) $\widehat T$ of $C$};
  \node[fig chkX] (c) at (0.7,0) {};
  \node[fig lbl,anchor=south] at (0.7,-0.25) {$c$};
  \foreach \j/\x in {1/0,2/0.7,3/1.4} {
    \node[fig qubit] (q\j) at (\x,2.6) {};
    \node[fig lbl,anchor=north] at (\x,2.85) {$q_\j$};
  }
  \draw[fig edge] (c) -- (q1);
  \draw[fig twist] (c) -- (q2);
  \draw[fig edge] (c) to[bend right=20] (q3);
  \draw[fig twist] (c) to[bend left=20] (q3);
  \node[fig tag] at (2.3,-1.7) {(b) lift $\widetilde C$, $h=3$};
  \begin{scope}[on background layer]
    \foreach \x in {3.2,5.4,7.6} \fill[panel] (\x-0.95,-0.42) rectangle (\x+0.95,4.15);
  \end{scope}
  \foreach \a/\x in {0/3.2,1/5.4,2/7.6} {
    \node[fig chkX] (C\a) at (\x,0) {};
    \node[fig qubit] (A\a) at (\x-0.55,2.6) {};
    \node[fig qubit] (B\a) at (\x,2.6) {};
    \node[fig qubit] (D\a) at (\x+0.55,2.6) {};
    \node[fig lbl,anchor=north] at (\x-0.55,2.85) {$q_1$};
    \node[fig lbl,anchor=north] at (\x,2.85) {$q_2$};
    \node[fig lbl,anchor=north] at (\x+0.55,2.85) {$q_3$};
    \node[fig lbl,anchor=west] at (\x+0.12,-0.05) {$c$};
    \node[fig lbl] at (\x,3.75) {sheet $\a$};
    \draw[fig edge] (C\a) -- (A\a);
    \draw[fig edge] (C\a) to[bend right=12] (D\a);
  }
  \draw[fig twist] (C0) -- (B1);  \draw[fig twist] (C0) -- (D1);
  \draw[fig twist] (C1) -- (B2);  \draw[fig twist] (C1) -- (D2);
  \draw[wrap] (C2) to[out=-160,in=-10] (5.4,-0.75) to[out=170,in=75] (B0);
  \draw[wrap] (C2) to[out=-150,in=-5] (5.4,-1.15) to[out=175,in=60] (D0);
  \draw[->,>=stealth,line width=0.5pt] (2.25,0.7) -- node[fig lbl,above] {$\pi$} (1.75,0.7);
  \draw[->,>=stealth,line width=0.5pt] (1.75,1.4) -- node[fig lbl,below] {$\tau$} (2.25,1.4);
\end{tikzpicture}

\vspace{6pt}
\input{figures/fig_style}%
\begin{tikzpicture}[x=0.8cm,y=-0.42cm,
  lane/.style={black!75,line width=0.55pt},
  sep/.style={figMute,densely dashed,line width=0.5pt}]
  \newcommand{\cnot}[5]{%
    \draw[#4,line width=#5] (#1,#2) -- (#1,#3);
    \fill[#4] (#1,#2) circle (1.7pt);
    \draw[#4,line width=#5] (#1,#3) circle (3.2pt);
    \draw[#4,line width=#5] (#1,#3) ++(-3.2pt,0) -- ++(6.4pt,0);
    \draw[#4,line width=#5] (#1,#3) ++(0,-3.2pt) -- ++(0,6.4pt);}
  \node[fig tag] at (-0.2,-1.4) {(c) two CNOTs};
  \foreach \n/\y in {c/0,q_1/1.2,q_2/2.4} {
    \draw[lane] (0,\y) -- (2,\y);
    \node[fig lbl,anchor=west] at (2.05,\y) {$\n$};
  }
  \draw[sep] (1.0,-0.6) -- (1.0,3.0);
  \cnot{1.5}{0}{1.2}{black!85}{0.55pt}%
  \cnot{0.5}{0}{2.4}{black!85}{0.55pt}%
  \node[fig tag] at (3.6,-1.4) {(d) their lift, $h=3$};
  \foreach \a in {0,1,2} {
    \draw[lane] (3.8,0.7*\a) -- (6.8,0.7*\a);
    \node[fig lbl,anchor=west] at (6.85,0.7*\a) {$(c,\a)$};
    \draw[lane] (3.8,2.4+0.7*\a) -- (6.8,2.4+0.7*\a);
    \node[fig lbl,anchor=west] at (6.85,2.4+0.7*\a) {$(q_1,\a)$};
    \draw[lane] (3.8,4.8+0.7*\a) -- (6.8,4.8+0.7*\a);
    \node[fig lbl,anchor=west] at (6.85,4.8+0.7*\a) {$(q_2,\a)$};
  }
  \draw[sep] (5.3,-0.6) -- (5.3,6.6);
  \cnot{5.7}{0}{2.4}{black!85}{0.55pt}
  \cnot{6.1}{0.7}{3.1}{black!85}{0.55pt}
  \cnot{6.5}{1.4}{3.8}{black!85}{0.55pt}
  \cnot{4.1}{0}{5.5}{black!85}{0.55pt}
  \cnot{4.5}{0.7}{6.2}{black!85}{0.55pt}
  \cnot{4.9}{1.4}{4.8}{black!85}{0.55pt}
  \draw[fig time] (6.8,7.3) -- (3.8,7.3) node[midway,below,fig lbl,figMute] {time};
\end{tikzpicture}
\caption{Lifting a code and its circuit.  (a) A check $c$ of $C$ in a Tanner multigraph $\widehat T$. The two
parallel edges to $q_3$ cancel, so $c$ acts on $q_1$ and $q_2$ only.  (b) A lift of degree $h=3$, drawn as three
copies of the base, one per sheet: every vertex becomes a fiber of three copies, thin black edges stay on their sheet, and
thick red edges join sheet $a$ to sheet $a+1 \bmod 3$ (dashed: from sheet 2 back to sheet 0).  The two edges over
$c$--$q_3$ now land on different copies, so each copy of $c$ also acts on two copies of $q_3$. The lift is not strict. Summing over fibers ($\pi$) and copying to every sheet ($\tau$) relate the two codes.  (c) Two CNOTs of a schedule of
$C$, in two layers separated by the dashed line, on the edges $c$--$q_1$ and $c$--$q_2$.  (d) Each
lifts to a layer of $h$ CNOTs along the same permutation as its edge.  Time flows right to left.}
\label{fig:lift}
\end{figure}

\bigskip

\paragraph*{Lifted syndrome extraction -- } For the claims of this work we must not only lift codes but also syndrome extraction circuits. A round of syndrome extraction of $C$ is simply some Clifford circuit, and may include ancillas for measuring checks as well as flag qubits. In any case, we may lift it by replacing every qubit, as well as preparation, measurement, and single-qubit gate, by a fiber of $h$ copies. The two-qubit gates can be treated as edges, which are then lifted via a permutation matrix, as before, with $h$ copies of the gates connected via the permutation (\Cref{fig:lift}(c,d)). We have stated the lift of a circuit quite generally, and our theorem works for any such lift. In practice we would like the lifted circuit to also be a syndrome-extraction circuit for the lifted code $\widetilde{C}$. This is simple when given a schedule along $\widehat T$ (or simply the Tanner graph, for a strict lift), such as for coloration circuits \vcite{Tremblay_PRL_2022_thin_planar}, in which case we can just lift the circuit via the same permutation matrices that were used to lift the code. 

\bigskip

\begin{figure*}[t]
\centering
\includegraphics[width=0.85\textwidth]{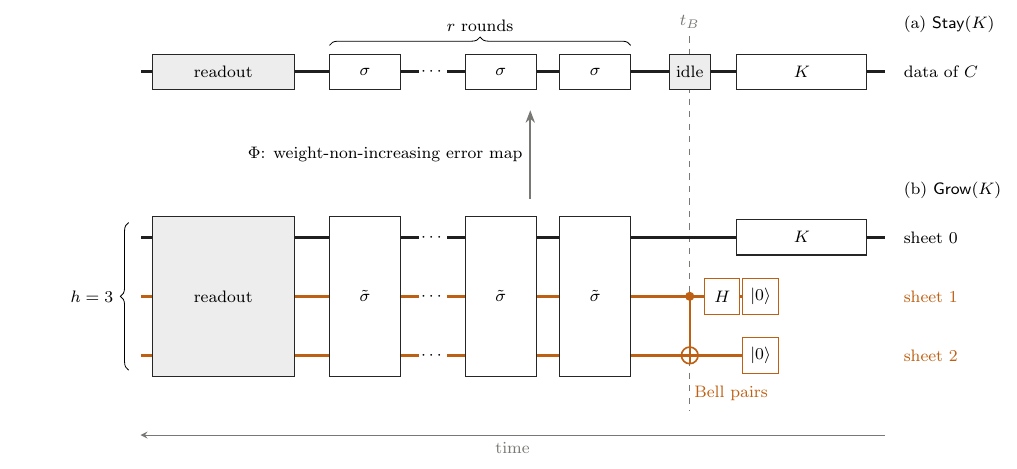}
\caption{The two protocols compared in \Cref{thm:growth}. Time goes from right to left.  (a) $\Stay(K)$:
the preparation $K$ on the data qubits of $C$, an idle step, rounds of syndrome extraction, and a noiseless
readout.  (b) $\Grow(K)$ at $h=3$: $K$ on sheet 0, Bell pairs on sheets 1 and 2 of every fiber prepared as
$K$ ends, then the lifted rounds and the readout of $\widetilde C$.  Here $\sigma$ is one round of syndrome extraction on $C$ and $\tilde\sigma$ its lift; the dashed line $t_B$ marks the end of $K$, where $\Stay(K)$ idles while $\Grow(K)$ prepares the Bell pairs.  The arrow is the map $\Phi$ sending each set of faults of $\Grow(K)$ to faults in $\Stay(K)$ that are no larger.}
\label{fig:stay-grow}
\end{figure*}

\paragraph*{Growth -- } We are now ready to set up the main theorem of this work. We fix a circuit $K$ which prepares some magic state on $C$. This circuit may include mid-circuit measurements, post-selection, as well as non-Clifford gates applied without feedforward, as long as it ends on the data qubits of $C$. Without faults, each accepted record (post-selected measurement outcomes) of $K$ should fix the states of some chosen set of \textit{tracked} logical qubits --- in particular, these are the qubits we are preparing in magic states. For the purposes of cultivation, our theorem compares two protocols (\Cref{fig:stay-grow}): $\mathsf{Stay}(K)$ runs $K$ and then rounds of syndrome extraction on $C$, followed by noiseless readout, whereas $\mathsf{Grow}(K)$ runs $K$ on one sheet, prepares the other elements of each qubit fiber in Bell pairs as $K$ ends (recall that $h$ is chosen to be odd to inherit logicals), and then runs lifted syndrome extraction circuits on $\widetilde{C}$, followed by noiseless readout. The readout measures the checks, together with some set of logicals, corresponding to the lifts of logicals (if any) measured in $\mathsf{Stay}$. On the state of $C$ together with Bell pairs, each copied operator $\tau P$ acts as $P$ on the first sheet, such that the copies $\tau \overline X, \tau \overline Z$ hold the state of the tracked qubit, and the lifted rounds project into $\widetilde{C}$ without disturbing the magic states. A \textit{fault} is a Pauli inserted after any operation, or a flipped measurement outcome. A run is \textit{accepted} if $K$'s post-selection succeeds and no detector fires. Following Ref.~\vcite{BaladaGaggioli_arXiv_2026_cultivation_limits}, we say a set of faults is \textit{harmful} if some accepted run in the presence of these faults delivers the tracked qubit in the wrong state. We take discarded runs to be harmless. Finally, the \textit{fault distance} $f$ of a protocol is the size of the smallest harmful set. We prove the following. 

\begin{theorem}[Growing costs no fault distance]\label{thm:growth}
Let $\widetilde C$ be a valid lift of $C$ of odd degree along a Tanner multigraph $\widehat T$, and
let $K$ be a preparation on $C$ as above. Let $\Stay(K)$ run a schedule of $C$
along $\widehat T$ and $\Grow(K)$ its lift.  Then $f(\Grow(K))\ge f(\Stay(K))$.
\end{theorem}

\paragraph*{Proof sketch -- } In general, growth can lower fault distance~\vcite{Gidney_arXiv_2024_cultivation,Sahay_PRXQ_2026_fold_cultivation}; we show that along a lift it cannot. The proof is presented in the Supplemental Material~\vcite{SM}. As an object it is incredibly bulky, due to the incredible amount of book-keeping it takes to deal with non-Clifford circuits, and the indeterminism of the checks on the Bell states. We adopt the run-by-run notion of harm of Ref.~\vcite{BaladaGaggioli_arXiv_2026_cultivation_limits}, and track Paulis through the circuit via spacetime ancestries, which are essentially signed stabilizer flows \vcite{McEwen_Quantum_2023_time_dynamics}, in the terminology of Ref.~\vcite{Blackwell_arXiv_2025_floquet_distance}. In essence, however, the idea is simple: we construct a weight-non-increasing map $\Phi$ that projects faults $F$ of $\Grow(K)$ to faults of $\Stay(K)$, such that $| \Phi F | \leq | F|$. We then show that up to a Pauli frame, these faults have the same effect on the target magic state, from which the statement then follows. Almost all difficulty lies in maintaining a consistent way to evaluate harm in a non-Clifford circuit, as well as tracking the contributions of the Bell pairs to the stabilizer flows.

\bigskip 

\paragraph*{Quotients and in situ cultivation -- } \Cref{thm:growth} tells us how to grow a code that already holds a magic state. For a processor code we ask the inverse question: we have a fixed large code $\widetilde{C}$, chosen for its many desirable properties. We now want to find a small code from which to grow a magic state. This question can be answered by introducing the inverse notion to a lift, that is, a \textit{quotient}. Again, various notions of quotient codes have been introduced in the literature for specific classes of codes \vcite{Hirasaki_arXiv_2026_lifting_lp,Symons_arXiv_2025_bb_covering_graphs,Hsin_arXiv_2026_twisted_compactification,Aydin_arXiv_2026_coset_codes,Rajpurohit_arXiv_2026_coset_lifted_product}. Here we will use the most general graph theoretic notion, which takes a mod-$2$ analog of an \textit{equitable partition} of vertices \vcite{Godsil_Springer_2001_algebraic_graph_theory}. We call $C$ a \textit{quotient} of $\widetilde{C}$ of degree $h$ if the qubits and the checks of $\widetilde{C}$ can be partitioned into cells of size $h$ (now regarded as the qubits and checks of $C$), such that every check in a cell acts on the same number of qubits of each qubit cell, modulo $2$, and every qubit in a cell lies in the same number of checks of each check cell, modulo $2$. As with the multigraph, we say a check of $C$ acts on a qubit when the number of connections between the cells is odd. While lifts require additional constraints to be valid, a quotient of a valid code is always a valid code \vcite{SM}. Furthermore, quotients invert lifts, in the sense that $C$ is a quotient of $\widetilde{C}$ of degree $h$ if and only if $ \widetilde{C}$ is a lift of $C$ of degree $h$ along some Tanner multigraph. Together with \Cref{thm:growth}, this gives our second result.

\begin{corollary}[Cultivation from a quotient]\label{cor:quotient}
Let $C$ be a quotient of odd degree of a code $\widetilde C$, and let $K$ prepare a magic state on some logical qubits of $C$.  Then $\Grow(K)$ delivers that state on the corresponding logical qubits of $\widetilde C$, with $f(\Grow(K))\ge f(\Stay(K))$.
\end{corollary}

\bigskip 

\paragraph*{Finding quotients -- } What remains is how we can find these quotients. Quotients are of course not special to any class of code --- as long as one can find equitable partitions of a graph, one can get quotients. However, enumerating equitable partitions with cells of a fixed size $h$ is combinatorially rather expensive, and may not be easy for large codes. Instead, there are two simpler routes: namely free actions on Tanner graphs, and normal subgroups of group algebra codes. In the first case, we observe that the orbits of a group of permutations of a code's Tanner multigraph that preserve the code and act freely form a quotient, with degree the order of the group \vcite{Godsil_Springer_2001_algebraic_graph_theory,Hsin_arXiv_2026_twisted_compactification}. Such groups can be obtained from automorphisms of the Tanner graph, which may be found e.g.\ with nauty \vcite{McKay_JSC_2014_nauty,pynauty}. In the second case, for codes built from a group algebra, one can obtain quotients via normal subgroups, by projecting onto the resulting cosets. The intuition is that the cosets of a subgroup partition the group, and when the subgroup is normal the cosets of the qubits and checks form an equitable partition. We provide an example of this second approach later; it has previously been explored for lifted-product, bivariate bicycle codes, and GALA codes \vcite{Hirasaki_arXiv_2026_lifting_lp,Symons_arXiv_2025_bb_covering_graphs,Yang_arXiv_2026_gala}. These two approaches are non-exhaustive, but provide simpler alternatives to enumerating partitions. A quotient may serve cultivation if its degree is odd, it encodes logical qubits, and it admits a magic-state check, e.g.\ a fold-transversal Clifford gate that induces a phase-type gate \vcite{Breuckmann_arXiv_2022_fold_transversal}, or a cup product that induces a $CZ$-type gate \vcite{Breuckmann_CMP_2026_cups_gates}. The quotients found by either of these routes are few enough that for most reasonably sized codes \vcite{SM} these three conditions can be tested by exhaustive enumeration. This describes a general method for finding cultivators in given processor codes. 

\bigskip 

\paragraph*{Cultivation in the Gross code -- } As a numerical example of this approach, we now discuss cultivation in the Gross code \vcite{Bravyi_Nature_2024_bb_codes}, which Ref.~\vcite{Yoder_arXiv_2025_tour_de_gross} lists as an open opportunity. The Gross code is a group algebra code defined over $\mathbb Z_{12}\times\mathbb Z_6$, generated by $x$ and $y$. We may reduce it by the subgroup $\langle x^4y^4\rangle$ of order three to get a $[[48,8,4]]$ code of the same check weight (which has also appeared in Ref.~\vcite{Hirasaki_arXiv_2026_lifting_lp}); see the Supplemental Material~\vcite{SM} for details. This quotient code has a fold symmetry, which can be used to perform a $T$-type check~\vcite{Breuckmann_arXiv_2022_fold_transversal}.

One goal in this work is to benchmark cultivation on a quotient followed by growth against standard surface code cultivation protocols. As such, we check only one logical qubit, and \textit{park} the others. In particular, the other seven logical qubits are prepared in a specific stabilizer state, and their values used as additional detectors to further suppress error. In principle, the lifting approach, together with \Cref{thm:growth}, allows for batched or higher rate cultivation, as in Refs.~\vcite{Sullivan_arXiv_2026_injection,Yu_arXiv_2026_addressable_cultivation,Butt_inprep_parallel_embedding}, but we do not consider that here. The protocol injects a single noisy $T$-type state into the tracked qubit, measures the fold four times interspersed by syndrome extraction, and post-selects on the detectors of this stage. \Cref{thm:growth} and the fault distances below assume that all of them are silent. In practice, we found that we could partition the detectors of $K$ into \textit{hard} and \textit{soft} detectors. Hard detectors are always post-selected, while up to a few soft ones are tolerated and passed to the decoder. On the Clifford proxy, the partition we used was validated on smaller test sets, and found to increase the error rate only mildly while allowing for large savings in spacetime volume \vcite{SM}.

The fold and syndrome extraction circuits were found via brute-force search, and selected for their fault distance. The Clifford proxy, with $S$ gates in place of the $T$ gates of the check, has fault distance $4$. For a single check on an encoded self-dual code, the proxy value bounds the non-Clifford fault distance from above \vcite{BaladaGaggioli_arXiv_2026_cultivation_limits}, and the bound can be strict \vcite{Chan_arXiv_2026_cultivation_fault_distance}; we expect the same may hold here but did not prove it for this circuit. For the full non-Clifford circuit, random sampling found no undetected logical error, and no single fault is harmful. We emphasize however, that especially for post-selected and highly engineered protocols like cultivation at fixed system sizes, the number of fault configurations at each distance may matter almost as much as the actual fault distance \vcite{Hetenyi_PRL_2026_cultivation_gauging,Sahay_PRXQ_2026_fold_cultivation,BaladaGaggioli_arXiv_2026_cultivation_limits,Beverland_arXiv_2025_fail_fast} --- as such, in our comparison table we list protocols by their code distance instead.

The protocol then performs $\mathsf{Grow}$, and then the usual syndrome extraction rounds for the Gross code. Most of our
methods for the checking stage are inspired by Ref.~\vcite{Sahay_PRXQ_2026_fold_cultivation}. Instead of a traditional complementary gap after the escape \vcite{Gidney_arXiv_2024_cultivation,Sahay_PRXQ_2026_fold_cultivation}, see also Refs.~\vcite{Wills_arXiv_2026_forced_gap,Bombin_PRXQ_2024_ft_postselection,Gidney_NatCommun_2025_yoked,Lee_npjQI_2026_qldpc_postselection,Hirasaki_arXiv_2026_ccz_cultivation}, we adopted a \textit{window rule} exploiting the specific structure of the circuit. In particular, we chose to discard shots when the decoder's correction placed too many faults among the detectors that close by the end of the first round (the `window') on the Gross code. This is motivated by the fact that logical errors near the start are shorter, having been inherited from the smaller code. For the decoder, we used Relay-BP \vcite{Muller_arXiv_2025_relay_bp} in two stages, with an abort rule described in the Supplemental Material~\vcite{SM}. We note that this represents only a first attempt at cultivation in the Gross code, and we expect these numbers to improve greatly with further engineering, which is not the focus of this work.

We report two sets of numbers. The first uses the Clifford proxy, whereas the second simulates the full circuit with its non-Clifford gates end to end with xtim~\vcite{Kim_xtim,Kim_arXiv_2026_extended_dem}. While the error rates and spacetime volumes do not differ too much, the two simulations did require independently tuned postselection rules in order to reach these error rates~\vcite{SM}. These rules were tuned on test samples, and the numbers only come from fresh samples that ran after fixing the rules. One important lesson from this is that hyperparameters do not carry over from the Clifford proxy. We observe that the delivered error and spacetime volumes lie between surface-code cultivation at code distances three and five, in both error and volume. Finally, a large share of the remaining errors are decoder errors, for which a lighter correction of the right class exists, so the decoder is a clear target for future improvements.%

\bigskip

\paragraph*{Quotients as a search criterion -- } Many recent works have treated the problem of finding good processor code via large-scale numerical search, filtered through desiderata \vcite{Lee_arXiv_2026_bicycle_race,Yang_arXiv_2026_gala,Symons_arXiv_2025_bb_covering_graphs,Bhardwaj_arXiv_2026_high_rate_processors,Hong_arXiv_2026_rate_fifth}. These desiderata typically pertain to rate and distance bounds, or ease of carrying out Clifford logic. Our work suggests that one should also include good magic-carrying quotients as a criterion. Accordingly, we highlight several examples in the Supplemental Material~\vcite{SM}. Of particular interest are the mitten code $[[200, 40, 12]]$ \vcite{Bhardwaj_arXiv_2026_high_rate_processors}, with a $[[40,8,3]]$ quotient, a weight $6$ two-block example with a longer tower $[[30,4,4]]\rightarrow[[90,12,6]]\rightarrow[[270,12,16]]$, which hosts a $T$-type check in the middle code, and a final code close in parameters to the two-Gross code \vcite{Bravyi_Nature_2024_bb_codes,Yoder_arXiv_2025_tour_de_gross}, as well as a small weight $8$ two-block code $[[90,14,9]]$ with fewer than a hundred qubits but a quotient $[[30,6,5]]$ with larger distance than the Gross code example. Cultivation at higher distance typically checks at several stages, growing the code in between~\vcite{Gidney_arXiv_2024_cultivation,Sahay_PRXQ_2026_fold_cultivation}. Our Gross code example has a single checking stage, but towers generically allow more, and making effective use of this is left as an open question. The framework covers this without change, since the preparation $K$ in \Cref{thm:growth} may itself contain earlier growth steps and checks, so the theorem applies at each step of a tower. We note that the parameters of these quotient codes bound the performance of the protocol --- explicit distance-saturating circuits must still be found, these are the topic of future work.

\bigskip

\paragraph*{Related work -- } There is a significant body of work that considers preparing magic states directly in high-rate codes. Noisy magic states can be injected into arbitrary CSS quantum LDPC codes, including the Gross code~\vcite{Liu_arXiv_2026_insitu_injection}, and distilled within the bicycle architecture~\vcite{Xu_arXiv_2026_distilling_bicycle}, and non-Clifford operations can be implemented in high-rate codes by measuring transversal Clifford logical operators through code surgery~\vcite{Chang_arXiv_2026_magic_surgery}. Magic-state factories built from specialized quantum LDPC codes with transversal non-Clifford gates have been proposed in Refs.~\vcite{Menon_arXiv_2025_magic_tricycles,Menon_arXiv_2026_single_shot_factories}, the latter also growing states from one such code into a larger one by measuring the stabilizers of the larger code. Ref.~\vcite{Xu_arXiv_2025_batched_high_rate} merges small color codes into larger self-dual bivariate bicycle codes, and Ref.~\vcite{Sullivan_arXiv_2026_injection} cultivates many states in parallel in concatenated self-dual codes. Closest to our setting, Ref.~\vcite{Hirasaki_arXiv_2026_ccz_cultivation} cultivates a $CCZ$ state and transfers it into odd-degree lifts by a homomorphic CNOT~\vcite{Huang_arXiv_2022_homomorphic_measurements} to a second code block.  On the cultivation side, it is known that the fault distance of the real non-Clifford circuit can fall below that of its Clifford proxy~\vcite{Chan_arXiv_2026_cultivation_fault_distance}, and Ref.~\vcite{Mehta_arXiv_2026_practical_cost_cultivation} analyzes the practical cost of cultivation, showing that the boundaries of a cultivation protocol can have a significant impact on its performance. Lifts of quantum codes and their quotients have been studied in many works; the closest in setting to this work includes Refs.~\vcite{Panteleev_STOC_2022_good_codes,Guemard_IEEEIT_2025_lifts_css,Lin_PRA_2024_2bga,Symons_arXiv_2025_bb_covering_graphs,Hirasaki_arXiv_2026_lifting_lp,Yang_arXiv_2026_gala}. To our knowledge, growing a state in place along a lift, with a guarantee on the fault distance, into a processor code not specially designed to receive it, has not previously been described. \dr{Unlike the concatenated codes of Ref.~\vcite{Sullivan_arXiv_2026_injection}, whose higher-level checks are heavier by construction, and Ref.~\vcite{Hirasaki_arXiv_2026_ccz_cultivation}, whose escape codes trade a higher check weight (8 against 4) for larger distance, growth along a strict lift keeps the check weight of the processor code.} Compared to Ref.~\vcite{Hirasaki_arXiv_2026_ccz_cultivation}, we do not require separate blocks of codes, and instead grow the states in place. The fault distance of the growth step itself is guaranteed by \Cref{thm:growth}. Ref.~\vcite{Mehta_arXiv_2026_practical_cost_cultivation} shows that the idealized boundaries we consider, while consistent with the cultivation literature, may not accurately model real applications of cultivation. Our choice of boundaries is a bookkeeping choice used to ease the proof; we leave a proper study of boundary conditions to future work.

\bigskip
\paragraph*{Discussion -- } In this work, we have proposed a way to grow magic states directly into high-rate processor codes --- the only requirement is that the code hosts a quotient of odd degree with a magic check. Quotients from free actions and normal subgroups are straightforward to find and check for magic, and give an easy search criterion in the design of processor codes. The theorem is broad in scope: any odd-degree lift works, once provided with some Bell pairs and a syndrome extraction schedule, and the fault distance of the grown protocol is then bounded by one computed on the small code alone. While we have demonstrated this on the Gross code, surface code cultivation remains simpler and cheaper. The main advantage is the ability to cultivate directly into the processor code, eliminating the overhead of porting it over from a separate surface code magic factory, a procedure that comes with many known auxiliary costs \vcite{Yoder_arXiv_2025_tour_de_gross,Stein_arXiv_2024_heterogeneous}. One limitation is that there is no way of choosing a quotient with a larger fault distance --- the finite set of quotients of a given code are all you can get. This is perhaps overcome by how common quotient and lift structure is --- if one code lacks, simply try the next. We expect that this design space, combined with fast code search \vcite{Lee_arXiv_2026_bicycle_race,Yang_arXiv_2026_gala,Symons_arXiv_2025_bb_covering_graphs,Bhardwaj_arXiv_2026_high_rate_processors,Hong_arXiv_2026_rate_fifth}, ideas of batching in the large quotient code space \vcite{Sullivan_arXiv_2026_injection,Yu_arXiv_2026_addressable_cultivation,Butt_inprep_parallel_embedding}, and better engineering will allow us to eventually obtain cultivation schemes performing as well as or better than the surface code, directly in the processor code. 

\bigskip
\paragraph*{Note added -- } Related independent work by Butt et al.~\vcite{Butt_inprep_parallel_embedding}, appearing at the same time as this work, introduces a framework for addressable fault-tolerant logic in high-rate quantum codes by embedding small codes, prepared in verified resource states, into a shared host block, thus also giving a way to cultivate directly into processor codes. While completing this work we also became aware of the related work of Yu et al.~\vcite{Yu_arXiv_2026_addressable_cultivation}.

\paragraph*{Acknowledgments -- } I thank Kaavya Sahay, Ming Li, Tomas Jochym-O'Connor, Mariesa Teo, Tina Oberoi, and Willers Yang for many useful discussions. Beyond human discussion, a large language model (Claude, Anthropic) was also used throughout every aspect of this work. I spell out the development of the proof of \Cref{thm:growth} in the Supplemental Material~\vcite{SM}.

\bibliographystyle{apsrev4-2}
\bibliography{references}

\clearpage
\onecolumngrid
\section*{Supplemental Material}
\setcounter{secnumdepth}{3}%
\setcounter{section}{0}\renewcommand{\thesection}{S\arabic{section}}
\setcounter{equation}{0}\renewcommand{\theequation}{S\arabic{equation}}
\setcounter{figure}{0}\renewcommand{\thefigure}{S\arabic{figure}}
\setcounter{table}{0}\renewcommand{\thetable}{S\arabic{table}}

\section*{Use of AI to obtain \texorpdfstring{Theorem~\NoCaseChange{\ref{thm:growth}}}{Theorem 1}}
\label{sec:ai-methodology}

As mentioned in the disclosure, LLMs were used throughout this work. I briefly give an account of how the proof was arrived at. I caveat this by noting my belief that the publicly available models are at the present time probably able to autonomously prove the main theorem of this paper if asked. As such, I regard human intervention in this proof as more of a choice than a necessity, serving a different goal than correctness, namely pedagogy as well as an attempt to arrive at human-generalizable insights.

The proof of the theorem was first proven by hand for a Clifford analog, which is much simpler than the statement that appears in this current version of the work. This roughly speaking used the method of weak chain maps \vcite{Pesah_arXiv_2025_ft_transformations}; namely in place of the current pushing map, we constructed a weak chain map between the grow and stay circuit that allowed us to use the distance transfer statements of Ref.~\vcite{Pesah_arXiv_2025_ft_transformations}. A sketch of this proof was then fed to Claude which readily reproduced it. The weak chain map fault formalism was developed for Clifford circuits, which limits its applicability to the true cultivation circuit. As such, next I asked Claude if it could use the recently developed methods of Refs.~\vcite{Chan_arXiv_2026_cultivation_fault_distance,BaladaGaggioli_arXiv_2026_cultivation_limits} to generalize the proof to the non-Clifford case. It readily did so, and produced a proof that appeared correct, but was rather brutal, bordering on incomprehensible. Fortunately inheriting the framing of weak chain maps I think allowed the proof to retain some structure for me to communicate with. Careful study of the elements of this proof revealed the organizing principle of an object much like the ancestry of Ref.~\vcite{Blackwell_arXiv_2025_floquet_distance}, and coinciding with a line of work I had previously explored in Ref.~\vcite{Lee_arXiv_2026_gauging_spacetime_code}. This was then condensed into Sec.~\ref{sec:ancestries}, which was then used to reframe and rewrite the rest of the proof with the goal that hopefully this made it easier to digest and could give some insight to the reader as to how these ideas carry over to other settings. 
\section{Statements used from the companion paper}
\label{sec:companion}
\newcounter{compst}\renewcommand{\thecompst}{A\arabic{compst}}
\newcommand{\cst}[2]{\medskip\noindent\refstepcounter{compst}\label{#1}\textbf{\thecompst.\ #2.}\ }

We begin with a quick account of facts either derived or reviewed in the companion paper \vcite{Lee_inprep_lift_everything} that are used for the proof of the main theorem. Several objects have already been defined in the main text, including Tanner multigraphs, lifts and their fibers and sheets, strict and valid lifts, and the copy and sum maps.  Throughout, $C$ is a
CSS code with check matrices $H_X$ and $H_Z$, vectors are over $\Ftwo$, and $\langle x,z\rangle$ is the
symplectic product of an $X$-type and a $Z$-type Pauli vector, extended to $\omega(\cdot,\cdot)$ on general
Pauli vectors.

\cst{A:lift}{Lift} A lift of $C$ of degree $h$ along a Tanner multigraph $\widehat T$ is given by a permutation $\mu(e)$ of $[h]$ for every edge $e$ of $\widehat T$. The edge $e=[q,c]$ is replaced by the $h$ edges from $(q,a)$ to $(c,\mu(e)(a))$, $a\in[h]$.  The blocks of the lifted check matrices are $\widetilde H_{cq}=\sum_{e=[q,c]}\mu(e)\bmod 2$, and the lift is valid if $\widetilde H_X\widetilde H_Z^{\mathsf T}=0$.

\cst{A:maps}{Sum and copy maps}
In addition to the properties stated in the main text, we also have $\tau=\pi^{\mathsf T}$, so that
$\omega(\tau u,w)=\omega(u,\pi w)$. For a Pauli operator $P$ on the qubits of $C$, $\tau(P)$ is $P$ on every
element of each fiber. 

\cst{A:intertwining}{Intertwining}
The identities $\widetilde H\tau=\tau H$ and $\pi\widetilde H=H\pi$ of the main text also hold for
$H\in\{H_X^{\mathsf T},H_Z^{\mathsf T}\}$.  Consequently each of the checks $\tilde c$ of $\widetilde C$
over a check $c$ of $C$ has (fiber) sum $c$, so that $\omega(\tau u,\tilde c)=\omega(u,c)$.

\cst{A:odd}{Odd-degree lifts inherit logical qubits}
For a valid lift of odd degree, $\tau$ maps the logical operators of $C$ to logical operators of
$\widetilde C$, injectively on logical classes and with the same commutation relations.  The logical qubits
of $\widetilde C$ split into these inherited ones and the \emph{relative} ones, whose logical operators can be
chosen to commute with every copy. We note version of this statement have been proven for various classes of codes in [CITE].

\cst{A:schedule}{Lifted schedules and rounds}
A \emph{schedule of $C$ along $\widehat T$} is a sequence of time steps, each a set of CNOTs on edges of
$\widehat T$ acting on disjoint qubits, every edge being used once, together with the preparations and
measurements of the check ancillas.  More generally, a \emph{round} of $C$ is a Clifford circuit on the data
qubits and on ancillas, in time steps of gates acting on disjoint qubits, in which every ancilla is prepared
fresh, measured once in a single-qubit Pauli basis, and not acted on after its measurement.  A \emph{lift} of a
round, as described in the main text, gives every ancilla $v$ a fiber of $h$ copies $(v,a)$ and chooses, for
every gate $g$ on $v_1,\dots,v_k$, permutations $\nu_1,\dots,\nu_k$ of $[h]$; the gate becomes the $h$ gates
$g$ on $(v_1,\nu_1(a)),\dots,(v_k,\nu_k(a))$ at the same time step, and preparations and measurements of
ancillas become their $h$ copies.  The \emph{lifted schedule} $\tilde\sigma$ of a schedule $\sigma$ along
$\widehat T$ is the case $\nu=\mathrm{id}$ on the ancilla and $\nu=\mu(e)$ on the data qubit of the CNOT on
$e$.

\cst{A:rounds}{Lifted rounds}
For a lift of a round: (a) the locations of the lifted round are exactly the $h$ lifts $(v,a)$ of the
locations $v$ of the round, with $(v,a)$ before step $t$ lying over $v$ before step $t$, and (b) for the Clifford unitary $U$ of one time step and its lift $\widetilde U$, we have $\overline{\widetilde U}\,\tau=\tau\,\overline U$ and $\pi\,\overline{\widetilde U}=\overline U\,\pi$ at every
degree $h$, and, for odd $h$, $\widetilde U\,\tau(P)\,\widetilde U^\dagger=\tau(UPU^\dagger)$, with signs, for every Pauli
$P$ on the qubits and ancillas of $C$.

\section{Proof of the growth theorem}
\label{sec:proof}
\subsection{Circuits, records and faults}
\label{sec:circuits}

In this section, we will describe notation and conventions for circuits, measurement records, and faults. The conventions largely match those used in the spacetime code literature \vcite{Delfosse_arXiv_2023_spacetime_codes,
Pesah_arXiv_2025_ft_transformations,Hillmann_PRA_2025_fault_complexes,Xu_arXiv_2026_spacetime_ft,Fu_arXiv_2026_subsystem_spacetime_code,Lee_arXiv_2026_gauging_spacetime_code}, where fault locations in between layers of gates, together with measurement outcomes, are used to represent errors, and differ mostly in the bookkeeping details. 

\paragraph*{Paulis.}
For a set of qubits $A$ we write $\Ftwo^{2A}=\Ftwo^A\oplus\Ftwo^A$ for the space of symplectic vectors $u=(x|z)$ on $A$ and $W(u)=i^{x\cdot z}X^xZ^z$ for the Weyl operator of $u$. Here we denote $X^x:=\prod_{i\in A}X_i^{x_i}$ and $Z^z:=\prod_{i\in A}Z_i^{z_i}$, and will use the same notation anytime we want to specify a Pauli over some set of qubits.  We will primarily use symplectic vectors to represent Paulis; when we want to use operators, we will use $W$, specifying any additional sign if necessary.  For a Clifford unitary $U$ we write $\overline U$ for its action on Pauli vectors, so that $UW(v)U^\dagger=\pm W(\overline Uv)$. We write $\omega(u,v)=x\cdot z'+z\cdot x'$ for the symplectic form, so that $W(u)W(v)=(-1)^{\omega(u,v)}W(v)W(u)$, and we use the same letter for a Pauli and its vector when signs do not matter. Products of Weyl operators compose up to a phase, with $W(u)W(v)=c\,W(u+v)$, with $c\in\{\pm1\}$ if $\omega(u,v)=0$ and $c\in\{\pm i\}$ if $\omega(u,v)=1$.

\paragraph*{Circuits.}
A \emph{circuit} $\Gamma$ acts on qubits that are present at different times. The circuit has a set $\mathsf{In}$ of \emph{input ports}, and consists of a sequence of \emph{layers}
$\ell=1,\dots,T$. We take operations (gates, qubit preparation and measurements) to sit in these layers. A layer can contain any number of gates, preparation, and measurements. For the purposes of this work, it may be useful to imagine that the measurements and gates in a single layer are disjoint. However, to obtain a consistent set of layers only requires that measurements within a layer commute. We take the elements of a layer $l$ to act in a particular order: 
\begin{enumerate}[label=(\roman*),nosep]
  \item it adds \emph{fresh} qubits, each prepared in $|0\rangle$;
  \item it applies a Clifford unitary $U_\ell$ to the qubits present;
  \item it measures a set of commuting Paulis $q_{\ell,1},\dots,q_{\ell,r_\ell}$ projectively and records the
  outcomes.
\end{enumerate}
A qubit may also be \textit{retired} after a layer. In this convention it stays in the circuit until the end, but cannot be acted on by later layers. 

The spacetime points where faults can occur sit at the \textit{cuts} between layers. Precisely, cut $t$ is the moment just \textit{after} layer $t$. With this convention, cut $0$ is the input. The qubits present at cut $T$, including the retired ones, are the \emph{output ports}. Returning to the preparation of states, we note that there is no loss of generality to assume every fresh qubit is provided in $| 0 \rangle$, as we can always apply a Hadamard (or another gate) to it afterwards. If faults are to be allowed between a preparation and the next gate, the two must sit in different layers. A reset is modelled by retiring a qubit and re-introducing a fresh one.

The recorded outcomes form the \emph{record} $o\in\Ftwo^{\mathsf{Rec}}$, where $\mathsf{Rec}$ is the set of measurements. We write $o_i \in \{0, 1\}$ for the outcome of measurement $i$.  Given a record $o$, we write the Kraus operator $K_o:\mathcal H_{\mathsf{In}}\to \mathcal H_{\mathsf{Out}}$ as the composition of the layers in which each measurement is replaced by the projection $\frac12\big(I+(-1)^{o_i}q_i\big)$.  In a run with input $|\xi\rangle$, the record is generally speaking random, with probability $\|K_o|\xi\rangle\|^2$ for the record $o$. In the rest of this supplement, we will use $o$ as an index rather than a random variable. As such, when identities are stated on $o$, we mean they hold for every permissible outcome.  Recall for Kraus operators $\sum_oK_o^\dagger K_o=I$, and in particular some $K_o$ is nonzero. We say a \emph{run} of $\Gamma$ is one execution of the circuit on an input $|\xi\rangle$.  It produces a record $o$ with probability $\|K_o|\xi\rangle\|^2$, and then gives the output $K_o|\xi\rangle/\|K_o|\xi\rangle\|$.  Since the record determines the
run's action on every input, we label a run by its record.

\paragraph*{Locations and faults.} Cuts divide into locations. A \emph{location} is a qubit at a cut $t < T$ that is subject to noise (i.e. not retired or assumed noiseless) or a measurement in a layer $l$. A \emph{fault} is either a non-identity single-qubit Pauli at a qubit location or a flip of a measurement outcome.  A \emph{fault set} $F$ is a set of faults, and its weight $|F|$ is the number of locations it occupies. We will count a $Y$ error as weight $1$.  We
write $\Gamma_F$ for the circuit with the faults of $F$ inserted, where a Pauli fault $\varphi$ at cut $t$ is applied to the circuit between layers $t$ and $t+1$, and a flipped measurement projects onto the eigenspace opposite to
the recorded outcome. We write the Kraus operators of $\Gamma_F$ as $K^F_o$.

\begin{remark}[Weights]
\label{rem:weights}
We note that fault weight is largely a convention. The main text also reports fault distances in which a fault on a two-qubit gate, which may consist of weight-$2$ Paulis, only counts as a weight-$1$ fault. Alternately, many works count a $Y$ as a weight-$2$ error. Everything we prove will also hold for such weighting conventions. 
\end{remark}

\paragraph*{Pushing faults.} It will often be convenient to push a Pauli fault to the end of a circuit. We will only ever push Pauli faults through Clifford circuits. In the process, it passes through Clifford unitaries and Pauli measurements. A Pauli gets pushed through a Clifford unitary via conjugation. Across a measurement of $q$ it passes unchanged and flips the recorded outcome if it anticommutes with $q$. Doing this for every fault gives the following.

\begin{lemma}[Pushing faults]
\label{lem:push}
For every fault set $F$ there is a Pauli $\varphi_{\rm out}(F)$ on the output ports, a vector $m(F)\in\Ftwo^{\mathsf{Rec}}$ and a
sign $\zeta_F$ such that
\[
  K^F_o=\zeta_F\,\varphi_{\rm out}(F)\,K_{o+m(F)}\qquad\text{for every record }o.
\]
$m(F)$ is the sum of the flips caused by the faults, where a measurement flip contributes its own measurement, and a Pauli
fault contributes the later measurements it anticommutes with while pushing. $\varphi_{\rm out}$ and $m$ are linear in $F$ up to phases.
\end{lemma}

We will call $m(F)$ the \emph{flips} of $F$. The above lemma tells us that a run of the faulty circuit that records $o$
acts like the fault-free run that records $o+m(F)$, followed by $\varphi_{\rm out}(F)$.

\subsection{Ancestries}
\label{sec:ancestries}

We will need some way to describe how Pauli information propagates across the circuit. A dizzying array of formalisms have been invented to describe these objects \vcite{Xu_arXiv_2026_spacetime_ft}. Signed Pauli propagation through a circuit with measurements, with open input and output, appears as signed stabilizer flows Ref.~\vcite{McEwen_Quantum_2023_time_dynamics}, which Stim checks \vcite{Gidney_Quantum_2021_stim}, and as Pauli webs
Ref.~\vcite{Bombin_Quantum_2024_zx_flavors}, and as the ancestry of instantaneous stabilizer groups in Ref.~\vcite{Blackwell_arXiv_2025_floquet_distance}. As such, the statements of this section appear in various forms across the literature, under different names, and about different objects. Our purpose is condense them into a single object under one name, the \textit{ancestry}, in order not to have to combine terminology from several sources; the term ancestry itself chosen after Ref.~\vcite{Blackwell_arXiv_2025_floquet_distance}. 

Other than ancestry, deterministic parities, admissible records and the pairing of faults with detectors are the outcome code and the spacetime code of Refs.~\vcite{Bacon_IEEETIT_2017_sparse_codes_circuits,Delfosse_arXiv_2023_spacetime_codes}. Their time-sliced representatives are the detecting regions of Ref.~\vcite{McEwen_Quantum_2023_time_dynamics} and spackles of Refs.~\vcite{Pesah_arXiv_2025_ft_transformations,Bacon_IEEETIT_2017_sparse_codes_circuits}. The normal form of a single branch is a case of Thm.~4.2 of Ref.~\vcite{Kliuchnikov_arXiv_2023_stabilizer_verification} (see also Ref.~\vcite{Beverland_arXiv_2024_ft_stabilizer_channels}). 

A closely related treatment is the three-colored graphical calculus given by Ref.~\vcite{MagdalenadelaFuente_PRXQuantum_2025_xyz_ruby} (see also Refs.~\vcite{Rusch_MSc_2025_fault_equivalence_zx,Bombin_Quantum_2024_zx_flavors,Bombin_arXiv_2023_ft_complexes,Kissinger_arXiv_2022_phase_free_zx_css,Rodatz_Quantum_2026_floquetifying,Rodatz_arXiv_2025_ft_by_construction}). These graphical approaches are capable of describing all the notions in this section, but we found it most convenient to obtain and state these facts in linear-algebraic form.

\subsubsection{Definition and first properties}

\begin{definition}[Ancestry]
\label{def:ancestry}
Let $\Gamma$ be a circuit with input ports $\mathsf{In}$, output ports $\mathsf{Out}$ and measurements $\mathsf{Rec}$.  An
\emph{ancestry} of $\Gamma$ is a triple $\alpha=(P_{\rm in},a,P_{\rm out})$ with $P_{\rm in}\in\Ftwo^{2d_{\mathsf{In}}}$,
$a\in\Ftwo^{\mathsf{Rec}}$ and $P_{\rm out}\in\Ftwo^{2d_{\mathsf{Out}}}$. An ancestry is associated with a sign $\lambda \in \{ \pm 1\}$ such that 
\begin{equation}
  W(P_{\rm out})\,K_o=\lambda\,(-1)^{\langle a,o\rangle}\,K_o\,W(P_{\rm in})\qquad\text{for every record }o.
  \label{eq:ancestry}
\end{equation}
$P_{\rm in}$ is its \emph{input}, $P_{\rm out}$ its \emph{output} and $a$ its \emph{parity}.  The sign is unique
(\Cref{lem:anc-space}(a)); we write it $\lambda(\alpha)$.
We write $\mathcal A(\Gamma)\subseteq\Ftwo^{2\mathsf{In}}\oplus\Ftwo^{\mathsf{Rec}}\oplus\Ftwo^{2\mathsf{Out}}$ for
the set of ancestries.
\end{definition}

In words, a triple is an ancestry if the input Pauli propagates to the output pauli up to a sign. This sign may depend on the measurement record, but splits into a deterministic part $\lambda$ and an outcome dependent part $(-1)^{ \langle a, o \rangle}$. The term is due to Ref.~\vcite{Blackwell_arXiv_2025_floquet_distance}, who define the ancestry of a stabilizer of the instantaneous stabilizer group (ISG) at time $t$ recursively via the record of the
earlier measurements and the earlier stabilizer from which its eigenvalue is inferred, and \Cref{def:ancestry} mildly extends this by considering all possible input and output Paulis. Their ancestry of a stabilizer corresponds to \Cref{def:ancestry} restricted to $P_{\rm in}, P_{\rm out}$ being stabilizers of some ISGs, and $a$ describes the associated measurements in their recursion. We adopt their viewpoint that ancestries are the central object describing (Clifford) circuits. 

In an experiment (Sec.~\ref{sec:experiments}), the detectors are the parities that are fixed for the given input \vcite{Gidney_Quantum_2021_stim}. There are two kinds of such parities. The first kind comes from closed ancestries, in particular an ancestry of the form $\alpha = (I, a, I)$. By \eqref{eq:ancestry}, $K_o=0$ unless $(-1)^{\langle a,o\rangle}=\lambda(\alpha)$, so the parity $a$ of the outcomes takes the same value in every run, whatever the input. Conversely, a parity with this property is a closed ancestry. We say a record $o$ \textit{satisfies} it if $(-1)^{\langle a,o\rangle}=\lambda(\alpha)$. We may loosely refer to these as deterministic parities.

The second kind come from the ancestries that are open on the input, e.g. $\alpha=(P_{\rm in},a,I)$. Now, $\alpha \in \mathcal{A}(\Gamma)$ says that the parity $a$ measures the input Pauli $\lambda(\alpha)W(P_{\rm in})$. Hence, if $W(P_{\rm in})$
stabilizes the input of the experiment (for instance $P_{\rm in}$ is some stabilizer of an input code), the parity $a$ will be deterministic. This will allow us to use it as a detector. Otherwise the parity $a$ measures an input Pauli whose value is not fixed, as for a logical operator in a memory experiment.

Under our conventions, all detectors in a circuit are of one of the above two kinds. We make a quick note of ancestries open on the output -- an ancestry $\alpha=(I,a,P_{\rm out})$ says that the output is an eigenstate of $W(P_{\rm out})$ with eigenvalue $\lambda(\alpha)(-1)^{\langle a,o\rangle}$. If we added a measurement of $W(P_{\rm out})$ to the end of the circuit, this could become a detector. For us, the reason we do not consider this is a matter of convention --- in particular, we require that in defining $\Gamma$ we have already specified all the measurements in the circuit. 

\begin{lemma}[Ancestries form a space]
\label{lem:anc-space}\leavevmode
\begin{enumerate}[label=(\alph*),nosep]
  \item The sign $\lambda$ in \eqref{eq:ancestry} is determined by $(P_{\rm in},a,P_{\rm out})$.
  \item $\mathcal A(\Gamma)$ is a linear subspace.  If $(P_{\rm in},a,P_{\rm out}),(P_{\rm in}',a',P_{\rm out}')\in\mathcal A(\Gamma)$, then
  $\omega(P_{\rm in},P_{\rm in}')=\omega(P_{\rm out},P_{\rm out}')$. Furthermore, let
  $W(P_{\rm in})W(P_{\rm in}')=c_{\rm in}W(P_{\rm in}+P_{\rm in}')$ and
  $W(P_{\rm out})W(P_{\rm out}')=c_{\rm out}W(P_{\rm out}+P_{\rm out}')$, the sum $\alpha+\alpha'$ of the two ancestries
  $\alpha,\alpha'$ has sign $\lambda(\alpha+\alpha')=\lambda(\alpha)\lambda(\alpha')\,c_{\rm in}/c_{\rm out}$.
  \item If $\Gamma=\Gamma_2\circ\Gamma_1$ and $\alpha_1=(P_{\rm in},a_1,S)$, $\alpha_2=(S,a_2,P_{\rm out})$ are ancestries of $\Gamma_1$
  and $\Gamma_2$, then $(P_{\rm in},a_1+a_2,P_{\rm out})$ is an ancestry of $\Gamma$, with sign $\lambda(\alpha_1)\lambda(\alpha_2)$.
\end{enumerate}
\end{lemma}

\begin{proof}
\leavevmode\par\noindent (a) If $\lambda$ and $-\lambda$ could both be signs associated with the ancestry, we would have $K_oW(P_{\rm in})=0$ for every $o$, so every $K_o$ would vanish.
\par\noindent (b) Multiply two identities \eqref{eq:ancestry}: $W(P_{\rm out})W(P_{\rm out}')K_o=\pm K_oW(P_{\rm in})W(P_{\rm in}')$ and, in the
other order, $W(P_{\rm out}')W(P_{\rm out})K_o=\pm K_oW(P_{\rm in}')W(P_{\rm in})$ with the same sign.  If exactly one out of the two pairs
anticommuted, we would have $K_o=-K_o$ for every $o$. Since there exists non-zero $K_o$, we must have $\omega(P_{\rm out},P_{\rm out}')=\omega(P_{\rm in},P_{\rm in}')$.  

Next, for Weyl operators, we have $W(P_{\rm out})W(P_{\rm out}')=c_{\rm out}\,W(P_{\rm out}+P_{\rm out}')$
and $W(P_{\rm in})W(P_{\rm in}')=c_{\rm in}\,W(P_{\rm in}+P_{\rm in}')$ with $c_{\rm in},c_{\rm out}\in\{\pm1\}$ if the pairs commute and $c_{\rm in},c_{\rm out}\in\{\pm i\}$ if they
anticommute. In both cases $c_{\rm in}/c_{\rm out}=\pm1$. A quick calculation shows that $(P_{\rm in}+P_{\rm in}',a+a',P_{\rm out}+P_{\rm out}')$ satisfies \eqref{eq:ancestry} with sign
$\lambda(\alpha)\lambda(\alpha')c_{\rm in}/c_{\rm out}$.
\par\noindent (c) Compose the two identities, using $K_o=K^{(2)}_{o_2}K^{(1)}_{o_1}$.
\end{proof}

\subsubsection{The records-Choi state}

Let $\mathsf{In}'$ be a copy of the input ports and $|\Phi\rangle=\sum_x|x\rangle_{\mathsf{In}}|x\rangle_{\mathsf{In}'}$
the unnormalized maximally entangled state.  We identify $\mathsf{Rec}$ with a register of qubits, with one for each measurement in the circuit.

It will be convenient for us to write the circuit in the deferred measurement form \vcite{Nielsen_Chuang_2010}. To wit, we replace the measurement of $q_i$ by a coupling to the record qubit $i$, prepared in $|0\rangle$, and take measurement to be carried out via Hadamards, a controlled-$W(q_i)$, with readout potentially deferred to the very end. On an input $|\psi\rangle$ this gives $\sum_{o_i}|o_i\rangle\otimes\frac12\big(I+(-1)^{o_i}W(q_i)\big)|\psi\rangle$,
the measurement with its outcome written on the record qubit. This identifies $\Gamma$ with a Clifford unitary $U_{\Gamma}$ on the input ports, the fresh qubits, and the record qubits. The Kraus operator for record $o$ can then be written 
\begin{equation}
  K_o=\big(\langle o|_{\mathsf{Rec}}\otimes I\big)\,U_\Gamma\,\big(I_{\mathsf{In}}\otimes|0\cdots0\rangle\big),
  \label{eq:deferred}
\end{equation}
where $|0\cdots0\rangle$ holds the fresh qubits and the record qubits.  We call $U_\Gamma$ the
\emph{deferred-measurement unitary} of $\Gamma$.

Next, the
\emph{records-Choi state} of $\Gamma$, which is simply the Choi state of the deferred measurement circuit, is
\[
  |\Gamma\rangle=\sum_{o\in\Ftwo^{\mathsf{Rec}}}|o\rangle_{\mathsf{Rec}}\otimes(K_o\otimes I_{\mathsf{In}'})|\Phi\rangle .
\]
Note the only reason we give this a name is to distinguish it from the Choi states of the single
branches $K_b$ that appear later (\Cref{lem:branch-choi}).

\begin{lemma}[Ancestries are stabilizers]
\label{lem:choi}
$|\Gamma\rangle$ is a stabilizer state on $\mathsf{Rec}\otimes\mathsf{Out}\otimes\mathsf{In}'$.  A
triple $(P_{\rm in},a,P_{\rm out})$ is an ancestry with sign $\lambda$ if and only if 
$\lambda\,Z^a\otimes W(P_{\rm out})\otimes W(P_{\rm in})^{\mathsf T}$ stabilizes $|\Gamma\rangle$. 
\end{lemma}

\begin{proof}
  By \eqref{eq:deferred}, $|\Gamma\rangle=(U_\Gamma\otimes I_{\mathsf{In}'})\big(|\Phi\rangle\otimes|0\cdots0\rangle\big)$ is a Clifford unitary applied to a stabilizer state, so it is a stabilizer state. Next, recall from the transpose trick that $(W(P_{\rm in})\otimes I)|\Phi\rangle=(I\otimes W(P_{\rm in})^{\mathsf T})|\Phi\rangle$. Then, saying $\lambda\,Z^a\otimes W(P_{\rm out})\otimes W(P_{\rm in})^{\mathsf T}$ stabilizing $|\Gamma\rangle$ is equivalent to saying $\sum_o\lambda(-1)^{\langle a,o\rangle}|o\rangle\otimes(W(P_{\rm out})K_oW(P_{\rm in})\otimes I)|\Phi\rangle=|\Gamma\rangle$.
Taking $ \langle o |$ on each side gives 
\begin{equation*}
  \lambda(-1)^{ \langle a, o \rangle} (W(P_{\rm out})K_oW(P_{\rm in})\otimes I)|\Phi\rangle = (K_o \otimes I ) | \Phi \rangle,
\end{equation*}
which must be true for every $o$. Since $| \Phi \rangle$ is full rank, this is equivalent to
\[
  \lambda(-1)^{\langle a,o\rangle}W(P_{\rm out})K_oW(P_{\rm in})=K_o,
\]
which is \eqref{eq:ancestry} after multiplying by $W(P_{\rm in})$ on the right.
\end{proof}

Hence, the
ancestries are exactly the stabilizers of $|\Gamma\rangle$ that are $Z$-type on the records.

\subsubsection{Time-sliced representatives}

We can decompose a circuit $\Gamma$ into layers, which are themselves circuits, with input ports being the qubits present before it and output ports of the qubits present after. The following lemma formally records the simple fact that the ancestries of a single layer record which elements of the input ISG commute with all measurements and hence propagate, and that the output ISG comprises these elements (which include propagated $Z$ stabilizers on the fresh qubits) modulo measured Paulis.

\begin{lemma}[Single-layer ancestries]
\label{lem:layer}
Let a layer add fresh qubits $f$ in the state $| 0 \rangle$, apply $U$ and measure Paulis $W(q_1),\dots,W(q_r)$.  Then $(S,a,S')$ is an
ancestry of the layer if and only if
\[
  S'=\overline U\big(S\oplus z_s\big)+\textstyle\sum_ia_iq_i
\]
for some $s\in\Ftwo^{f}$ such that $\overline U(S\oplus z_s)$ commutes with every $q_i$, where $z_s=(0|s)$ is the $Z$-pattern $s$ on the fresh qubits. 
\end{lemma}

\proofdeferred

The relationship between $S'$ and $\overline{U}(S \oplus z_s)$ allows us to give a convenient alternative characterization of the sign of a single-layer ancestry, which will be useful for proof later.

\begin{corollary}[Sign of a single-layer ancestry]
\label{cor:layer-sign}
In the setting of \Cref{lem:layer}, let $S'=R+\sum_ia_iq_i$ with $R=\overline U(S\oplus z_s)$ commuting with every
$q_i$, and define $c_1,c_2\in\{\pm1\}$ by
\[
  W(S')=c_1\,W(R)\textstyle\prod_iW(q_i)^{a_i},\qquad UW(S\oplus z_s)U^\dagger=c_2\,W(R).
\]
Then $(S,a,S')$ is an ancestry of the layer with sign $c_1c_2$.
\end{corollary}

\begin{proof}
The constants exist since commuting Weyl operators multiply to $\pm$ the Weyl operator of the sum, and a
Clifford conjugates a Weyl operator to $\pm$ a Weyl operator.  Write the Kraus operator of the layer as
$K_o=\Pi_oUJ$, where $J$ attaches the fresh qubits in $|0\rangle$ and $\Pi_o=\prod_i\frac12\big(I+(-1)^{o_i}W(q_i)\big)$
records the measurement outcomes.  Then $W(q_i)\Pi_o=(-1)^{o_i}\Pi_o$, the other factors of $\Pi_o$ commuting
with $W(q_i)$; hence $\prod_iW(q_i)^{a_i}\Pi_o=(-1)^{\langle a,o\rangle}\Pi_o$.  This gives
\[
  W(S')K_o=c_1W(R)\textstyle\prod_iW(q_i)^{a_i}\Pi_oUJ=c_1(-1)^{\langle a,o\rangle}W(R)\Pi_oUJ.
\]
Next, $W(R)$ commutes with $\Pi_o$, since $R$ commutes with every $q_i$, and $W(S\oplus z_s)J=JW(S)$, because $Z^s$
stabilizes $|0\rangle$.  Putting these together,
\[
\begin{aligned}
  c_1(-1)^{\langle a,o\rangle}W(R)\Pi_oUJ&=c_1(-1)^{\langle a,o\rangle}\Pi_oW(R)UJ
  =c_1c_2(-1)^{\langle a,o\rangle}\Pi_oUW(S\oplus z_s)J\\
  &=c_1c_2(-1)^{\langle a,o\rangle}\Pi_oUJ\,W(S)=c_1c_2(-1)^{\langle a,o\rangle}K_oW(S),
\end{aligned}
\]
which is \eqref{eq:ancestry} with sign $c_1c_2$.
\end{proof}

We next associate representative Paulis on the time-cuts of the circuit. This establishes the correspondence with the usual spacetime formalism \vcite{Delfosse_arXiv_2023_spacetime_codes,McEwen_Quantum_2023_time_dynamics}.

\begin{definition}[Time-sliced representative]
\label{def:sliced}
A \emph{time-sliced representative} of an ancestry $(P_{\rm in},a,P_{\rm out})$ of $\Gamma$ is a sequence of Paulis
$S_0=P_{\rm in},S_1,\dots,S_T=P_{\rm out}$, with $S_t$ on the qubits present at cut $t$, and a splitting $a=\sum_\ell a_\ell$
with $a_\ell$ supported on the measurements of layer $\ell$, such that $(S_{\ell-1},a_\ell,S_\ell)$ is an ancestry of layer $\ell$ for every $\ell$.  $S_t$ is its \emph{slice} at cut $t$.  On a
retired qubit the slices are constant after its retirement. We write a time-sliced representative as
$\big((S_t)_{t=0}^{T},(a_\ell)_{\ell=1}^{T}\big)$, or sometimes just $(S_t)$.
\end{definition}

The sliced representatives of all ancestries form a subspace of
$\bigoplus_t\Ftwo^{2Q_t}\oplus\Ftwo^{\mathsf{Rec}}$, with $Q_t$ the qubits present at cut $t$, cut out by the linear conditions of \Cref{lem:layer}. In the subsystem spacetime code of Ref.~\vcite{Pesah_arXiv_2025_ft_transformations}, which has no record coordinate, they correspond to the centralizer of the gauge group. By \Cref{lem:anc-space}(c), removing the inner slices maps it to $\mathcal A(\Gamma)$.

The next statement tells us that ancestries are formed by composing ancestries, which is simple, and can be decomposed into ancestries, which is surprisingly tedious.

\begin{lemma}[Ancestries factor through every cut]
\label{lem:sliced-exists}
Let $\Gamma=\Gamma_2\circ\Gamma_1$, and let $a=a_1+a_2$ with $a_i$ supported on the measurements of $\Gamma_i$.  Then
$(P_{\rm in},a,P_{\rm out})$ is an ancestry of $\Gamma$ if and only if there is a Pauli $S$ at the cut with
$(P_{\rm in},a_1,S)\in\mathcal A(\Gamma_1)$ and $(S,a_2,P_{\rm out})\in\mathcal A(\Gamma_2)$.
\end{lemma}

\begin{proof}
The if direction is given directly by composition via \Cref{lem:anc-space}(c). 

For the only if direction we work with records-Choi states.
We first write the records-Choi state of $\Gamma$ as that of $\Gamma_1$ followed by the deferred-measurement unitary of
$\Gamma_2$.  The ancestry is a stabilizer of the former (\Cref{lem:choi}). Pulling it back through the unitary gives a
stabilizer of the latter, from which we read off $S$ and the two ancestries.

For clarity, we name label every register that shows up. $\mathsf{In}$ and its copy $\mathsf{In}'$ are the input ports of $\Gamma$ and the reference register.  $\mathsf{Mid}$ forms the qubits present at the cut.  $\mathsf{Fr}_2$ denotes the fresh qubits added in $\Gamma_2$, with the output ports of $\Gamma$ being $\mathsf{Out}=\mathsf{Mid}\cup\mathsf{Fr}_2$. $\mathsf{Rec}_i$ are the record qubits of the measurements of $\Gamma_i$ respectively. The records-Choi states live on
\[
  |\Gamma_1\rangle\in\mathcal H_{\mathsf{Rec}_1}\otimes\mathcal H_{\mathsf{Mid}}\otimes\mathcal H_{\mathsf{In}'},\qquad
  |\Gamma\rangle\in\mathcal H_{\mathsf{Rec}_1}\otimes\mathcal H_{\mathsf{Rec}_2}\otimes\mathcal H_{\mathsf{Out}}\otimes\mathcal H_{\mathsf{In}'},
\]
and the deferred-measurement unitary $U_{\Gamma_2}$ of $\Gamma_2$ acts on $\mathsf{Mid}\otimes\mathsf{Fr}_2\otimes\mathsf{Rec}_2$,
which is $\mathsf{Out}\otimes\mathsf{Rec}_2$.  We write $U_{\Gamma_2}$ also for its extension by the identity on
$\mathsf{Rec}_1\otimes\mathsf{In}'$.

First, we can decompose the records-Choi state of $\Gamma$ as 
\begin{equation}
  |\Gamma\rangle=U_{\Gamma_2}\big(|\Gamma_1\rangle_{\mathsf{Rec}_1\mathsf{Mid}\mathsf{In}'}\otimes|0\cdots0\rangle_{\mathsf{Fr}_2\mathsf{Rec}_2}\big).
  \label{eq:choi-compose}
\end{equation}
We can inspect the stabilizers before and after $U_{\Gamma_2}$ to obtain the desired decomposition. Beginning with the before, the stabilizer group of
$|\Gamma_1\rangle\otimes|0\cdots0\rangle_{\mathsf{Fr}_2\mathsf{Rec}_2}$ is
\[
  \big\{\,h\otimes Z^c\ :\ h\text{ a stabilizer of }|\Gamma_1\rangle,\ c\in\Ftwo^{\mathsf{Fr}_2\cup\mathsf{Rec}_2}\big\},
\]
with $h$ on $\mathsf{Rec}_1\otimes\mathsf{Mid}\otimes\mathsf{In}'$ and $Z^c$ on $\mathsf{Fr}_2\otimes\mathsf{Rec}_2$.  These
operators form a complete stabilizer group. 

By \Cref{lem:choi}, the ancestry gives the stabilizer
\[
  g=\lambda\,Z^{a_1}_{\mathsf{Rec}_1}\otimes Z^{a_2}_{\mathsf{Rec}_2}\otimes W(P_{\rm out})_{\mathsf{Out}}\otimes W(P_{\rm in})^{\mathsf T}_{\mathsf{In}'}
\]
of $|\Gamma\rangle$.  By \eqref{eq:choi-compose}, $U_{\Gamma_2}^\dagger gU_{\Gamma_2}$ stabilizes
$|\Gamma_1\rangle\otimes|0\cdots0\rangle$.  Since $U_{\Gamma_2}$ is the identity on $\mathsf{Rec}_1\otimes\mathsf{In}'$,
\[
  U_{\Gamma_2}^\dagger gU_{\Gamma_2}=\lambda\,Z^{a_1}_{\mathsf{Rec}_1}\otimes W(P_{\rm in})^{\mathsf T}_{\mathsf{In}'}\otimes V,
  \qquad V=U_{\Gamma_2}^\dagger\big(Z^{a_2}_{\mathsf{Rec}_2}\otimes W(P_{\rm out})_{\mathsf{Out}}\big)U_{\Gamma_2},
\]
where $V$ is a Pauli on $\mathsf{Mid}\otimes\mathsf{Fr}_2\otimes\mathsf{Rec}_2$, because $U_{\Gamma_2}$ is Clifford.
By the previous step this operator equals $h\otimes Z^c$ for some $h$ and $c$.  Hence, $V=\pm W(S)_{\mathsf{Mid}}\otimes Z^c_{\mathsf{Fr}_2\mathsf{Rec}_2}$
for a Pauli $S$ on $\mathsf{Mid}$.  This $S$ is the Pauli at the cut. Comparing the factors on
$\mathsf{Rec}_1\otimes\mathsf{Mid}\otimes\mathsf{In}'$, we find that 
\[
  h=\pm\,Z^{a_1}_{\mathsf{Rec}_1}\otimes W(S)_{\mathsf{Mid}}\otimes W(P_{\rm in})^{\mathsf T}_{\mathsf{In}'}
\]
is a stabilizer of $|\Gamma_1\rangle$, so $(P_{\rm in},a_1,S)$ is an ancestry of $\Gamma_1$ by \Cref{lem:choi}.

It remains to show that $(S,a_2,P_{\rm out})$ is an ancestry of $\Gamma_2$.  Conjugating
the expression for $V$ back by $U_{\Gamma_2}$ gives, on $\mathsf{Out}\otimes\mathsf{Rec}_2$,
\[
  U_{\Gamma_2}\big(W(S)_{\mathsf{Mid}}\otimes Z^c_{\mathsf{Fr}_2\mathsf{Rec}_2}\big)U_{\Gamma_2}^\dagger
  =\pm\,Z^{a_2}_{\mathsf{Rec}_2}\otimes W(P_{\rm out})_{\mathsf{Out}} .
\]
Let $|\psi\rangle$ be a state of $\mathsf{Mid}$ and $o_2$ a record of $\Gamma_2$.  Using
$\langle o_2|Z^{a_2}=(-1)^{\langle a_2,o_2\rangle}\langle o_2|$ on $\mathsf{Rec}_2$, \eqref{eq:deferred} for $\Gamma_2$,
the identity above, and $Z^c|0\cdots0\rangle=|0\cdots0\rangle$ on $\mathsf{Fr}_2\otimes\mathsf{Rec}_2$,
\begin{align*}
  (-1)^{\langle a_2,o_2\rangle}\,W(P_{\rm out})\,K^{(2)}_{o_2}|\psi\rangle
  &=\big(\langle o_2|_{\mathsf{Rec}_2}\otimes I_{\mathsf{Out}}\big)\big(Z^{a_2}_{\mathsf{Rec}_2}\otimes W(P_{\rm out})_{\mathsf{Out}}\big)\,U_{\Gamma_2}\big(|\psi\rangle_{\mathsf{Mid}}\otimes|0\cdots0\rangle_{\mathsf{Fr}_2\mathsf{Rec}_2}\big)\\
  &=\pm\big(\langle o_2|_{\mathsf{Rec}_2}\otimes I_{\mathsf{Out}}\big)\,U_{\Gamma_2}\big(W(S)_{\mathsf{Mid}}\otimes Z^c_{\mathsf{Fr}_2\mathsf{Rec}_2}\big)\big(|\psi\rangle_{\mathsf{Mid}}\otimes|0\cdots0\rangle_{\mathsf{Fr}_2\mathsf{Rec}_2}\big)\\
  &=\pm\big(\langle o_2|_{\mathsf{Rec}_2}\otimes I_{\mathsf{Out}}\big)\,U_{\Gamma_2}\big(W(S)|\psi\rangle_{\mathsf{Mid}}\otimes|0\cdots0\rangle_{\mathsf{Fr}_2\mathsf{Rec}_2}\big)\\
  &=\pm\,K^{(2)}_{o_2}\,W(S)|\psi\rangle .
\end{align*}
The sign is the same for every $|\psi\rangle$ and every $o_2$, so
$W(P_{\rm out})K^{(2)}_{o_2}=\pm(-1)^{\langle a_2,o_2\rangle}K^{(2)}_{o_2}W(S)$ for every $o_2$.  This is
\eqref{eq:ancestry} for $(S,a_2,P_{\rm out})$, which is therefore an ancestry of $\Gamma_2$.
\end{proof}

\begin{corollary}[Every ancestry has a time-sliced representative]
\label{cor:sliced}
The map from time-sliced representatives to $\mathcal A(\Gamma)$ is surjective.
\end{corollary}
\begin{proof}
Apply \Cref{lem:sliced-exists} at every cut in turn. The resulting $S$'s form the time-sliced representative.
\end{proof}

\subsubsection{Faults and flips}

\begin{definition}[Flips]
\label{def:flips}
A fault set $F$ \emph{flips} the ancestry $\alpha=(P_{\rm in},a,P_{\rm out})$ if
$\langle a,m(F)\rangle+\omega\big(P_{\rm out},\varphi_{\rm out}(F)\big)=1$, with $m$ and $\varphi_{\rm out}$ as in
\Cref{lem:push}.  A deterministic parity \emph{fires} if it is flipped.
\end{definition}

Equivalently, $\alpha$ is an ancestry of the faulty circuit $\Gamma_F$ with sign $(-1)^f\lambda(\alpha)$, where $f=1$ if $F$
flips $\alpha$ and $f=0$ otherwise: by \Cref{lem:push}, $K^F_o=\zeta_F\,\varphi_{\rm out}(F)K_{o+m(F)}$, and moving
$W(P_{\rm out})$ past $\varphi_{\rm out}(F)$ and applying \eqref{eq:ancestry} at $o+m(F)$ gives
\[
  W(P_{\rm out})\,K^F_o=(-1)^{f}\,\lambda(\alpha)(-1)^{\langle a,o\rangle}\,K^F_o\,W(P_{\rm in}).
\]
This is why a flip is defined for every ancestry, whether or not its parity is fixed. For a deterministic parity, flipping means that the parity $a$ of the record differs from its fault-free value.  For an ancestry with $P_{\rm out}\neq I$ the second term accounts for the residual Pauli at the output. For a one-sided ancestry $(P_{\rm in},a,I)$ whose input Pauli is not fixed, the
parity then reports the opposite of the value of $W(P_{\rm in})$ (a measurement error).

\subsubsection{Branch maps of a circuit with input ports}
\label{sec:branch}

We have now established the basic properties of ancestry, which is really simply a way to frame the usual results of various spacetime formalisms that is convenient for our work. The spacetime code usually deals with Clifford circuits, for which the specific outcomes $o$ only matter up to a Pauli frame, and one rarely bothers with the details of a single record. In this supplement, the input of the eventual circuit of interest is a non-stabilizer state $| \chi \rangle$, and the experiment postselects. This will require us to look at the notion of a harmful fault on the level of an individual branch $b$, which is some outcome of the circuit. 

We first establish a basic property. For a record $b$, we call $K_b$ the \emph{branch map}, and we say $b$ is \emph{admissible} if $K_b\neq0$ (i.e. we could observe $b$ in a noiseless run of the circuit for some input).
The Choi state is related to the records-Choi state via 
\begin{equation*}
  (K_b\otimes I)|\Phi\rangle=(\langle b|_{\mathsf{Rec}}\otimes I)|\Gamma\rangle.
\end{equation*}

\begin{lemma}[Branches]
\label{lem:branch-choi}\leavevmode
\begin{enumerate}[label=(\alph*),nosep]
  \item A record $b$ is admissible if and only if it satisfies every deterministic parity.
  \item For admissible $b$, the stabilizer group of the Choi state of $K_b$ is
  $\{\lambda(\alpha)(-1)^{\langle a,b\rangle}W(P_{\rm out})\otimes W(P_{\rm in})^{\mathsf T}:\ \alpha=(P_{\rm in},a,P_{\rm out})\in\mathcal A(\Gamma)\}$.
\end{enumerate}
\end{lemma}

\begin{proof}
\leavevmode\par\noindent (a) \emph{Admissible records satisfy every deterministic parity.}  If $b$ violates a deterministic
parity $\alpha$, then \eqref{eq:ancestry} at $o=b$ gives $K_b=-K_b=0$.

\emph{Records that satisfy every deterministic parity are admissible.}  The probability of $b$ is $\langle b|\rho_{\mathsf{Rec}}|b\rangle$, where the reduced state on the record register, $\rho_{\mathsf{Rec}}$, is
proportional to the sum of the stabilizers of $|\Gamma\rangle$ supported on $\mathsf{Rec}$.  Only the $Z$-type ones
have nonzero diagonal; by \Cref{lem:choi} they are the $g_\alpha=\lambda(\alpha)Z^a$ of the deterministic parities $\alpha=(I,a,I)$, and
they form a group $H$ under multiplication.  The record $b$ labels the function
$\chi_b:H\to\{\pm1\}$, $\chi_b(g_\alpha)=\langle b|g_\alpha|b\rangle=\lambda(\alpha)(-1)^{\langle a,b\rangle}$, evaluated on the elements $g_\alpha$
of $H$; it is a character of $H$, since $|b\rangle$ is a common eigenvector of the diagonal operators in $H$.  The
probability of $b$ is proportional to $\sum_{g\in H}\chi_b(g)$, which is nonzero exactly when $\chi_b$ is trivial,
that is, when $b$ satisfies every deterministic parity.
\par\noindent (b) Measuring the record qubits of $|\Gamma\rangle$ in the $Z$ basis with outcome $b$ leaves
$|b\rangle\otimes(K_b\otimes I)|\Phi\rangle$.  By the stabilizer update rule, the stabilizer group after the measurement is generated by the
$\pm Z_i$ on $\mathsf{Rec}$ and by the elements of the stabilizer group of $|\Gamma\rangle$ that commute with every $Z_i$, that is, those that are
$Z$-type on $\mathsf{Rec}$.  The stabilizers of the Choi state of $K_b$ are the parts on
$\mathsf{Out}\otimes\mathsf{In}'$ of these, with the signs fixed by $b$.  By \Cref{lem:choi} they are as
stated.
\end{proof}

Taking a step back, the perspective we will take in later sections is that a circuit can be said to project the input state onto some input code, and then map it to an output code. The $\mathsf{Stay}$ and $\mathsf{Grow}$ experiments act on the same code, but map their inputs to different codes. Up to signs, these codes depend on the exact branch $b$. The rest of this section tries to make this intuition about input and output codes precise.

To study the input code, we can look at the one-sided ancestries, open on the input. Let us fix an admissible record $b$. Setting $o=b$ in
\eqref{eq:ancestry} gives
\begin{equation}
  W(P_{\rm out})K_b=\lambda(\alpha)(-1)^{\langle a,b\rangle}K_bW(P_{\rm in})\qquad\text{for every ancestry }\alpha.
  \label{eq:branch-identity}
\end{equation}
We can classify the input Pauli space by the ancestries they belong to.
\begin{itemize}[nosep]
  \item \emph{Measured.}  If $\alpha=(P_{\rm in},a,I)$, put $g=\lambda(\alpha)(-1)^{\langle a,b\rangle}W(P_{\rm in})$.
  Then \eqref{eq:branch-identity} reads $K_bg=K_b$, or equivalently,
  \[
    K_b=K_b\,\tfrac12(I+g).
  \]
  This tells us that the circuit projects into the $+1$ eigenspace of $g$, which is of course a function of $b$. These operators $g$ hence define a code space that the circuit projects onto.
  \item \emph{Carried.}  If $\alpha=(P_{\rm in},a,P_{\rm out})$ with $P_{\rm out}\neq I$, and $P_{\rm in}$ is not
  measured, then \eqref{eq:branch-identity} reads $K_bW(P_{\rm in})=s\,W(P_{\rm out})K_b$ with
  $s=\lambda(\alpha)(-1)^{\langle a,b\rangle}$: applying $W(P_{\rm in})$ before the circuit is the same as applying
  $s\,W(P_{\rm out})$ after it. These give the logical degrees of freedom that can be carried through the circuit, and hence also the undetectable errors, with the sign $s$ coming from the Pauli frame of the branch.
  \item \emph{Destroyed.}  If $P_{\rm in}$ is the input of no ancestry, \Cref{lem:branch}(b) below shows that it
  anticommutes with some measured $g$.  Applying $W(P_{\rm in})$ to the input then flips the value of $g$. This then corresponds to an error that one can detect.
\end{itemize}
The measured Paulis form a subspace, and the inputs of all ancestries form a larger subspace
(\Cref{lem:anc-space}(b)); neither depends on $b$.  So the three classes are the stabilizers, the nontrivial logical operators and the detectable errors of a code on the input ports. This gives the branch code, which we can now define. 

\begin{definition}[Input-port stabilizers and branch code]
\label{def:branch}
Let $b$ be an admissible record.  The \emph{input-port stabilizers} at $b$, the measured Paulis, are
\[
  S_C(b)=\{\lambda(\alpha)(-1)^{\langle a,b\rangle}W(P_{\rm in}):\alpha=(P_{\rm in},a,I)\in\mathcal A\}.
\]
The \emph{branch code} $C(b)$ is the common $(+1)$-eigenspace of $S_C(b)$ on the input ports, with projector
$\Pi_{C(b)}$.  The parities $a$ of the ancestries $(P_{\rm in},a,I)$, with $P_{\rm in}$ arbitrary, form a subspace
$\mathcal Q_0\subseteq\Ftwo^{\mathsf{Rec}}$, the \emph{branch-code parities}.  Taking $P_{\rm in}=I$ shows that it
contains the deterministic parities.
\end{definition}

We now consider the output side, which mirrors the input side with the one-sided ancestries open on the output.  We
classify the output Paulis in exactly the same way.
\begin{itemize}[nosep]
  \item \emph{Prepared.}  If $\alpha=(I,a,P_{\rm out})$, put $g=\lambda(\alpha)(-1)^{\langle a,b\rangle}W(P_{\rm out})$.
  Then \eqref{eq:branch-identity} reads $gK_b=K_b$, or equivalently,
  \[
    K_b=\tfrac12(I+g)\,K_b.
  \]
  This tells us that the output of the circuit is prepared in the $+1$ eigenspace of $g$, which hence define a code space for the output.
  \item \emph{Carried.}  If $\alpha=(P_{\rm in},a,P_{\rm out})$ with $P_{\rm in}\neq I$, and $P_{\rm out}$ is not
  prepared, then as on the input side applying $s\,W(P_{\rm out})$ after the circuit is the same as applying
  $W(P_{\rm in})$ before it, with $s=\lambda(\alpha)(-1)^{\langle a,b\rangle}$.  These are the logical operators of the
  output code, the images of the carried input Paulis.
  \item \emph{Detectable.}  If $P_{\rm out}$ is the output of no ancestry, \Cref{lem:branch}(b) below shows that it
  anticommutes with some prepared $g$.  Applying $W(P_{\rm out})$ after the circuit takes the output out of the $+1$
  eigenspace of $g$, and a later measurement of $g$ would detect it.
\end{itemize}
In similar fashion to the input, the prepared Paulis form a subspace, and the outputs of all ancestries form a larger subspace
(\Cref{lem:anc-space}(b)); neither depends on $b$. The mirroring between the input and output space can be understood by taking adjoints, $gK_b=K_b$ is
$K_b^\dagger g=K_b^\dagger$, so the prepared Paulis of $K_b$ are the measured Paulis of $K_b^\dagger$ --- this is exactly  what the record
would learn about the output if the circuit were run backwards. 

The mirrored definition follows. 

\begin{definition}[Output-port stabilizers]
\label{def:branch-out}
Let $b$ be an admissible record.  The \emph{output-port stabilizers} at $b$, the prepared Paulis, are
\[
  S_{\rm out}(b)=\{\lambda(\alpha)(-1)^{\langle a,b\rangle}W(P_{\rm out}):\alpha=(I,a,P_{\rm out})\in\mathcal A\}.
\]
\end{definition}

Put together, we can think about a branch as mapping one code to another. It
projects the input onto the branch code and maps it isometrically onto the code of the prepared Paulis, with the
carried ancestries matching the logical operators of the two (\Cref{lem:branch}(c) below).  The two codes encode
the same number of qubits. This can be intuited from the fact that their logical qubits both come from the same objects, i.e. two-sided ancestries. The final result of this section characterizes this fact explicitly.

\begin{lemma}[Branch maps]
\label{lem:branch}
Let $b$ be admissible.
\begin{enumerate}[label=(\alph*),nosep]
  \item $S_C(b)$ and $S_{\rm out}(b)$ are groups not containing $-I$, and hence are stabilizer groups. Their unsigned groups do not depend on $b$.
  \item The inputs of ancestries are exactly the Paulis that commute with $S_C$, and the outputs of ancestries
  are exactly the Paulis that commute with $S_{\rm out}$.  Moreover
  $n_{\mathsf{In}}-\dim S_C=n_{\mathsf{Out}}-\dim S_{\rm out}$.
  \item $K_b=c_bV_b\Pi_{C(b)}$ with $c_b>0$ and $V_b$ an isometry from $C(b)$ whose image is the common fixed space of
  $S_{\rm out}(b)$.
\end{enumerate}
\end{lemma}

\begin{proof}
The statements work by reading off the Choi state of the branch $K_b$.  The Choi state of $K_b$ is
\[
  |K_b\rangle=(K_b\otimes I_{\mathsf{In}'})|\Phi\rangle\in\mathcal H_{\mathsf{Out}}\otimes\mathcal H_{\mathsf{In}'}.
\]
We write
$\mathcal S$ for its stabilizer group, and $\mathcal S_{\mathsf{Out}}$, $\mathcal S_{\mathsf{In}'}$ for the subgroups of
elements that act as the identity on $\mathsf{In}'$, respectively on $\mathsf{Out}$.  By \Cref{lem:branch-choi}(b),
the elements of $\mathcal S$ are the
$\lambda(\alpha)(-1)^{\langle a,b\rangle}W(P_{\rm out})_{\mathsf{Out}}\otimes W(P_{\rm in})^{\mathsf T}_{\mathsf{In}'}$
for ancestries $\alpha=(P_{\rm in},a,P_{\rm out})$.  Taking $P_{\rm in}=I$, respectively $P_{\rm out}=I$, gives
\[
  \mathcal S_{\mathsf{Out}}=S_{\rm out}(b)\otimes I_{\mathsf{In}'},\qquad
  \mathcal S_{\mathsf{In}'}=I_{\mathsf{Out}}\otimes S_C(b)^{\mathsf T},
\]
with $S_C(b)^{\mathsf T}$ the transposed elements of $S_C(b)$.
Since $\mathcal S$ does not contain $-I$, the sign of each of its elements is fixed by its unsigned Pauli. We can
therefore identify $\mathcal S$ with a subspace of $\Ftwo^{2\mathsf{Out}}\oplus\Ftwo^{2\mathsf{In}'}$, with elements
$(u,v)$, and dimensions of stabilizer groups are taken in this sense. In particular $\dim\mathcal S=n_{\mathsf{Out}}+n_{\mathsf{In}}$.

\par\noindent (a) $\mathcal S_{\mathsf{Out}}$ and $\mathcal S_{\mathsf{In}'}$ are subgroups of the stabilizer group
$\mathcal S$, so they are groups and do not contain $-I$.  Hence so are $S_{\rm out}(b)$ and $S_C(b)$. Their unsigned groups are the inputs and the outputs of the one-sided ancestries, which do not involve $b$.

\par\noindent (b) We count dimensions, with $n_{\mathsf{In}}$ and $n_{\mathsf{Out}}$ the numbers of input and output
ports. For a pure stabilizer state, the reduced state on $\mathsf{Out}$ is
$2^{-\dim\mathcal S_{\mathsf{Out}}}\sum_{g\in\mathcal S_{\mathsf{Out}}}g$, of rank
$2^{n_{\mathsf{Out}}-\dim\mathcal S_{\mathsf{Out}}}$, and likewise on $\mathsf{In}'$.  The two reduced states of a pure
state have the same rank, so
\begin{equation}
  n_{\mathsf{Out}}-\dim S_{\rm out}=n_{\mathsf{In}}-\dim S_C,
  \label{eq:branch-count}
\end{equation}
which is the last statement of (b).  Now the inputs of ancestries are the transposed $\mathsf{In}'$-parts of the
elements of $\mathcal S$.  Each such part commutes with every element of $\mathcal S_{\mathsf{In}'}$. Transposition preserves
commutation, so every input of an ancestry commutes with $S_C$.  For the converse we count dimensions.  The
$\mathsf{In}'$-parts are the image of the projection
\[
  \rho_{\mathsf{In}'}:\mathcal S\to\Ftwo^{2\mathsf{In}'},\qquad (u,v)\mapsto v,
\]
which is linear, with kernel $\mathcal S_{\mathsf{Out}}$. By rank--nullity, the image has dimension
\[
  \dim\mathcal S-\dim\mathcal S_{\mathsf{Out}}
  =n_{\mathsf{Out}}+n_{\mathsf{In}}-\dim S_{\rm out}
  =2n_{\mathsf{In}}-\dim S_C,
\]
using \eqref{eq:branch-count}.  This is the dimension of the space
of Paulis on $\mathsf{In}$ that commute with $S_C$, so the two spaces must agree.  The same argument with $\mathsf{Out}$ and
$\mathsf{In}'$ exchanged gives the statement for outputs.

\par\noindent (c) The projector term follows directly from the discussion above \Cref{def:branch}. 

Next, let $W(P_{\rm in})$ be a Pauli on $\mathsf{In}$ that commutes with $S_C$.  By (b) there is an
ancestry $(P_{\rm in},a,R)$, and \eqref{eq:branch-identity} gives $W(R)K_b=\pm K_bW(P_{\rm in})$.  Taking adjoints,
$W(P_{\rm in})K_b^\dagger=\pm K_b^\dagger W(R)$ with the same sign, so
\[
  W(P_{\rm in})\,K_b^\dagger K_b=\pm K_b^\dagger W(R)K_b=K_b^\dagger K_b\,W(P_{\rm in}).
\]
So $K_b^\dagger K_b$, which is an operator on $\mathsf{In}$ supported on $C(b)$, commutes with every logical Pauli of $C(b)$.
The logical Paulis act irreducibly on $C(b)$, so by Schur's lemma \vcite{DummitFoote_2004_abstract_algebra} $K_b^\dagger K_b=c_b^2\Pi_{C(b)}$ for some $c_b>0$, which is nonzero because
$K_b\neq0$.  Hence $V_b=K_b/c_b$ is an isometry from $C(b)$.

Finally, the image.  An ancestry $(I,a,P_{\rm out})$ gives, by \eqref{eq:branch-identity}, $gK_b=K_b$ for the
corresponding $g\in S_{\rm out}(b)$, so the image of $V_b$ lies in the stabilized space of $S_{\rm out}(b)$ on
$\mathsf{Out}$.  The image has dimension $\dim C(b)=2^{n_{\mathsf{In}}-\dim S_C}$, and the fixed space has dimension
$2^{n_{\mathsf{Out}}-\dim S_{\rm out}}$.  These agree by \eqref{eq:branch-count}, so the image is the whole fixed space.

\end{proof}

The last statement (c) above makes the perspective of mapping from input to output code precise: it says that what a branch does is project onto the input code space and then map isometrically into the output code space. The projector part allows us to work with non-Clifford states --- given $| \chi \rangle$ the circuit keeps $\Pi_{C(b)}|\chi\rangle$. Finally, we should mention that (c) is the form in which Sec.~\ref{sec:general} compares the branches of $\mathsf{Grow}$ and $\mathsf{Stay}$. Part (c) is essentially the single-outcome case of the normal form of stabilizer circuits in \vcite[Thm.~4.2]{Kliuchnikov_arXiv_2023_stabilizer_verification} (see also Ref.~\vcite{Beverland_arXiv_2024_ft_stabilizer_channels}). The main additional content here is that the two codes are directly given by the one-sided signed ancestries.

\subsection{Lifting ancestries}
\label{sec:lifting}

In this section, we will describe how one can lift circuits. We work with a restricted picture, where a circuit is lifted layer by layer, via the connectivity induced by two-qubit gates. As described, the lift of the code may be non-strict, along a Tanner multigraph. For the purposes of this work, we only need strict lifts of circuits, i.e. where every gate of the lifted circuit lies over exactly one gate of the base circuit, such that the lifted circuit covers the base circuit location by location. This is compatible with a non-strict lift of the code, since two gates between the same pair of qubits at different times are distinct gates of the circuit. Note that more general non-strict lifts of circuits may need additional assumptions to remain circuits. The statements in this section all follow from the statements of the companion paper collected in Sec.~\ref{sec:companion}. We remark that their proofs are straightforward once the larger machinery of lifts is established; without that, they likely distract, and are uninformative for the main theorem. As such, while the statements we give are precise in the context of this work, we have chosen to provide only sketches of the proofs, deferring to the companion work for a more systematic exposition.

We begin by describing quite generally the kinds of circuit we want to lift, and then point out that this leads to ancestries being lifted and projected in quite a natural way. 

\paragraph*{Setup.} 

Let $C$ be a CSS code and $\widetilde C$ a lift of $C$ of degree $h$ along a Tanner multigraph $\widehat T$ (\ref{A:lift}). A \emph{round} is a Clifford circuit on the data qubits of $C$ and possibly some ancillas. In a round, we take each ancilla to be freshly provided, measured in a single-qubit Pauli basis, and subsequently retired. Analogous to (\ref{A:lift}), we can define a \textit{lift} of a round by identifying each qubit $v$ with a fiber of $h$ copies $(v, a)$. We identify each gate $g$ in the round acting on qubits $v_1, \dots, v_k$ with the $h$ gates $g$ acting on $(v_1,\nu_1(a)),\dots,(v_k,\nu_k(a))$, $a\in[h]$, for some permutations $\nu_1,\dots,\nu_k$ of $[h]$. Preparation and measurement are directly identified with $h$ copies of preparation and measurement. A simple example is provided in Fig.~\ref{fig:lift}(c,d) of the main text. Since a schedule is a round, this describes a lift of a schedule, in the sense of \ref{A:schedule}. Note that the correctness of the lifted round (as a syndrome extraction schedule) depends on the choice of permutations $\nu$. We do not need to assume correctness for the material of this section.

A \emph{segment} $\Sigma$ is a sequence of rounds followed, optionally, by a noiseless readout that measures
every check of $C$ and the elements of a chosen set $\mathcal O$, possibly empty, of commuting logical Paulis
of $C$. The input and output ports of $\Sigma$ are the data qubits at the start and the data qubits together with retired ancillas at the end.

Finally, for a given set of lifts of each round, we take the \textit{lifted segment} $\widetilde\Sigma$ to run the lifted rounds. If $\widetilde{C}$ is valid (\ref{A:lift}) and $\Sigma$ has a readout, then $\widetilde\Sigma$ measures every check of $\widetilde C$ and $\tau O$ for every $O\in\mathcal O$. We say each measurement of $\Sigma$ has \textit{copies} in $\widetilde{\Sigma}$, whether these are measurements of checks or logicals. A measurement of an ancilla or a check has $h$ copies, while a logical $O\in\mathcal O$ has the single copy $\tau O$. 

\paragraph*{Copy and sum.}  Lifting induces two important maps. As in \ref{A:maps}, $\tau$ copies a Pauli vector on the qubits of $\Sigma$ to every element of each fiber and $\pi$ sums over fibers, the fiber of an ancilla being its $h$ copies. All sums are carried out mod $2$. For every Pauli vector $u$ on the qubits of $\Sigma$, $\pi\tau u=h\,u$ over $\Ftwo$, so that $\pi\tau$ is the identity at odd $h$. We  also have $\omega(\tau u,w)=\omega(u,\pi w)$, so these maps are adjoint under the symplectic inner product. On Pauli operators, $\tau\big(W(u)\big)=W(\tau u)$. 

Both $\pi$ and $\tau$ act fiber by fiber, so they
restrict to any set $A$ of qubits of $\Sigma$ and its lift $\widetilde A=A\times[h]$.  The sets we use are the qubits
at a cut and the input and output ports, where we recall that the cuts and ports of $\widetilde\Sigma$ are the lifts of the cuts and ports of $\Sigma$
(\ref{A:rounds}(a)). In particular, $\pi\widetilde S_t$, $\tau S$, $\tau S'$ below can be thought of as Pauli vectors on the
corresponding sets.  For each measured $q$ with
copies $\tilde q_1,\dots$, at odd $h$,
\begin{equation}
  \textstyle\prod_kW(\tilde q_k)=W(\tau q),\qquad \pi\tilde q_k=q\ \text{ for each }k.
  \label{eq:lift-measured}
\end{equation}
For an ancilla this is immediate. For a check of the readout it is \ref{A:intertwining}, and for $O\in\mathcal O$ it is $\pi\tau O=O$, since $h$ is odd.

A similar map acts on the records, where
$\pi_{\rm rec}:\Ftwo^{\widetilde{\mathsf{Rec}}}\to\Ftwo^{\mathsf{Rec}}$ sums the outcomes of the copies of each
measurement, and $\tau_{\rm rec}=\pi_{\rm rec}^{\mathsf T}$ copies a parity to all copies. The locations of the lifted rounds, as well as how $\tau$ and $\pi$ interact with a lifted Clifford unitary, are given by (\ref{A:rounds}). (\ref{A:rounds}a) says that the locations of a lifted round are the copies $(v,a)$ of the locations $v$ of the round, and (\ref{A:rounds}b) says that $\overline{\widetilde U}\tau=\tau\overline U$ and $\pi\overline{\widetilde U}=\overline U\pi$, and that at odd $h$ the copy $\tau$ also carries the sign.

Next, to deal with fault tolerance, we make the observation that ancestries also lift. It is worth giving some intuition as to why. Ancestries are objects that flow through gates (in the sense of a Pauli flow). A lifted gate is $h$ copies of a base gate, which locally to each wire, looks the same as the unlifted gate. A copied Pauli $\tau S$ is the same on every element of each fiber, so it flows in exactly the same way, albeit internally twisted by the permutations. Hence, lifting does not essentially change the flow of $\tau S$. While lifting may introduce new ancestries, this tells us that the ancestries of the base circuit are all inherited by the lifted circuit -- more glibly, $\pi, \tau$ are blind to the twisting that makes the lifted circuit a new circuit. This picture of course only holds immediately in the unitary case. The proof sketches
below check that it survives measurements and the introduction of fresh qubits.

We will now state two results, which amount to the fact that ancestries of the base circuit are inherited (non-surjectively) by the lifted circuit, and ancestries of the circuit can be projected (non-injectively) onto ancestries of the base circuit. Both statements are proved on the circuits layer by layer, which is enabled by the fact that, via \Cref{lem:sliced-exists} and \Cref{lem:anc-space}(c), ancestries are compositions of single-layer ancestries, and as discussed above, in this setting, layers of $\widetilde\Sigma$ are the lifts of those of $\Sigma$. By
\Cref{lem:layer,cor:layer-sign}, $(S,a,S')$ is an ancestry of a layer, with sign $c_1c_2$, exactly when
\begin{equation*}
  S'=R+\textstyle\sum_ia_iq_i,\qquad R=\overline U(S\oplus z_s)\ \text{ commuting with every }q_i ,
\end{equation*}
where $c_2$ is the sign of $UW(S\oplus z_s)U^\dagger$ and $c_1$ the sign of the product. The proofs check that this form holds in the other (lifted or base) layer.

\begin{proposition}[Ancestries copy]
\label{prop:lift-copy}
Let $h$ be odd.  If $(S,a,S')$ is an ancestry of $\Sigma$, then $(\tau S,\tau_{\rm rec}a,\tau S')$ is an ancestry of
$\widetilde\Sigma$ with the same sign.
\end{proposition}

\begin{proof}[Sketch]
For one layer, with the notation above:
\begin{enumerate}[label=(\roman*),nosep]
  \item \emph{Rotated part.}  The fresh qubits of the lifted layer are the copies of $f$, so $\tau R=\overline{\widetilde
  U}(\tau S\oplus z_{\tau s})$, with the same sign $c_2$ by \ref{A:rounds}(b), since $h$ is odd.
  \item \emph{Commutation.}  $\omega(\tau R,\tilde q_k)=\omega(R,\pi\tilde q_k)=\omega(R,q_i)=0$ by \eqref{eq:lift-measured}.
  \item \emph{Measured part.}  $\tau S'=\tau R+\sum_{i,k}a_i\tilde q_{i,k}$ by \eqref{eq:lift-measured}, with the
  same phase $c_1$: if $W(u)W(v)=c\,W(u+v)$ with $c=\pm1$, then $W(\tau u)W(\tau v)=c^hW(\tau(u+v))=c\,W(\tau(u+v))$.
\end{enumerate}
So $(\tau S,\tau_{\rm rec}a,\tau S')$ has the form above in the lifted layer, with sign $c_1c_2$.
\end{proof}

\begin{proposition}[Ancestries push down]
\label{prop:lift-push}
Let $h$ be odd.  If $(\widetilde S,\tilde a,\widetilde S')$ is an ancestry of $\widetilde\Sigma$, then
$(\pi\widetilde S,\pi_{\rm rec}\tilde a,\pi\widetilde S')$ is an ancestry of $\Sigma$.
\end{proposition}

\begin{proof}[Sketch]
Take a time-sliced representative $\big((\widetilde S_t),(\tilde a_\ell)\big)$ of the ancestry (\Cref{cor:sliced}).
It suffices that $\big((\pi\widetilde S_t),(\pi_{\rm rec}\tilde a_\ell)\big)$ is one in $\Sigma$, which is checked layer by layer.
For one layer, write $\widetilde S'=\widetilde R+\sum_{i,k}\tilde a_{i,k}\tilde q_{i,k}$ as above, and apply $\pi$:
\begin{enumerate}[label=(\roman*),nosep]
  \item $\pi\widetilde R=\overline U(\pi\widetilde S\oplus z_{\pi\tilde s})$, by $\pi\overline{\widetilde U}=\overline U\pi$
  (\ref{A:rounds}(b));
  \item $\omega(\pi\widetilde R,q_i)=\omega(\widetilde R,\tau q_i)=\sum_k\omega(\widetilde R,\tilde q_{i,k})=0$, by
  \eqref{eq:lift-measured};
  \item $\pi\widetilde S'=\pi\widetilde R+\sum_i(\pi_{\rm rec}\tilde a)_iq_i$, since $\pi\tilde q_{i,k}=q_i$.
\end{enumerate}
By \Cref{lem:layer} this is an ancestry of the base layer.  No signs are tracked.
\end{proof}

\subsection{Experiments}
\label{sec:experiments}

For concreteness, we recall the general cultivation experiment \vcite{Gidney_arXiv_2024_cultivation} that this section tries to formalize, together with the rules for evaluating it. Below, we point to the language this section uses for each of its stages.
\begin{enumerate}[label=(\arabic*),nosep]
  \item \emph{Injection and cultivation.}  A circuit prepares a magic state encoded in a code $C$ and checks it
  repeatedly, using real non-Clifford gates. A run is discarded unless every check passes. This is the
  prefix $K$ (\Cref{def:prefix}). We handle the non-Clifford gates through its Clifford skeleton (\Cref{lem:skeleton}), and the passing runs are given by the acceptance set $\mathsf{Acc}_K$.
  \item \emph{Escape.} We next perform some kind of error correction on the encoded state. In $\mathsf{Stay}$ the state stays in
  $C$ for $r$ rounds of syndrome extraction (\Cref{def:stay}).  In $\mathsf{Grow}$ it is grown in place into the
  lift $\widetilde C$: Bell pairs are prepared on the extra sheets, and we perform rounds of the lifted syndrome extraction
  schedule (\Cref{def:grow}).
  \item \emph{Final readout.}  A noiseless readout of the checks and of a readout set $\mathcal O$
  (\Cref{def:readout}) stands in for the later stages of a protocol, like the ideal decoder of
  \vcite{BaladaGaggioli_arXiv_2026_cultivation_limits}. This completes the detectors.
  \item \emph{Judgement.}  The magic state sits on the tracked qubits (\Cref{def:tracked}).  A fault set is
  harmful if a run that it reaches is accepted and leaves a wrong tracked state (\Cref{def:harmful}).
\end{enumerate}
Note the last two stages are just bookkeeping devices. The language in this section is general enough to describe memory or other experiments as well, but we do not explore that here.

\subsubsection{Prefixes and their skeletons}

In cultivation, the prefix is stage (1): injection and cultivation, with their postselection.

\begin{definition}[Prefix]
\label{def:prefix}
A \emph{prefix on $C$} is a circuit $K$ whose output ports include the $n$ data qubits of $C$.  Its other output
ports, including its retired qubits, are \emph{$K$'s spent qubits}. They are retired when $K$ ends.  $K$ may
contain non-Clifford unitaries, provided each is applied without feedforward, and it may postselect. We assume that $K$ has no input ports, so that it only starts from fresh qubits.
\end{definition}

$K$'s spent qubits are the same in $\mathsf{Stay}(K)$ and $\mathsf{Grow}(K)$ below and are not touched after $K$; every map between the two experiments that we define acts on them as the identity, and we do not mention them again.

\paragraph*{The skeleton.}  Following Ref.~\vcite{BaladaGaggioli_arXiv_2026_cultivation_limits}, we replace each non-Clifford unitary $G_j$ of $K$ by its \textit{injection gadget}. This is a Clifford circuit that consumes an ideal resource state $|\chi_j\rangle$ on new input qubits, referred to as the \emph{resource ports}, and measures some qubits, with
postselection on outcomes for which the gadget applies $G_j$. For a diagonal gate on $k$ qubits, we have $|\chi_j\rangle =G_j|+\rangle^{\otimes k}$. For any other unitary, we use its Choi state. The result is a Clifford circuit $K^{\rm sk}$, the \emph{skeleton}, whose input ports are the resource ports, and
whose records are $K$'s outcomes together with the gadget outcomes.  Its locations are the same as those of $K$, with a fault at a location of a non-Clifford gate becoming the corresponding Pauli fault of the skeleton. Note that a Clifford prefix is its own skeleton. The gadgets may be described explicitly. However, in practice we will only need the description of \Cref{lem:skeleton}, and we refer the interested reader to  Eq.~(1) and Prop.~16 of Ref.~\vcite{BaladaGaggioli_arXiv_2026_cultivation_limits} for details on what the gadgets look like.

\paragraph*{Input.}  Let $|\chi\rangle=\bigotimes_j|\chi_j\rangle$ be the product of the resource states. It is the \emph{input} of the skeleton.  All other qubits in $K$, as well as the measured qubits of the gadgets, are regarded as fresh qubits prepared in $|0\rangle$. This has the clean effect of moving all magic to the input, and keeping the circuit itself completely Clifford. We distinguish this input, which is fixed for the procedure, from an input port, which takes any state of the right size. We only consider prefixes with no input ports, and everything below is for this input. The input ports of the skeleton, and of both experiments built on it, are the resource ports, so the branch codes $C(b)$ of \Cref{def:branch} are codes on the resource ports. 

\paragraph*{Acceptance.}  In a cultivation protocol, $K$ must postselect; we only keep a run if its outcomes pass.  We record this as an \emph{acceptance set} $\mathsf{Acc}_K$, which is a set of records of $K^{\rm sk}$, specified along with $K$ (the same circuit with a different postselection rule is a different prefix), and subject to two conditions:
\begin{enumerate}[label=(\roman*),nosep]
  \item every gadget outcome has its postselected value;
  \item each record has positive probability for $|\chi\rangle$ in the fault-free skeleton.
\end{enumerate}
Note that condition (ii) only excludes records that can never occur.  One could have $K$ postselect only on parities that are
deterministic for the input, in which case $\mathsf{Acc}_K$ is every record satisfying (i) and (ii). We could also postselect on
other measurements, such as checks whose values depend on the non-Clifford gates, to get a smaller set.  

The following statement, largely borrowed from the formalism of Ref.~\vcite{BaladaGaggioli_arXiv_2026_cultivation_limits}, allows us to effectively work only with the Clifford skeleton.

\begin{lemma}[Real circuit and skeleton]
\label{lem:skeleton}
Let $r$ be a record of $K^{\rm sk}$ whose gadget outcomes have their postselected values, and $r|_K$ its
restriction to the outcomes of $K$.  For every fault set $F$ of $K$, with $F$ also denoting its image in the
skeleton,
\[
  K^{{\rm sk},F}_r|\chi\rangle=c\,|\psi^F_K(r|_K)\rangle\otimes|s\rangle,
\]
where $|\psi^F_K(r|_K)\rangle=K^F_{r|_K}$ is the unnormalized output state of $K$ for the record $r|_K$
with faults $F$ (since $K$ has no input ports, its Kraus operators are just vectors),
and where $|s\rangle$ is a fixed product state of the gadgets' measured qubits, and $c=\prod_jc_j>0$ with
$c_j=2^{-k_j/2}$ for a diagonal $G_j$ on $k_j$ qubits and $c_j=2^{-k_j}$ otherwise.  In particular $c$ and
$|s\rangle$ depend on neither $F$ nor $r$.
\end{lemma}

\proofdeferred

From now on we work with the skeleton and write $K$ for $K^{\rm sk}$. By \Cref{lem:skeleton}, statements about accepted records of experiments built on it are statements about the same experiments built on the real $K$.

\subsubsection{Staying and growing}

We now carefully define the two experiments which form the content of the main theorem.  We first fix what is
read out at the end, then define the two circuits, and finally their logical content: tracked qubits and detectors. In our cultivation experiment, the readout set is part of stage (3), and the two experiments are the two ways of doing stage (2).

\begin{definition}[Readout set]
\label{def:readout}
A \emph{readout set} is a set $\mathcal O$ of commuting logical Paulis $O$
of $C$, without signs.  Each $O$ is read by one noiseless measurement $m_O\in\mathsf{Rec}$ at the end of the
experiment.  Its readouts can give detectors.
\end{definition}

\emph{Parked} logical qubits are logical qubits of $C$ that $K$ leaves in a known stabilizer state and that are not
tracked.  With the Paulis that fix them in $\mathcal O$, their readouts are detectors; with none of them in $\mathcal O$,
they are left in $\mathcal H_U$ and not judged.  Parking is a convention. All results below hold for any $\mathcal O$, as long as one is consistent between $\mathsf{Stay}$ and $\mathsf{Grow}$. See Fig.~\ref{fig:stay-grow} of the main text for a depiction of the next two definitions. 

\begin{definition}[Stay]
\label{def:stay}
$\mathsf{Stay}(K)$ runs $K$, followed by one idle step on the data qubits, ending at the cut $t_B$, and then $r\ge1$ rounds of a schedule $\sigma$ of
$C$ along $\widehat T$, each with fresh ancillas retired after their measurement. Finally it is closed by a noiseless readout of every check of $C$
and every element of $\mathcal O$.  Its locations are those of $K$, the data qubits at $t_B$, and those of the syndrome extraction rounds.
\end{definition}

\begin{definition}[Grow]
\label{def:grow}
Let $\widetilde C$ be a lift of $C$ of odd degree $h$ along $\widehat T$, and let $\sigma$ be the schedule of $\mathsf{Stay}(K)$.  $\mathsf{Grow}(K)$ runs:
\begin{enumerate}[label=(\alph*),nosep]
  \item $K$, with data qubit $q$ of $C$ placed at $(q,0)$ on sheet $0$;
  \item as $K$ ends, the \emph{Bell preparation}: using the usual Bell state preparation circuit, this prepares Bell states on each pair of qubits $(q, i), (q, i+1)$ across sheets, for $i = 1, 3, \dots, h-2$. The extra sheets are fresh and subject to noise, and we assume the sheet-$0$ qubits idle during this time. The preparation ends at the cut $t_B$ to match the idle step of $\mathsf{Stay}(K)$;
  \item $r$ rounds of a lifted schedule $\tilde\sigma$ (\ref{A:schedule}), with fresh ancillas retired
  after their measurement;
  \item a noiseless readout of every check of $\widetilde C$ and of $\tau O$ for every $O\in\mathcal O$, by a measurement we also call $m_O$.
\end{enumerate}
Its locations are those of $K$, all locations of the Bell preparation, and those of the rounds.
\end{definition}

In cultivation, the tracked qubits are the logical qubits that carry the magic state.

\begin{definition}[Tracked qubits]
\label{def:tracked}
For $\mathsf{Stay}(K)$, fix \emph{tracked generators} $\bar X_j,\bar Z_j$, $j=1,\dots,k_T$: logical Paulis of $C$ with the Pauli
  relations of $X_j,Z_j$ on $k_T$ qubits, generating the logical Paulis of $k_T$ of the logical qubits of $C$, commuting with every
  element of $\mathcal O$.  Furthermore, every tracked generator $L$ is the output of an ancestry $\alpha_L=(L_{\rm in},a_L,L)$
  of $\mathsf{Stay}(K)$: the tracked qubits are carried from the input.
  For $\mathsf{Grow}(K)$, the tracked generators are $\tau\bar X_j,\tau\bar Z_j$.
  In either experiment, the tracked generators split the output space as $\mathcal H_T\otimes\mathcal H_U$, with the tracked generators acting as $X_j,Z_j$ on
  $\mathcal H_T$. An output state $|\psi\rangle$ \emph{has tracked state} $|\psi_T\rangle\in\mathcal H_T$ if $|\psi\rangle\in|\psi_T\rangle\otimes\mathcal H_U$, that is, if $|\psi\rangle=|\psi_T\rangle\otimes|\psi_U\rangle$ for some $|\psi_U\rangle\in\mathcal H_U$.  A Pauli that commutes with every tracked generator acts as $I_T\otimes Q_U$ for an operator $Q_U$ on $\mathcal H_U$.  
\end{definition}

This definition says that the magic state is supposed to be prepared on $\mathcal{H}_T$, so we only need to check the state in there. 

We recall from (\ref{A:odd}, \ref{A:intertwining}) that at odd $h$ the copies $\tau\bar X_j,\tau\bar Z_j$ are logical Paulis of $\widetilde C$ with the same Pauli relations, and they commute with every $\tau O$.

\begin{definition}[Detectors]
\label{def:detector}
Let $\mathsf E$ be $\mathsf{Stay}(K)$ or $\mathsf{Grow}(K)$.  We say an input-port Pauli $W(P_{\rm in})$ is \emph{fixed by the input} if there is a sign $s_{\rm in}$ with
$W(P_{\rm in})|\chi\rangle=s_{\rm in}|\chi\rangle$; for instance $P_{\rm in}=I$, or a Pauli stabilizer of $|\chi\rangle$.  The \emph{detectors} of $\mathsf E$
are its ancestries $(P_{\rm in},a,I)$ with $W(P_{\rm in})$ fixed by the input.  A
record $o$ \emph{satisfies} a detector if $(-1)^{\langle a,o\rangle}=\lambda(\alpha)s_{\rm in}$ (apply both sides of the ancestry equation to $| \chi \rangle$), and $F$ \emph{fires} it if $F$ flips it
(\Cref{def:flips}); $D(F)$ lists the detectors that $F$ fires.
\end{definition}

By \Cref{lem:positive}(a) below, every fault-free run satisfies every detector.  For $\mathsf{Grow}(K)$, the readouts of the $\tau O$ play the role of those of the $O$. The readouts of $\mathcal O$, such as the $\bar Z$ of parked logical qubits, can add detectors if one so chooses.  The tracked qubits are left unmeasured, and their state is judged.  Admissibility of a record (\Cref{lem:branch-choi}(a)) still refers to all deterministic parities of Sec.~\ref{sec:ancestries}.

\subsubsection{Harm}

Here we characterize what it means for the circuit to be harmed, which is essential to understanding the non-Clifford fault distance. We use the notions of harm established in Ref.~\vcite{BaladaGaggioli_arXiv_2026_cultivation_limits}.

\begin{definition}[Acceptance, reaching]
\label{def:accept}
Let $\mathsf E$ be $\mathsf{Stay}(K)$ or $\mathsf{Grow}(K)$, with Kraus operators $K^{\mathsf E}_o$, and
let $r_K(b)$ be the part in $K$ of a record $b$.  A record $b$ of $\mathsf E$ is
\begin{enumerate}[label=(\alph*),nosep]
  \item \emph{accepted} if
  \begin{enumerate}[label=(\roman*),nosep]
    \item $r_K(b)\in\mathsf{Acc}_K$, and
    \item $b$ satisfies every detector of $\mathsf E$;
  \end{enumerate}
  \item \emph{positive} for $|\chi\rangle$ if $K^{\mathsf E}_b|\chi\rangle\neq0$;
  \item \emph{reached} under a fault set $F$ if $K^{\mathsf E,F}_b|\chi\rangle\neq0$.
\end{enumerate}
\end{definition}

Acceptance above means that it was post-selected by the prefix, and then fired no detectors in the rest of the experiment. We give two simple lemmas characterizing positive records and faulty runs. These will be useful for later proofs.

\begin{lemma}[Positive records]
\label{lem:positive}
Let $\mathsf E$ be $\mathsf{Stay}(K)$ or $\mathsf{Grow}(K)$.
\begin{enumerate}[label=(\alph*),nosep]
  \item A record of $\mathsf E$ that is positive for $|\chi\rangle$ satisfies every detector of $\mathsf E$.
  \item For every $r\in\mathsf{Acc}_K$ of positive probability for $|\chi\rangle$, there is a record $b$ of $\mathsf E$
  with $r_K(b)=r$ that is accepted and positive.
\end{enumerate}
\end{lemma}

\begin{proof}
\leavevmode\par\noindent (a) Consider a detector $(P_{\rm in},a,I)$, with $W(P_{\rm in})|\chi\rangle=s_{\rm in}|\chi\rangle$. We can apply both sides of 
\eqref{eq:ancestry}, with record $b$, to $|\chi\rangle$. This gives $K_b|\chi\rangle=\lambda(-1)^{\langle a,b\rangle}s_{\rm in}K_b|\chi\rangle$.
Since $K_b|\chi\rangle\neq0$, $(-1)^{\langle a,b\rangle}=\lambda s_{\rm in}$, which means $b$ satisfies the detector.
\par\noindent (b) Consider an extension $b = (r, o)$ of $r$. This satisfies $r_K(b) = r$. We can associate a Kraus operator $K^{\mathsf E}_b=L_{o}K_r$, with $L_o$ the Kraus operators of the part of $\mathsf E$ after $K$. Clearly, $L_o K_r | \chi \rangle \neq 0$ for at least one $o$. Picking this $o$, the record $(r,o)$ is positive, so by (a) it satisfies every detector and is hence accepted.
\end{proof}

\begin{lemma}[Faulty runs are shifted fault-free runs]
\label{lem:faulty-run}
Let $\mathsf E$ be $\mathsf{Stay}(K)$ or $\mathsf{Grow}(K)$, $F$ a fault set of $\mathsf E$ and $b$ a record.  Then
\[
  K^{\mathsf E,F}_b|\chi\rangle=\zeta_F\,\varphi_{\rm out}(F)\,K^{\mathsf E}_{b+m(F)}|\chi\rangle .
\]
Furthermore, $b$ is reached under $F$ if and only if $b+m(F)$ is positive, and then $b+m(F)$ satisfies every detector, and $b$ satisfies a detector if and only if $F$ does not fire it (\Cref{def:flips}).
\end{lemma}

\begin{proof}
The identity is simply \Cref{lem:push} applied to $|\chi\rangle$. $\zeta_F \varphi_{\rm out}(F)$ is unitary, and the LHS is nonzero if and only if the RHS is nonzero, giving the second statement, with the `and then' being \Cref{lem:positive}(a). Finally, for a detector $(P_{\rm in},a,I)$, $\langle a,b\rangle=\langle
a,b+m(F)\rangle+\langle a,m(F)\rangle$, and $F$ fires it exactly when $\langle a,m(F)\rangle=1$, since its output is $I$.
\end{proof}

From the above, we see that in the skeleton picture, keeping track of faults is not so different from the usual Pauli case, other than that we always have to act on some non-stabilizer input $| \chi \rangle$. A faulty run with fault $F$ and a record $b$ it reaches looks like a fault-free run with record $b + m(F)$ up to a Pauli correction $\varphi_{\rm out}(F)$. If we accepted $b$ but $\varphi_{\rm out}(F)$ induces an error, then we can say that $F$ is a harmful fault set. We could also have misread the record in a way that messes up our Pauli frame, which should also be considered harmful. To complete the picture of harm, we must compare the output state to some desired tracked state. This comes with two mild assumptions about the setup, which very roughly say: (1) There is some definite tracked state produced by $\mathsf{Stay}(K)$, which is true for any cultivation protocol, since they aim to produce magic states. (2) The tracked qubits and magic come from the input, i.e. the resource states (\Cref{def:tracked}).

We instantiate the first assumption with the following definition.

\begin{definition}[Well-posed prefix]
\label{def:wellposed}
We call $K$, with its acceptance set, readout set and tracked generators, \emph{well posed} if, without faults, for every $r\in\mathsf{Acc}_K$ of positive probability for $|\chi\rangle$, there is a state $|\psi_0(r)\rangle\in\mathcal H_T$ such that $K^{\mathsf{Stay}}_b|\chi\rangle\in|\psi_0(r)\rangle\otimes\mathcal H_U$ for all records $b$ of $\mathsf{Stay}(K)$ with $r_K(b)=r$ that are accepted and positive. We refer to $|\psi_0(r)\rangle$ as the \emph{fault-free tracked
state}. 

\end{definition}

In words, the fault-free runs leave the tracked qubits in a pure state that depends only on the record of $K$, unentangled with the rest, which feels like the minimum requirement for specifying a correct cultivation routine (one could imagine preparing mixed magic states, but we do not try that here). Note that a well-posed prefix is automatically well-posed for $\mathsf{Grow}(K)$ as well, as per  \Cref{cor:product} later, with fault-free tracked state $|\psi_0^{\mathsf{Grow}}(r)\rangle=\Theta|\psi_0(r)\rangle$ for a fixed Pauli $\Theta$. Finally, we are ready to say what harm is.

\begin{definition}[Harm; fault distance]
\label{def:harmful}
Let $K$ be well posed.  A fault set $F$ of $\mathsf E$ is \emph{harmful at $b$}, for a record $b$, if $b$ is accepted, $b$ is reached under $F$, and
$K^{\mathsf E,F}_b|\chi\rangle\notin|\psi^{\mathsf E}_0(r_K(b))\rangle\otimes\mathcal H_U$, where $|\psi^{\mathsf E}_0\rangle$ is the fault-free tracked state of $\mathsf E$, i.e. the faulty run does not leave the tracked qubits in the fault-free tracked state.
$F$ is \emph{harmful} if it is harmful at some record.  The \emph{fault distance} $f(\mathsf E)$ is the
least $|F|$ over harmful $F$.
\end{definition}

As mentioned, this is precisely the notion of harm of Balada Gaggioli and Mare\v{c}ek \vcite[Sec.~II]{BaladaGaggioli_arXiv_2026_cultivation_limits}, adapted to our language and setup. All of the above is for experiments built on the skeleton. One could instead imagine building the experiment on the real prefix, with the same acceptance set and detectors. The main difference is that the record now no longer includes the gadget outcomes. We write $b^{\rm real}$ for $b$ with the gadget outcomes removed, which is unambiguous due to condition (i) of the acceptance set, and the fact that harm only looks at accepted records. We end with a corollary showing that it suffices to consider the skeleton.

\begin{corollary}[Skeleton and real prefix]
\label{cor:skeleton}
Let $\mathsf E$ be $\mathsf{Stay}(K)$ or $\mathsf{Grow}(K)$, built on the skeleton, and $\mathsf E^{\rm real}$ the same experiment built on
the real prefix.  A fault set $F$ is harmful for $\mathsf E$ at $b$ if and only if it is harmful for $\mathsf E^{\rm real}$ at
$b^{\rm real}$.  In particular $f(\mathsf E)=f(\mathsf E^{\rm real})$.
\end{corollary}
\proofdeferred

\subsection{Comparing the two experiments}
\label{sec:growth-maps}

We begin by giving a qualitative picture of how the two experiments are to be compared. Throughout this section $\widetilde C$ is a valid lift of $C$ of odd degree $h$ along
$\widehat T$, and $\mathsf{Stay}=\mathsf{Stay}(K)$, $\mathsf{Grow}=\mathsf{Grow}(K)$ are as in
\Cref{def:stay,def:grow}.  Recall that $K$ is the skeleton, so the input ports of both experiments are the resource
ports with input $| \chi \rangle$, which are not lifted.  From \Cref{lem:branch}(c), a branch of either experiment has the form
\[
  K_b=c_b\,V_b\,\Pi_{C(b)} .
\]
It projects the input onto the branch code $C(b)$ on the resource ports, the common $(+1)$-eigenspace of the signed
group $S_C(b)$, and then maps $C(b)$ isometrically into the output.  So everything a record learns about the input is
$S_C(b)$: which input Paulis are measured, and with which signs.  In particular, we can think about $S_C(b)$ as deciding whether the run
occurs, since $K_b|\chi\rangle\neq0$ exactly when $\Pi_{C(b)}|\chi\rangle\neq0$, and whether each detector is
satisfied.

Our goal is to compare the two experiments run by run. To that end we want to be able to match admissible records $\tilde b$ of $\mathsf{Grow}$
to records $b$ of $\mathsf{Stay}$ such that
\begin{enumerate}[label=(R\arabic*),nosep]
  \item $r_K(b)=r_K(\tilde b)$: the same record of $K$, so the same postselection;
  \item $S_C(b)=S_C(\tilde b)$ as signed groups (which induce the same positivity and detector outcomes);
  \item the matching commutes with faults: $\tilde b+m(F)$ is matched with $b+m(\Phi F)$, where $\Phi$
  (\Cref{def:Phi}) sends faults of $\mathsf{Grow}$ to faults of $\mathsf{Stay}$.
\end{enumerate}
If we can do this, then the two matched branches will differ only in their isometries $V_b$ and $\widetilde V_{\tilde b}$. This is the topic of the subsequent Sec.~\ref{sec:general}.  We write $\pi_{\rm rec}$, $\pi$ and $\tau$ for the maps of Sec.~\ref{sec:lifting},
extended by the identity on $K$'s measurements.

\paragraph*{The lifted baseline.} As a baseline, the requirements all cleanly appear in the picture of a purely lifted circuit. If $\mathsf{Grow}$ were the lift of $\mathsf{Stay}$, the record map
$\pi_{\rm rec}$ would do this.  Ancestries copy with the same sign (\Cref{prop:lift-copy}) and push down
(\Cref{prop:lift-push}), so for every ancestry $\alpha=(P_{\rm in},a,I)$ with copy $\tilde\alpha$, using
$\langle\tau_{\rm rec}a,\tilde b\rangle=\langle a,\pi_{\rm rec}\tilde b\rangle$,
\[
  \lambda(\tilde\alpha)(-1)^{\langle\tau_{\rm rec}a,\tilde b\rangle}=\lambda(\alpha)(-1)^{\langle a,\pi_{\rm rec}\tilde b\rangle}.
\]
Hence, each input Pauli would be reported with the same sign at $\tilde b$ and at $\pi_{\rm rec}\tilde b$, and (R1)--(R3) would hold.

\paragraph*{The sign problem.} Unfortunately, due to the Bell preparation step, $\mathsf{Grow}$ is not simply the lift of $\mathsf{Stay}$. One key issue is that the Bell pairs have stabilizers that do not necessarily match the stabilizers of the lifted code (we have only required that the logicals persist), and so many checks of the first round of lifted syndrome measurement will have random outcomes, with no analog in $\mathsf{Stay}$.  Only the product of the copies of a check, which is $\tau c$, necesssarily has a fixed value. Fortunately, this agrees with the value in $\mathsf{Stay}$.

More generally, split an ancestry $\alpha$ of $\mathsf{Stay}$ at the end of $K$ and at $t_B$ (\Cref{lem:sliced-exists}).
Its part in $K$ is unchanged, and its part in the rounds and readout is copied with the same sign. In $\mathsf{Stay}$, the ancestries across this cut are trivially just of the form $(S, 0, S)$, as nothing is happening. Conversely,
$\mathsf{Grow}$ introduces and prepares Bell qubits. This yields ancestries
$(S,0,\tau S)$ whose sign is the eigenvalue of the copied Pauli on the Bell pairs, which can lead to a sign mismatch in the groups $S_C(b) = S_C(\widetilde{b})$ if one is not careful for a naive matching. 

The Bell preparation has no measurements, so it is a single Kraus operator, the isometry
\begin{equation}
  B|\psi\rangle=|\psi\rangle\otimes|\beta\rangle,\qquad
  |\beta\rangle=\bigotimes_q|\Phi^+\rangle^{\otimes\frac{h-1}2}_{\text{fiber of }q},
  \label{eq:bell-prep}
\end{equation}
which leaves sheet $0$ alone and appends $(h-1)/2$ Bell pairs on the extra sheets of each data-qubit fiber.  On the
fiber of a data qubit $q$, write $S_q=(x_q|z_q)$ for the part of $S$ on $q$.  Then $W(\tau S)$ is $W(S_q)$ on sheet $0$
times $W(S_q)\otimes W(S_q)$ on each Bell pair, and since $W(s)^{\mathsf T}=(-1)^{x_sz_s}W(s)$ for a single-qubit Pauli,
\begin{equation}
  \big(W(S_q)\otimes W(S_q)\big)|\Phi^+\rangle=\big(W(S_q)W(S_q)^{\mathsf T}\otimes I\big)|\Phi^+\rangle=(-1)^{x_qz_q}|\Phi^+\rangle,
  \label{eq:bell-sign}
\end{equation}
which is $-1$ if and only if $W(S_q)=Y$.  With $(h-1)/2$ pairs per fiber, the ancestry $(S,0,\tau S)$ of the Bell preparation has sign
$(-1)^{\frac{h-1}2\#Y(S)}$, where $\#Y(S)=\langle x,z\rangle$ counts the $Y$'s of $S=(x|z)$ on data qubits.  So the
copy $\tilde\alpha$ of $\alpha$ has sign $\lambda(\tilde\alpha)=\lambda(\alpha)(-1)^{\frac{h-1}2\#Y(S)}$ (\Cref{lem:copy}).  A check of the CSS
code $C$ has no $Y$'s, which is why $\tau c$ above agrees with $\mathsf{Stay}$, but we will require this for the $Y$-type generators that show up when keeping track of the magic state.  We see that $\pi_{\rm rec}$ satisfies (R1), (R3)
(\Cref{lem:Phi-push}), and (R2) without signs: the same input Paulis are measured, but some are reported with the
opposite sign. Hence, the two branches project the input onto different branch codes, breaking the matching. Note that this happens only when $h\equiv3\pmod 4$, which is the case for our Gross code example.

To fix this, the observation of this section is that on ancestries with trivial output the sign ratio depends only on the parity $a$, and is a
character of the group of parities under addition in $\Ftwo^{\mathsf{Rec}}$ with some further conditions. Such a character can be written $a\mapsto(-1)^{\langle a,e\rangle}$ for some fixed $e\in\Ftwo^{\mathsf{Rec}}$ that is
zero on $K$'s measurements. This allows us to write a matching function obeying (R1)--(R3); this will be given by $\beta(\tilde b)=\pi_{\rm rec}\tilde
b+e$, which satisfies (R1)--(R3, as proven over \Cref{lem:sign-ratio,lem:beta,lem:port-codes}.

\subsubsection{The map of faults}

\begin{figure}[t]
\centering
\input{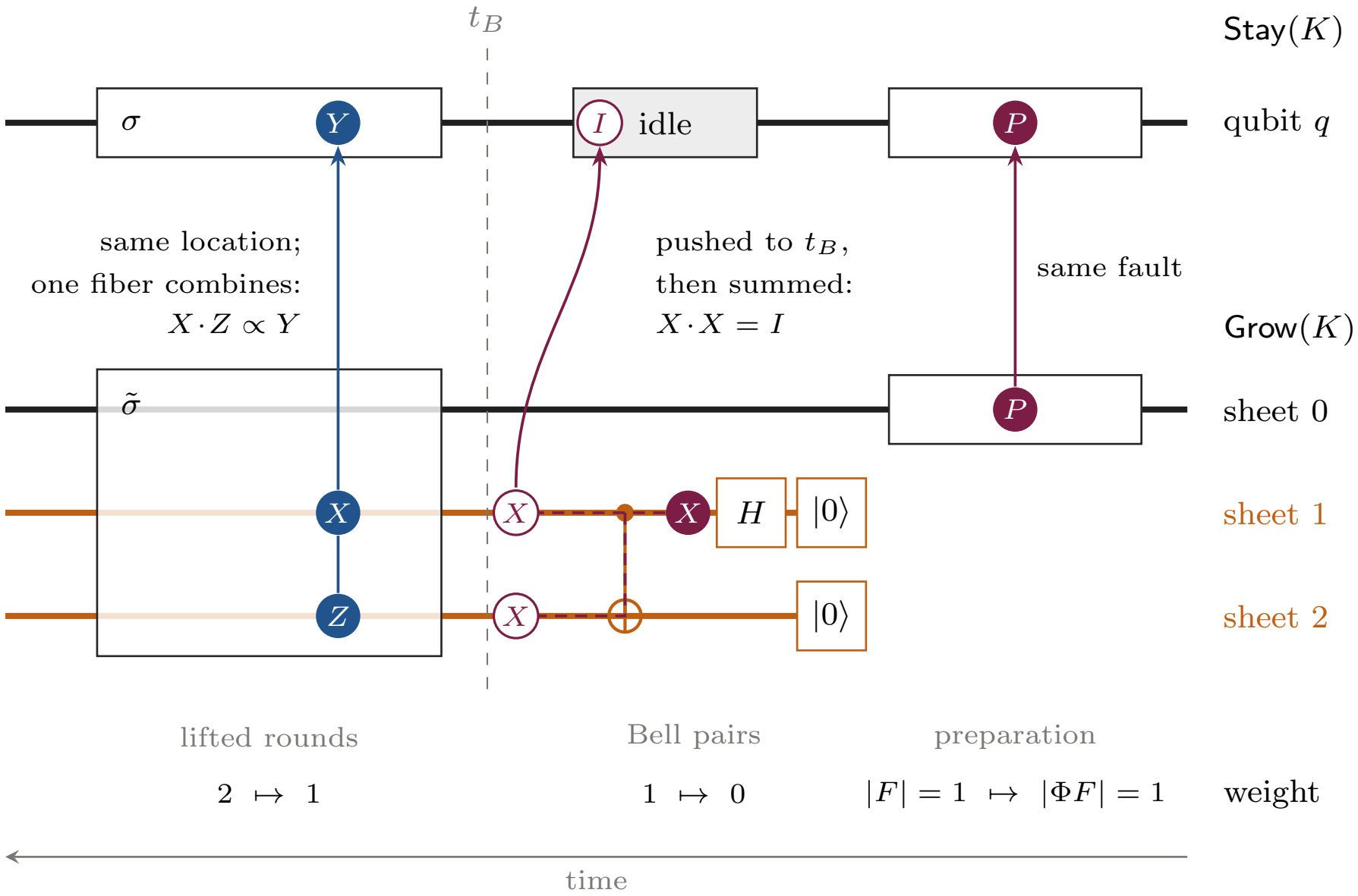}%
\begin{tikzpicture}[xscale=-1,
  lab/.style={font=\footnotesize},
  small/.style={font=\scriptsize},
  tb/.style={dashed,figMute},
  flt/.style={circle,fill=#1,text=white,inner sep=0pt,minimum size=11pt,font=\scriptsize\bfseries},
  ghost/.style={circle,draw=#1,fill=white,text=#1,inner sep=0pt,minimum size=11pt,line width=0.6pt,font=\scriptsize\bfseries},
  phi/.style={-{Stealth[length=5pt]},line width=0.7pt,#1},
  push/.style={densely dashed,line width=0.7pt,#1}]
\node[lab,anchor=west] at (-0.2,5.6) {$\mathsf{Stay}(K)$};
\node[lab,anchor=west] at (-0.2,4.8) {qubit $q$};
\draw[fig wire] (0,4.8) -- (10.3,4.8);
\node[fig op,minimum width=22mm] (Ks) at (1.5,4.8) {$K$};
\node[fig opgray,minimum width=16mm] (idle) at (4.55,4.8) {idle};
\node[fig op,minimum width=30mm] (sig) at (8.0,4.8) {};
\node[lab] at (9.2,4.8) {$\sigma$};
\node[lab,anchor=west] at (-0.2,3.0) {$\mathsf{Grow}(K)$};
\node[lab,anchor=west] at (-0.2,2.3) {sheet $0$};
\node[lab,anchor=west,figSheet] at (-0.2,1.4) {sheet $1$};
\node[lab,anchor=west,figSheet] at (-0.2,0.5) {sheet $2$};
\draw[fig wire] (0,2.3) -- (10.3,2.3);
\draw[fig sheetwire] (2.9,1.4) -- (10.3,1.4);
\draw[fig sheetwire] (2.9,0.5) -- (10.3,0.5);
\node[fig op,minimum width=22mm] (Kg) at (1.5,2.3) {$K$};
\node[fig op,draw=figSheet,minimum width=6mm] at (3.1,1.4) {$\lvert0\rangle$};
\node[fig op,draw=figSheet,minimum width=6mm] at (3.1,0.5) {$\lvert0\rangle$};
\node[fig op,draw=figSheet,minimum width=6mm] at (3.8,1.4) {$H$};
\draw[figSheet,thick] (4.9,1.4) -- (4.9,0.5);
\fill[figSheet] (4.9,1.4) circle (2.2pt);
\draw[figSheet,thick] (4.9,0.5) circle (4pt); \draw[figSheet,thick] (4.9,0.36)--(4.9,0.64) (4.76,0.5)--(5.04,0.5);
\draw[tb] (6.1,5.45) -- (6.1,-0.15);
\node[lab,figMute] at (6.1,5.7) {$t_B$};
\node[fig op,minimum width=30mm,minimum height=25mm,fill=white,fill opacity=0.82,text opacity=1] (sigt) at (8.0,1.4) {};
\node[lab] at (9.2,2.35) {$\tilde\sigma$};
\node[small,figMute] at (1.5,-0.55) {preparation};
\node[small,figMute] at (4.3,-0.55) {Bell pairs};
\node[small,figMute] at (8.0,-0.55) {lifted rounds};
\node[flt=figTwist] (a1) at (1.5,2.3) {$P$};
\node[flt=figTwist] (a2) at (1.5,4.8) {$P$};
\draw[phi=figTwist] (a1) -- (a2) node[midway,right=2pt,small,black] {same fault};
\node[flt=figTwist] (b1) at (4.35,1.4) {$X$};
\draw[push=figTwist] (b1) -- (4.9,1.4) -- (5.75,1.4);
\draw[push=figTwist] (4.9,1.4) -- (4.9,0.5) -- (5.75,0.5);
\node[ghost=figTwist] (b2) at (5.85,1.4) {$X$};
\node[ghost=figTwist] (b3) at (5.85,0.5) {$X$};
\node[ghost=figTwist] (b4) at (5.12,4.8) {$I$};
\draw[phi=figTwist] (5.85,1.62) to[out=90,in=-90] (b4);
\node[small,anchor=west] at (4.75,3.75) {pushed to $t_B$,};
\node[small,anchor=west] at (4.75,3.4) {then summed:};
\node[small,anchor=west] at (4.75,3.05) {$X\!\cdot\!X=I$};
\node[flt=figZline] (c1) at (7.4,1.4) {$X$};
\node[flt=figZline] (c2) at (7.4,0.5) {$Z$};
\node[flt=figZline] (c3) at (7.4,4.8) {$Y$};
\draw[phi=figZline] (c1) -- (c3);
\draw[figZline,line width=0.7pt] (c2) -- (c1);
\node[small,anchor=east] at (7.6,3.75) {same location;};
\node[small,anchor=east] at (7.6,3.4) {one fiber combines:};
\node[small,anchor=east] at (7.6,3.05) {$X\!\cdot\!Z\propto Y$};
\node[small] at (1.5,-1.05) {$|F|=1\ \mapsto\ |\Phi F|=1$};
\node[small] at (4.3,-1.05) {$1\ \mapsto\ 0$};
\node[small] at (8.0,-1.05) {$2\ \mapsto\ 1$};
\node[lab,anchor=west] at (-0.2,-1.05) {weight};
\draw[fig time] (0,-1.6) -- (10.3,-1.6) node[midway,below,small,figMute] {time};
\end{tikzpicture}
\caption{The fault map $\Phi$ of \Cref{def:Phi}, for one data qubit $q$ of $\mathsf{Stay}(K)$ (above) and its fiber in
$\mathsf{Grow}(K)$ at $h=3$ (below), in the layout of \Cref{fig:stay-grow}; time flows right to left.  Each color is one
example.  A fault $P$ in $K$ goes to the same fault.  An $X$ on sheet $1$ during the Bell preparation is pushed through
the remaining gates to $X\otimes X$ at $t_B$ (open circles) and summed over the fiber to the identity, so it has no
image.  An $X$ and a $Z$ at copies of one location of the lifted rounds go to that location and combine to a single
$Y$, up to a phase.  The bottom row gives the number of faults before and after: $\Phi$ never increases it.}
\label{fig:phi}
\end{figure}

We begin by stating the map $\Phi$, which sends faults of $\mathsf{Grow}(K)$ to faults of $\mathsf{Stay}(K)$.

\begin{definition}[Fault projection]
\label{def:Phi}
The fault projection map $\Phi$ sends a fault of $\mathsf{Grow}$ to a fault of $\mathsf{Stay}$ (\Cref{fig:phi}):
\begin{itemize}[nosep]
  \item a fault in $K$ goes to the same fault;
  \item a fault at a location of the Bell preparation in the fiber of a data qubit $q$, on any sheet, first gets through the remaining gates of the preparation circuit to $\overrightarrow{\varphi}$, and then gets summed to $\pi\big(\overrightarrow{\varphi}\big)$ on $q$ at $t_B$;
  \item a Pauli fault in the rounds at the lift $(v,a)$ of a location $v$ (\ref{A:rounds}(a)) goes to the same Pauli
  at $v$, and a flip of a copy of a measurement to a flip of that measurement.
\end{itemize}
\end{definition}

For a fault set $F$, $\Phi F$ is the fault set obtained by combining the images of its faults on each
location. One can quickly check that $|\Phi F|\le|F|$. Faults carry no signs, and $\Phi$ intertwines pushing exactly. 

\begin{lemma}[$\Phi$ intertwines pushing]
\label{lem:Phi-push}
For every fault set $F$ of $\mathsf{Grow}$,
\[
  \pi_{\rm rec}\,m(F)=m(\Phi F)\qquad\text{and}\qquad\pi\,\varphi_{\rm out}(F)=\varphi_{\rm out}(\Phi F)\ \text{as Pauli vectors}.
\]
\end{lemma}

\proofdeferred

\subsubsection{Copying and pushing down ancestries}

We now express precisely the sign problem when copying or pushing down ancestries. 

\begin{lemma}[Ancestries copy into $\mathsf{Grow}$]
\label{lem:copy}
Suppose $\alpha=(P_{\rm in},a,P_{\rm out})$ is an ancestry of $\mathsf{Stay}$, and let $(x|z)$ be the part on the data qubits of the slice at $t_B$ of one of its time-sliced representatives (the value of $(-1)^{\frac{h-1}2\langle x,z\rangle}$ does not depend on this choice). Then its copy $\tilde\alpha=(P_{\rm in},\tau_{\rm rec}a,\tau P_{\rm out})$
is an ancestry of $\mathsf{Grow}$, with
\[
  \lambda(\tilde\alpha)=\lambda(\alpha)\,(-1)^{\frac{h-1}2\langle x,z\rangle}.
\]
\end{lemma}

\begin{proof}
First, we use \Cref{lem:sliced-exists} to split the ancestry into three parts, at the end of $K$ and at $t_B$. The idle step acts trivially, so both slices equal some $S$. These are $\alpha_1=(P_{\rm in},a_K,S)$ for $K$, $(S,0,S)$ for just the idle step, which necessarily has sign $1$, and $\alpha_2=(S,a_R,P_{\rm out})$ for the rounds and readout. The signs are related via $\lambda(\alpha)=\lambda(\alpha_1)\lambda(\alpha_2)$. The nice thing about this split is that $K$ is shared by both circuits, so $\alpha_1$ is part of an ancestry of $\mathsf{Grow}$ as well, with the same sign. 

Next, we know that copying replicates the sign for the lifted rounds alone, so that part is immediately well-behaved. In particular,  $(\tau S,\tau_{\rm rec}a_R,\tau P_{\rm out})$ will be an ancestry of the lifted rounds, with sign $\lambda(\alpha_2)$ (\Cref{prop:lift-copy}).

This brings us to the only new piece, which is the Bell preparation, with Kraus operator $B$ of \eqref{eq:bell-prep}. As explained at the start of this section, $(S,0,\tau S)$ is an ancestry of it, with sign $(-1)^{\frac{h-1}2\langle x,z\rangle}$. Explicitly, $W(\tau S)=W(S)\otimes\bigotimes_q\big(W(S_q)\otimes W(S_q)\big)^{\otimes\frac{h-1}2}$, with the first factor on sheet $0$ and each remaining factor on a Bell pair, so applying \eqref{eq:bell-sign} on every Bell pair gives
\[
  W(\tau S)\,B|\psi\rangle=W(S)|\psi\rangle\otimes\Big(\prod_q(-1)^{\frac{h-1}2x_qz_q}\Big)|\beta\rangle
  =(-1)^{\frac{h-1}2\langle x,z\rangle}\,B\,W(S)|\psi\rangle
\]
for every $|\psi\rangle$, which is \eqref{eq:ancestry} for $(S,0,\tau S)$.

Finally, we can compose the three pieces via \Cref{lem:anc-space}(c). Recall, they are $\alpha_1$ in $K$, $(S,0,\tau S)$ in the Bell preparation, and $(\tau S,\tau_{\rm rec}a_R,\tau P_{\rm out})$ in the lifted rounds. The result is $(P_{\rm in},a_K+\tau_{\rm rec}a_R,\tau P_{\rm out})=(P_{\rm in},\tau_{\rm rec}a,\tau P_{\rm out})=\tilde\alpha$, where the first equality follows because $\tau_{\rm rec}$ doesn't copy the outcomes of $K$. The sign is  $\lambda(\alpha_1)(-1)^{\frac{h-1}2\langle x,z\rangle}\lambda(\alpha_2)=\lambda(\alpha)(-1)^{\frac{h-1}2\langle x,z\rangle}$. Note that the sign
$\lambda(\tilde\alpha)$ is determined by the full ancestry, so it does not depend on the chosen
representative. The statement follows.  
\end{proof}

\begin{lemma}[Ancestries push down to $\mathsf{Stay}$]
\label{lem:pushdown}
If $(P_{\rm in},\tilde a,\widetilde P_{\rm out})$ is an ancestry of $\mathsf{Grow}$, then $(P_{\rm in},\pi_{\rm rec}\tilde a,\pi\widetilde P_{\rm out})$ is
an ancestry of $\mathsf{Stay}$.
\end{lemma}

\begin{proof}
We follow the proof of \Cref{lem:copy}, in the other direction.  First, we use \Cref{lem:sliced-exists} to split the
ancestry of $\mathsf{Grow}$ into three parts, at the end of $K$ and at $t_B$:
\begin{gather*}
  (P_{\rm in},a_K,S)\ \text{in }K,\qquad (S,0,\widetilde S)\ \text{in the Bell preparation},\\
  (\widetilde S,\tilde a_R,\widetilde P_{\rm out})\ \text{in the lifted rounds and readout}.
\end{gather*}
The first part is an ancestry of $\mathsf{Stay}$ as well, since $K$ is shared by both experiments.

Next, we identify the middle part.  Let $B$ and $|\beta\rangle$ be as in \eqref{eq:bell-prep}, so that $B|\psi\rangle=|\psi\rangle\otimes|\beta\rangle$ for every state $|\psi\rangle$ of sheet $0$.  The
middle part says $W(\widetilde S)\,B=\lambda\,B\,W(S)$ for some sign $\lambda$.  Write $\widetilde S=S_0\otimes S_{\rm pairs}$, with
$S_0$ on sheet $0$ and $S_{\rm pairs}$ on the Bell pairs, which factorizes as $W(\widetilde S)=W(S_0)\otimes W(S_{\rm pairs})$.  Applying both sides to $|\psi\rangle$, each factor acts on its own
register:
\begin{align*}
  W(\widetilde S)\,B|\psi\rangle&=\big(W(S_0)\otimes W(S_{\rm pairs})\big)\big(|\psi\rangle\otimes|\beta\rangle\big)
  =W(S_0)|\psi\rangle\otimes W(S_{\rm pairs})|\beta\rangle,\\
  \lambda\,B\,W(S)|\psi\rangle&=\lambda\,W(S)|\psi\rangle\otimes|\beta\rangle .
\end{align*}

The above gives an equality of the form $u\otimes v$ and $u'\otimes v'$, with $u=W(S_0)|\psi\rangle$,
$v=W(S_{\rm pairs})|\beta\rangle$, $u'=\lambda W(S)|\psi\rangle$ and $v'=|\beta\rangle$, all nonzero. Hence, the factors can only differ up to a proportionality factor that cancels out, i.e. $v=\mu v'$ for a scalar $\mu$, and then $\mu\,u\otimes v'=u'\otimes v'$ gives $u'=\mu u$.  Hence
\[
  W(S_{\rm pairs})|\beta\rangle=\mu\,|\beta\rangle,\qquad W(S_0)|\psi\rangle=\tfrac{\lambda}{\mu}\,W(S)|\psi\rangle ,
\]
with $\mu$ independent of $|\psi\rangle$ since $|\beta\rangle$ is fixed.  The second equation holds for every $|\psi\rangle$, so
$W(S_0)$ is a multiple of $W(S)$, hence $S_0=S$ and $\mu=\lambda=\pm1$.  The first equation says that $\pm W(S_{\rm pairs})$ stabilizes
the Bell pairs. Hence, $S_{\rm pairs}$ is in the stabilizer group of the Bell pairs, generated by $X\otimes X$ and $Z\otimes Z$ on
each pair.  The two qubits of a pair lie in one
fiber, so $\pi$ sends each generator to $0$, and
\[
  \pi\widetilde S=S .
\]
Applying $\pi$ to the middle part therefore gives the triple $(\pi S,0,\pi\widetilde S)=(S,0,S)$, where $\pi S=S$ because only
sheet $0$ exists at the end of $K$.  This triple is an ancestry of the idle step of $\mathsf{Stay}$, as can be checked directly. 

Finally, the last part pushes down by \Cref{prop:lift-push}: $(\pi\widetilde S,\pi_{\rm rec}\tilde a_R,\pi\widetilde P_{\rm out})
=(S,\pi_{\rm rec}\tilde a_R,\pi\widetilde P_{\rm out})$ is an ancestry of the rounds and readout of $\mathsf{Stay}$.  Composing it
with $(P_{\rm in},a_K,S)$ and the idle step $(S,0,S)$ (\Cref{lem:anc-space}(c)) gives $(P_{\rm in},a_K+\pi_{\rm rec}\tilde a_R,
\pi\widetilde P_{\rm out})=(P_{\rm in},\pi_{\rm rec}\tilde a,\pi\widetilde P_{\rm out})$, since $\pi_{\rm rec}$ is the identity on $K$'s
measurements.  The statement follows.
\end{proof}

\subsubsection{Signs, branches and branch codes}

For an ancestry $\alpha$ of $\mathsf{Stay}$ write 
\begin{equation*}
\epsilon(\alpha)=\lambda(\tilde\alpha)/\lambda(\alpha)  
\end{equation*}
for the sign ratio
of \Cref{lem:copy}.  The next lemma proves the promised statement from the introduction, i.e. that on the ancestries with trivial output, $\epsilon$ is a
function of the parity $a$ alone, of the form $a\mapsto(-1)^{\langle a,e\rangle}$ for a fixed $e\in\Ftwo^{\mathsf{Rec}}$ that is
zero on $K$'s measurements: a character of the group of parities, labelled by $e$.

\begin{lemma}[The sign ratio]
\label{lem:sign-ratio}\leavevmode
\begin{enumerate}[label=(\alph*),nosep]
  \item Let $\mathcal A_{\rm L}$ be the group of ancestries of $\mathsf{Stay}$ whose outputs act only on the data qubits and the
  ancillas of the rounds, the qubits that $\tau$ copies to fibers in $\mathsf{Grow}$.  It contains the ancestries with
  output $I$ and those of the tracked generators, the only ones used below.  For $\alpha,\alpha'\in\mathcal A_{\rm L}$ with outputs
  $P_{\rm out},P_{\rm out}'$,
  \[
    \epsilon(\alpha+\alpha')=\epsilon(\alpha)\,\epsilon(\alpha')\,(-1)^{\frac{h-1}2\,\omega(P_{\rm out},P_{\rm out}')}.
  \]
  In particular, on the group $\mathcal A_0$ of ancestries of $\mathsf{Stay}$ with
  output $I$ (a subspace of $\mathcal A(\mathsf{Stay})$), $\epsilon:\mathcal A_0\to\{\pm1\}$ is a character:
  $\epsilon(\alpha+\alpha')=\epsilon(\alpha)\epsilon(\alpha')$.
  \item $\epsilon(\alpha)=1$ if the parity of $\alpha$ is supported on $K$'s measurements and $P_{\rm out}=I$.
  \item There exists $e\in\Ftwo^{\mathsf{Rec}}$, zero on $K$'s measurements, with $\epsilon(P_{\rm in},a,I)=(-1)^{\langle a,e\rangle}$ for
  every ancestry $(P_{\rm in},a,I)$ of $\mathsf{Stay}$.
\end{enumerate}
\end{lemma}

\begin{proof}
\leavevmode\par\noindent (a) Since $\epsilon$ compares signs, we compare the sign formula of \Cref{lem:anc-space}(b) in the two experiments.

First, let
$\alpha,\alpha'\in\mathcal A_{\rm L}$, and write the phases of the products of their inputs and outputs as
\[
  W(P_{\rm in})W(P_{\rm in}')=c_{\rm in}\,W(P_{\rm in}+P_{\rm in}'),\qquad
  W(P_{\rm out})W(P_{\rm out}')=c_{\rm out}\,W(P_{\rm out}+P_{\rm out}').
\]
In $\mathsf{Stay}$, \Cref{lem:anc-space}(b) gives
\[
  \lambda(\alpha+\alpha')=\lambda(\alpha)\lambda(\alpha')\,c_{\rm in}/c_{\rm out}.
\]

Next, in $\mathsf{Grow}$ we apply the same formula to the copies.  Copying is linear, since $\tau$ and $\tau_{\rm rec}$ are, so the
copy of $\alpha+\alpha'$ is $\tilde\alpha+\tilde\alpha'$, and $\epsilon(\alpha+\alpha')$ is the sign ratio of this sum. The copies have
the same inputs, so $c_{\rm in}$ is the same. We need to compute $\widetilde{c}_{\rm out}$ for the outputs $\tau P_{\rm out},\tau P_{\rm out}'$. 

By assumption the outputs act only on qubits that $\tau$ copies.  Since Weyl operators factorize qubit by qubit,
$c_{\rm out}$ is a product of single-qubit phases, $c_{\rm out}=\prod_qc_q$ with $W(P_q)W(P_q')=c_q\,W(P_q+P_q')$ on each
qubit $q$ of the outputs.  Copying places the factor $W(P_q)$ on each of the $h$ elements of the fiber of $q$, so the
copies contribute $\prod_qc_q^h=c_{\rm out}^h$, and
\[
  W(\tau P_{\rm out})W(\tau P_{\rm out}')=c_{\rm out}^h\,W\big(\tau(P_{\rm out}+P_{\rm out}')\big).
\]
Dividing the sign formula for the copies by that for $\mathsf{Stay}$, the input phases cancel:
\[
  \epsilon(\alpha+\alpha')=\epsilon(\alpha)\,\epsilon(\alpha')\,c_{\rm out}^{1-h}.
\]
It remains to evaluate $c_{\rm out}^{1-h}$, using that $h-1$ is even:
\begin{itemize}[nosep]
  \item if $\omega(P_{\rm out},P_{\rm out}')=0$, then $c_{\rm out}=\pm1$ and $c_{\rm out}^{1-h}=1$;
  \item if $\omega(P_{\rm out},P_{\rm out}')=1$, then $c_{\rm out}=\pm i$ and $c_{\rm out}^{1-h}=(-1)^{(h-1)/2}$.
\end{itemize}
For ancestries with output $I$ only the first case occurs, so $\epsilon(\alpha+\alpha')=\epsilon(\alpha)\epsilon(\alpha')$ on the group
$\mathcal A_0$ of such ancestries, and $\epsilon$ is a character of $\mathcal A_0$.

\par\noindent (b) Let $\alpha=(P_{\rm in},a,I)$ with $a$ supported on $K$'s measurements. The copy is the same triple $(P_{\rm in},a,I)$, just embedded in $\mathsf{Grow}$. We must show it has the same sign in both
experiments. We will do so by splitting the ancestry and showing it must be trivial outside of $K$. 

First, split the ancestry at the end of $K$ (\Cref{lem:sliced-exists}) using some $S$. Since $a$ is supported on $K$'s
measurements, the share of the parity after $K$ is $0$:
\[
  \alpha=(P_{\rm in},a,S)\ \text{in }K\quad\text{composed with}\quad\alpha_2=(S,0,I)\ \text{in the rest}.
\]
Next, we show the second part is trivial.  The rest of either experiment is a circuit, with Kraus operators $L_o$
and $\sum_oL_o^\dagger L_o=I$.  The ancestry $\alpha_2$ says $L_oW(S)=\lambda(\alpha_2)L_o$ for every $o$, so
\[
  W(S)=\sum_oL_o^\dagger L_o\,W(S)=\lambda(\alpha_2)\sum_oL_o^\dagger L_o=\lambda(\alpha_2)I,
\]
hence $S=I$ and $\lambda(\alpha_2)=1$. 

Thus, in both experiments the ancestry is $(P_{\rm in},a,I)$ in $K$ composed with $(I,0,I)$, so it has the same sign in both, and $\epsilon(\alpha)=1$.

\par\noindent (c) We get this claim by assembling (a) and (b).  The parities $a$ of ancestries $(P_{\rm in},a,I)$ form the space
$\mathcal Q_0$ of branch-code parities (\Cref{def:branch}).  

First, note that $\epsilon$ depends only on $a$. If $(P_{\rm in},a,I)$ and $(P_{\rm in}',a,I)$
are both ancestries, their sum $(P_{\rm in}+P_{\rm in}',0,I)$ has $\epsilon=1$ by (b). By (a), $\epsilon$ of the sum is the product of the two values of $\epsilon$, so they agree.

This allows us to consider $\epsilon$ as a function on the space of branch-code parities. In particular, take $\bar\epsilon:\mathcal Q_0\to\{\pm1\}$ on parities, with $\bar\epsilon(a)=\epsilon(P_{\rm in},a,I)$.
By (a), $\bar\epsilon(a+a')=\bar\epsilon(a)\bar\epsilon(a')$. Hence, it is a character of the group $\mathcal Q_0\subseteq\Ftwo^{\mathsf{Rec}}$
of branch-code parities under addition, evaluated on parities $a$.  By (b), it equals $1$ on the subgroup
$\mathcal Q_0\cap\Ftwo^K$ of parities supported on $K$'s measurements only.  

Finally, we extend and label it. Write $\Ftwo^K\subseteq\Ftwo^{\mathsf{Rec}}$ for the vectors supported on $K$'s measurements. A character of $\mathcal Q_0$ is labelled by a vector only up to $\mathcal Q_0^\perp$, the vectors orthogonal to all of $\mathcal Q_0$; we need an actual $e\in\Ftwo^{\mathsf{Rec}}$, zero on $K$'s measurements, since $\beta$ adds $e$ to records, so we extend.  First extend $\bar\epsilon$ to the subspace $\mathcal Q_0+\Ftwo^K$ by $a+k\mapsto\bar\epsilon(a)$ for $a\in\mathcal Q_0$ and $k\in\Ftwo^K$. This is well defined: if $a+k=a'+k'$, then $a+a'\in\mathcal Q_0\cap\Ftwo^K$, where $\bar\epsilon=1$ by (b), so $\bar\epsilon(a)=\bar\epsilon(a')$. A character of a subspace of $\Ftwo^{\mathsf{Rec}}$ is a linear functional on it, with values written as signs, and a linear functional on a subspace extends to all of $\Ftwo^{\mathsf{Rec}}$. Every linear functional on $\Ftwo^{\mathsf{Rec}}$ is $a\mapsto\langle a,e\rangle$ for a unique $e$, so the extended character is
\[
  \chi_e:\Ftwo^{\mathsf{Rec}}\to\{\pm1\},\qquad a\mapsto(-1)^{\langle a,e\rangle}.
\]
Since $\chi_e$ equals $1$ on $\Ftwo^K$, $e$ is zero on $K$'s measurements.
The statement follows.
\end{proof}

Finally, to compare the experiments run by run, we now define the record map $\beta$, which maps records of $\mathsf{Grow}$ to records of $\mathsf{Stay}$. In the next section, we will show that as a consequence of the material of this section, $\beta$ preserves harm. 

\begin{definition}[The record map]
\label{def:beta}
Fix $e$ as in \Cref{lem:sign-ratio}(c).  For a record $\tilde b$ of $\mathsf{Grow}$ put
\[
  \beta(\tilde b)=\pi_{\rm rec}\tilde b+e .
\]
\end{definition}

A couple properties of the record map follow.

\begin{lemma}[Properties of the record map]
\label{lem:beta}\leavevmode
\begin{enumerate}[label=(\alph*),nosep]
  \item $r_K\big(\beta(\tilde b)\big)=r_K(\tilde b)$.
  \item $\langle\tau_{\rm rec}a,\tilde b\rangle=\langle a,\beta(\tilde b)\rangle+\langle a,e\rangle$ for every parity $a$ of
  $\mathsf{Stay}$.
  \item $\beta\big(\tilde b+m(F)\big)=\beta(\tilde b)+m(\Phi F)$ for every fault set $F$ of $\mathsf{Grow}$.
\end{enumerate}
\end{lemma}

\begin{proof}
\leavevmode\par\noindent (a) $\pi_{\rm rec}$ is the identity on $K$'s measurements, and $e$ is zero there.
\par\noindent (b) $\langle\tau_{\rm rec}a,\tilde b\rangle=\langle a,\pi_{\rm rec}\tilde b\rangle=\langle a,\beta(\tilde b)+e\rangle$.
\par\noindent (c) Expand and use \Cref{lem:Phi-push}.
\end{proof}

\begin{lemma}[Branches and branch codes agree]
\label{lem:port-codes}
Let $\tilde b$ be a record of $\mathsf{Grow}$ and $b=\beta(\tilde b)$.
\begin{enumerate}[label=(\alph*),nosep]
  \item For every ancestry $\alpha=(P_{\rm in},a,I)$ of $\mathsf{Stay}$, with copy $\tilde\alpha$,
  $\lambda(\tilde\alpha)(-1)^{\langle\tau_{\rm rec}a,\tilde b\rangle}=\lambda(\alpha)(-1)^{\langle a,b\rangle}$.  Hence $\tilde b$
  satisfies the copy of a deterministic parity, or of a detector, if and only if $b$ satisfies it.  In
  particular, if $\tilde b$ is admissible, so is $b$.
  \item If $\tilde b$ is admissible, then $S_C(\tilde b)$ in $\mathsf{Grow}$ and $S_C(b)$ in $\mathsf{Stay}$ are
  the same signed group, i.e. the branch codes agree. Furthermore, $\tilde b$ is positive if and only if
  $b$ is.
  \item If $\tilde b$ is accepted, then $b$ is accepted, with $r_K(b)=r_K(\tilde b)$.
\end{enumerate}
\end{lemma}

\begin{proof}
\leavevmode\par\noindent (a) The point here is that the record shift $e$ exactly cancels the sign ratio.  By
\Cref{lem:sign-ratio}(c), $\lambda(\tilde\alpha)=\lambda(\alpha)(-1)^{\langle a,e\rangle}$, and by \Cref{lem:beta}(b),
$\langle\tau_{\rm rec}a,\tilde b\rangle=\langle a,b\rangle+\langle a,e\rangle$.  Multiplying,
\[
  \lambda(\tilde\alpha)(-1)^{\langle\tau_{\rm rec}a,\tilde b\rangle}
  =\lambda(\alpha)(-1)^{\langle a,e\rangle}\,(-1)^{\langle a,b\rangle+\langle a,e\rangle}
  =\lambda(\alpha)(-1)^{\langle a,b\rangle}.
\]
For a deterministic parity, the two sides are the values that $\tilde b$ and $b$ must take to satisfy the copy and the
original, which gives the first claim.  The copy of a detector $(P_{\rm in},a,I)$ of $\mathsf{Stay}$ is an ancestry of $\mathsf{Grow}$ with the same input $P_{\rm in}$ and
output $I$ (\Cref{lem:copy}), and the shared input $|\chi\rangle$ fixes $W(P_{\rm in})$ with the same sign $s_{\rm in}$; so it is a
detector of $\mathsf{Grow}$ (\Cref{def:detector}), and the first claim holds for detectors as well.  Finally, if $\tilde b$ is admissible, it
satisfies every deterministic parity of $\mathsf{Grow}$, in particular the copies of those of $\mathsf{Stay}$; so $b$
satisfies every deterministic parity of $\mathsf{Stay}$, and is admissible by \Cref{lem:branch-choi}(a).

\par\noindent (b) We show the two signed groups agree in three steps.  First, $S_C(b)\subseteq S_C(\tilde b)$: an element
$\lambda(\alpha)(-1)^{\langle a,b\rangle}W(P_{\rm in})$ of $S_C(b)$ comes from an ancestry $\alpha=(P_{\rm in},a,I)$, whose copy
$(P_{\rm in},\tau_{\rm rec}a,I)$ contributes $\lambda(\tilde\alpha)(-1)^{\langle\tau_{\rm rec}a,\tilde b\rangle}W(P_{\rm in})$ to
$S_C(\tilde b)$, the same signed element by (a).  Next, the unsigned groups are equal: every ancestry
$(P_{\rm in},\tilde a,I)$ of $\mathsf{Grow}$ pushes down to the ancestry $(P_{\rm in},\pi_{\rm rec}\tilde a,I)$ of $\mathsf{Stay}$
(\Cref{lem:pushdown}), with the same input.  Finally, $S_C(b)\subseteq S_C(\tilde b)$ have the same unsigned group, and a group not containing $-I$ (\Cref{lem:branch}(a)) has exactly one sign for each of its unsigned elements, so
\[
  S_C(\tilde b)=S_C(b),\qquad C(\tilde b)=C(b).
\]
For positivity, \Cref{lem:branch}(c) gives, in both experiments,
\[
  K_{\tilde b}|\chi\rangle\neq0\iff\Pi_{C(b)}|\chi\rangle\neq0\iff K_b|\chi\rangle\neq0 .
\]

\par\noindent (c) We check the two conditions of acceptance (\Cref{def:accept}).  By \Cref{lem:beta}(a),
$r_K(b)=r_K(\tilde b)$, which lies in $\mathsf{Acc}_K$.  Every detector of
$\mathsf{Stay}$ has a copy that is a detector of $\mathsf{Grow}$, which $\tilde b$ satisfies; by (a), $b$ satisfies the
detector.  So $b$ is accepted.
\end{proof}

\subsection{The general theorem}
\label{sec:general}

At long last, we have all the tools we need to prove the main theorem! We keep the setting of Sec.~\ref{sec:growth-maps}.  Throughout, $K$ is well posed (\Cref{def:wellposed}), and its
tracked generators are carried from the input (\Cref{def:tracked}).

Let us recap where we stand, and what remains to be proved. In Sec.~\ref{sec:growth-maps}, we have obtained a matching of each admissible record $\tilde b$ of $\mathsf{Grow}$ with the record $b=\beta(\tilde b)$ of $\mathsf{Stay}$, with the same record of $K$ and the same branch code (\Cref{lem:port-codes}). By \Cref{lem:branch}(c), the two branches therefore share their projector,
\[
  K_b=c_b\,V_b\,\Pi_{C(b)},\qquad K_{\tilde b}=c_{\tilde b}\,\widetilde V_{\tilde b}\,\Pi_{C(b)},
\]
and differ only in their isometries out of $C(b)$. Since harm is evaluated on the tracked qubits, it remains to track down exactly what the isometries do to the tracked qubits in particular. We need two things:
\begin{enumerate}[label=(T\arabic*),nosep]
  \item \emph{Faults act alike on the tracked qubits.}  By \Cref{lem:faulty-run}, a faulty run is a fault-free run
  followed by the Pauli $\varphi_{\rm out}(F)$.  Only the part of this Pauli on the tracked qubits matters, and it must
  agree for $F$ in $\mathsf{Grow}$ and for $\Phi F$ in $\mathsf{Stay}$ (\Cref{lem:tracked-faults}).
  \item \emph{The fault-free outputs correspond.}  The isometries $V_b$ and $\widetilde V_{\tilde b}$ map $C(b)$ into
  different codes, so the fault-free tracked states of the two experiments need not be equal. Fortunately, as we will show, they can differ only by
  a fixed Pauli $\Theta$ on the tracked qubits, which is independent of the record. Note this also implies that $\mathsf{Grow}$ is well posed if $\mathsf{Stay}$ is (\Cref{cor:product}).
\end{enumerate}

With (T1) and (T2), harm transfers run by run (\Cref{prop:run}), and since $\Phi$ does not increase weight, the theorem follows. We spend the rest of this section showing this.

\subsubsection{Structure of a branch}

We record some statements about tracked qubits in a given branch. These are mostly minor straightforward statements used for calculations later on. The first statement shows that branches do not constrict the tracked qubits by preparing any state on it -- any stabilizer imposed by the branch must be imposed outside of the tracked space.

\begin{lemma}[Branches prepare nothing on tracked qubits]
\label{lem:structure}
Let $b$ be an admissible record of $\mathsf{Stay}$ or of $\mathsf{Grow}$, with $\mathcal H_T\otimes\mathcal H_U$ as in \Cref{def:tracked}.  Then the image of $K_b$ is $\mathcal H_T\otimes W_b$ for some subspace $W_b$ of $\mathcal H_U$.
\end{lemma}

\begin{proof}
By \Cref{lem:branch}(c), the image is the common fixed space of $S_{\rm out}(b)$, the Paulis prepared by the branch.
We first show that every element of $S_{\rm out}(b)$ commutes with every tracked generator, using the ancestry
associated with each.
An element $W(s)$ of $S_{\rm out}(b)$ comes from an ancestry $(I,a,s)$, and a tracked generator $L$ is the output of an
ancestry $(L_{\rm in},a_L,L)$ by \Cref{def:tracked} (or of its copy in $\mathsf{Grow}$, via \Cref{lem:copy}).  By \Cref{lem:anc-space}(b), the
symplectic form of two ancestries is the same at both ends, so
\[
  \omega(s,L)=\omega(I,L_{\rm in})=0 .
\]
Since $W(s)$ commutes with every $L$ of $\mathcal{H}_T$, it must look like the identity on $\mathcal{H}_T$. We can then write is as $I_T\otimes Q_U$ for some operator $Q_U$ on $\mathcal H_U$ (\Cref{def:tracked}). Writing a vector as $|v\rangle=\sum_t|t\rangle\otimes|u_t\rangle$ in a basis $|t\rangle$ of $\mathcal H_T$, it is fixed
by every $I_T\otimes Q_U$ if and only if every $|u_t\rangle$ is fixed by every $Q_U$. Thus we can write the common fixed space is
$\mathcal H_T\otimes W_b$, with $W_b$ the common fixed space of the $Q_U$.
\end{proof}

To decompose a Pauli $P$ on the output ports into the tracked space and its complement, define its \emph{tracked part} as,
\[
  P_T=X^{x}Z^{z}\ \text{on }\mathcal H_T,\qquad x_j=\omega(P,\bar Z_j),\quad z_j=\omega(P,\bar X_j),
\]
or analogously $\tau\bar X_j,\tau\bar Z_j$ in place of $\bar X_j,\bar Z_j$ for $\mathsf{Grow}$.  In words, $P_T$ flips the $j$-th tracked $X$ or $Z$ exactly when $P$ anticommutes with $\bar X_j$ or $\bar Z_j$. Up to a phase, it is the unique Pauli on $\mathcal H_T$, the $k_T$ tracked logical qubits, with $\omega(P_T,X_j)=\omega(P,\bar X_j)$ and $\omega(P_T,Z_j)=\omega(P,\bar Z_j)$ for all $j$.  The phase plays no role below, since $P_T$ only appears through subspaces $P_T|\psi\rangle\otimes\mathcal H_U$, which do not change when $P_T$ is multiplied by a phase $c$, since $c|\psi\rangle\otimes|u\rangle=|\psi\rangle\otimes c|u\rangle$.

\begin{lemma}[Tracked part of a Pauli]
\label{lem:tracked-part}
Let $P$ be a Pauli on the output ports, with tracked part $P_T$.  Then $P=c\,P_T\otimes U_P$ for a phase $c$ and a unitary $U_P$ on $\mathcal H_U$. In particular, for every $|\psi\rangle\in\mathcal H_T$ and every output state $|v\rangle$, $|v\rangle\in|\psi\rangle\otimes\mathcal H_U$ if and only if $P|v\rangle\in P_T|\psi\rangle\otimes\mathcal H_U$.
\end{lemma}

\begin{proof}
$\bar P_T=\prod_j\bar X_j^{x_j}\bar Z_j^{z_j}$ acts as $P_T$ on $\mathcal H_T$, and $\bar P_T^\dagger P$ commutes with every
tracked generator, so it acts as $I_T\otimes U_P$ up to a phase (\Cref{def:tracked}), and $P=\bar P_T(\bar P_T^\dagger P)$ acts as $P_T\otimes U_P$ up to a phase. Since $U_P$ is unitary, it maps $\mathcal H_U$ onto itself, which gives the second statement.
\end{proof}

In particular, \Cref{lem:tracked-part} applies to the output Pauli $\varphi_{\rm out}(F)$ of a fault set in
\Cref{lem:faulty-run}.

\begin{lemma}[Tracked parts of faults agree]
\label{lem:tracked-faults}
For every fault set $F$ of $\mathsf{Grow}$, $\varphi_{\rm out}(F)$ and $\varphi_{\rm out}(\Phi F)$ have the same tracked part,
$\varphi_{\rm out}(F)_T=\varphi_{\rm out}(\Phi F)_T$ as operators $X^xZ^z$ on $\mathcal H_T$, under the identification of the tracked
generators $\tau\bar X_j\leftrightarrow\bar X_j$, $\tau\bar Z_j\leftrightarrow\bar Z_j$.
\end{lemma}

\begin{proof}
The tracked part $X^xZ^z$ is defined by the commutation bits $x_j=\omega(P,\bar Z_j)$ and $z_j=\omega(P,\bar X_j)$, with no
free phase, so it suffices that the bits agree.  For every tracked generator $L$,
\[
  \omega\big(\tau L,\varphi_{\rm out}(F)\big)=\omega\big(L,\pi \varphi_{\rm out}(F)\big)=\omega\big(L,\varphi_{\rm out}(\Phi F)\big)
\]
by \ref{A:maps} and \Cref{lem:Phi-push}. The statement follows.
\end{proof}

\subsubsection{The frame}

We now discuss the frame. A \emph{frame} here is a fixed unitary $\Theta$ on the tracked qubits relating the outputs of two circuits, such that the tracked
state of one is $\Theta$ applied to the tracked state of the other, for every record and input. A fixed frame causes no harm, and one can think of it as a deterministic, benign correction, analogous to a Pauli frame in a Clifford circuit. In fact, the next results show that $\Theta$ is indeed a Pauli frame.

Let $\tilde b$ be an admissible record of $\mathsf{Grow}$ and $b=\beta(\tilde b)$, which is admissible with the same branch code
$C(b)$ (\Cref{lem:port-codes}).  By \Cref{lem:branch}(c), $K_b=c_bV_b\Pi_{C(b)}$ and $K_{\tilde b}=c_{\tilde b}\widetilde V_{\tilde b}\Pi_{C(b)}$. This allows us to define the following map comparing $C(b)$ on Grow and Stay.

\begin{definition}[The comparison map]
\label{def:comparison}
The \emph{comparison map} is
\[
  J_{\tilde b}=\widetilde V_{\tilde b}V_b^{-1}\qquad\text{on the image }\mathcal H_T\otimes W_b\text{ of }V_b\ (\Cref{lem:structure}),
\]
which is an isometry into the output of $\mathsf{Grow}$, so that $K_{\tilde b}=(c_{\tilde b}/c_b)\,J_{\tilde b}\,K_b$.
\end{definition}

Hence, the branch of $\mathsf{Grow}$ is
the branch of $\mathsf{Stay}$ followed by $J_{\tilde b}$. The rest of this section will show that $J$ defines a Pauli frame.
A priori, $J_{\tilde b}$ is an arbitrary isometry, which may depend on $\tilde b$.  The next lemma shows that it
intertwines each tracked generator $L$ of $\mathsf{Stay}$ with its copy $\tau L$ in $\mathsf{Grow}$, up to a sign that does
not depend on $\tilde b$.  Intertwining with every $X_j$ and $Z_j$ pins an isometry down on $\mathcal H_T$
(\Cref{lem:signs-pauli}), which subsequently defines the frame.

Both sides are maps on $\mathcal H_T\otimes W_b$: $L$ acts as $X_j$ or $Z_j$ on
$\mathcal H_T$ and as the identity on $\mathcal H_U$ (\Cref{def:tracked}), so it preserves $\mathcal H_T\otimes W_b$.

In the next statement, note that $L$ is said to act on $\mathcal{H}_T \otimes W_b$ by extending it onto $W_b$ as the identity.

\begin{lemma}[Intertwining]
\label{lem:intertwining}
For every tracked generator $L$, on $\mathcal H_T\otimes W_b$,
\[
  \tau L\,J_{\tilde b}=\eta_L\,J_{\tilde b}\,L,\qquad \eta_L=\epsilon(\alpha_L)(-1)^{\langle a_L,e\rangle},
\]
and $\eta_L$ does not depend on $\tilde b$.
\end{lemma}

\begin{proof}
Write $J=J_{\tilde b}$, and $\lambda_L$ for the sign of $\alpha_L$.  We write the branch identities of $\alpha_L$ in
$\mathsf{Stay}$ and of its copy in $\mathsf{Grow}$, restrict both to $C(b)$, and eliminate the input Pauli $W(L_{\rm in})$
between them.  The copy of $\alpha_L$ has sign $\lambda_L\epsilon(\alpha_L)$ and parity $\tau_{\rm rec}a_L$ (\Cref{lem:copy}), and
$\langle\tau_{\rm rec}a_L,\tilde b\rangle=\langle a_L,b\rangle+\langle a_L,e\rangle$ (\Cref{lem:beta}(b)).  So
\begin{align*}
  L\,K_b&=s\,K_b\,W(L_{\rm in}), & s&=\lambda_L(-1)^{\langle a_L,b\rangle} &&\text{(\Cref{def:tracked}, \eqref{eq:branch-identity})},\\
  \tau L\,K_{\tilde b}&=s'\,K_{\tilde b}\,W(L_{\rm in}), & s'&=\lambda_L\,\epsilon(\alpha_L)(-1)^{\langle a_L,b\rangle+\langle a_L,e\rangle} &&\text{(the same, for the copy)}.
\end{align*}
Since $L_{\rm in}$ is the input of an ancestry, $W(L_{\rm in})$ commutes with $S_C(b)$ (\Cref{lem:branch}(b)), so it commutes
with $\Pi_{C(b)}$ and preserves $C(b)$.  With $K_b=c_bV_b\Pi_{C(b)}$ and $K_{\tilde b}=c_{\tilde b}\widetilde V_{\tilde b}\Pi_{C(b)}$, the two
identities restrict to
\begin{equation}
  L\,V_b=s\,V_b\,W(L_{\rm in}),\qquad \tau L\,\widetilde V_{\tilde b}=s'\,\widetilde V_{\tilde b}\,W(L_{\rm in})\qquad\text{on }C(b).
  \label{eq:intertwining-restricted}
\end{equation}
$V_b$ maps $C(b)$ isometrically onto $\mathcal H_T\otimes W_b$ (\Cref{lem:structure}), so it can be inverted there, and since
$s=\pm1$ the first identity gives $V_bW(L_{\rm in})V_b^{-1}=s\,L$ on $\mathcal H_T\otimes W_b$.  Hence, on $\mathcal H_T\otimes W_b$,
\begin{align*}
  \tau L\,J&=\tau L\,\widetilde V_{\tilde b}V_b^{-1} &&\text{(\Cref{def:comparison})}\\
  &=s'\,\widetilde V_{\tilde b}\,W(L_{\rm in})\,V_b^{-1} &&\text{(second identity of \eqref{eq:intertwining-restricted})}\\
  &=s'\,\widetilde V_{\tilde b}V_b^{-1}\,\big(V_bW(L_{\rm in})V_b^{-1}\big)=s\,s'\,J\,L &&\text{(first identity)}.
\end{align*}
Finally $ss'=\epsilon(\alpha_L)(-1)^{\langle a_L,e\rangle}=\eta_L$, since $\lambda_L^2=1$ and the record-dependent factors
$(-1)^{\langle a_L,b\rangle}$ cancel.  This does not depend on $\tilde b$.
\end{proof}

The intertwining relation pins down $J_{\tilde b}$ on the tracked qubits. The following statement is a standard linear algebra calculation, but tells us what the frame we should aim for is.
It says that an isometry $J$ on some space $(\mathbb C^2)^{\otimes k}\otimes W$ of $k$ tracked qubits tensored with the rest, that
commutes with every $X_j$ and $Z_j$ on the first factor up to fixed signs, can act there only by a Pauli.  From the signs we can build the Pauli $\Theta=X^{z_0}Z^{g}$, which conjugates $X_j$ and $Z_j$ by exactly those signs.  Undoing it,
$(\Theta^\dagger\otimes I)J$ commutes with every $X_j$ and $Z_j$, hence with every operator on the first factor, so it is
the identity there tensored with an isometry $\iota$.

\begin{lemma}[Fixed signs force a Pauli]
\label{lem:signs-pauli}
Let $J:(\mathbb C^2)^{\otimes k}\otimes W\to(\mathbb C^2)^{\otimes k}\otimes W'$ be an isometry, and suppose there are signs
$\eta_{X_j},\eta_{Z_j}\in\{\pm1\}$ with $(X_j\otimes I)J=\eta_{X_j}J(X_j\otimes I)$ and $(Z_j\otimes I)J=\eta_{Z_j}J(Z_j\otimes I)$ for all $j$.
Then $J=\Theta\otimes\iota$, where $\Theta=X^{z_0}Z^{g}$ with $(z_0)_j=1$ exactly when $\eta_{Z_j}=-1$ and $g_j=1$ exactly when
$\eta_{X_j}=-1$, and $\iota:W\to W'$ is an isometry.
\end{lemma}
\proofdeferred

\begin{corollary}[Grow is like Stay up to a fixed frame]
\label{cor:product}
There is a Pauli $\Theta$ on $\mathcal H_T$, the $k_T$ tracked logical qubits, such that for every admissible record $\tilde b$ of
$\mathsf{Grow}$, with $b=\beta(\tilde b)$:
\begin{enumerate}[label=(\alph*),nosep]
  \item $J_{\tilde b}=\Theta\otimes\iota_{\tilde b}$ on $\mathcal H_T\otimes W_b$, with $\iota_{\tilde b}:W_b\to\mathcal H_U$ an isometry and
$\mathcal H_U$ that of $\mathsf{Grow}$.  Explicitly, $\Theta=X^{z_0}Z^{g}$ with, mod 2,
\[
  (z_0)_j=\tfrac{h-1}2\langle x,z\rangle_{\bar Z_j}+\langle a_{\bar Z_j},e\rangle,\qquad
  g_j=\tfrac{h-1}2\langle x,z\rangle_{\bar X_j}+\langle a_{\bar X_j},e\rangle,
\]
where $\langle x,z\rangle_L$ is computed on the slice at $t_B$ of the ancestry $\alpha_L$ (\Cref{lem:copy}), $a_L$ is its parity, and $e$ is
the record shift of \Cref{lem:sign-ratio}(c).
  \item For the input $|\chi\rangle$ and every $|\psi\rangle\in\mathcal H_T$, $K^{\mathsf{Grow}}_{\tilde b}|\chi\rangle\in\Theta|\psi\rangle\otimes\mathcal H_U$ if and only if $K^{\mathsf{Stay}}_b|\chi\rangle\in|\psi\rangle\otimes\mathcal H_U$.
  \item $\mathsf{Grow}$ is well posed, with fault-free tracked state $\Theta|\psi_0(r)\rangle$.
\end{enumerate}
\end{corollary}

\begin{proof}
\leavevmode\par\noindent (a) On $\mathcal H_T=(\mathbb C^2)^{\otimes k_T}$ the tracked generators act as $X_j,Z_j$, in both experiments.  By
\Cref{lem:intertwining}, $J_{\tilde b}$ satisfies the hypotheses of \Cref{lem:signs-pauli} with the signs $\eta_L$, which do
not depend on $\tilde b$. Hence, $J_{\tilde b}=\Theta\otimes\iota_{\tilde b}$ with one Pauli $\Theta$ for all $\tilde b$.

\par\noindent (b) We use (a) to study the output states.  $K_{\tilde b}|\chi\rangle=(c_{\tilde b}/c_b)JK_b|\chi\rangle$, and $K_b|\chi\rangle\in\mathcal H_T\otimes W_b$. So it suffices to show that a vector $|v\rangle\in\mathcal H_T\otimes W_b$ lies in $|\psi\rangle\otimes\mathcal H_U$ if and only if $J|v\rangle$ lies in $\Theta|\psi\rangle\otimes\mathcal H_U$.  Write $|v\rangle=\sum_t|t\rangle\otimes|w_t\rangle$ in a basis of $\mathcal H_T$ whose first vector is proportional to $|\psi\rangle$.  Then $J|v\rangle=\sum_t\Theta|t\rangle\otimes\iota_{\tilde b}|w_t\rangle$, and the $\Theta|t\rangle$ again form a basis, since $\Theta$ is unitary.  So $J|v\rangle$ lies in $\Theta|\psi\rangle\otimes\mathcal H_U$ if and only if $\iota_{\tilde b}|w_t\rangle=0$ for every other basis vector.  Since $\iota_{\tilde b}$ is injective, this holds if and only if those $|w_t\rangle$ vanish, that is, if and only if $|v\rangle\in|\psi\rangle\otimes\mathcal H_U$.

\par\noindent (c) To show the well-posedness of $\mathsf{Grow}$, we must show that, for each $r\in\mathsf{Acc}_K$ of positive probability, the accepted positive records $\tilde b$ of $\mathsf{Grow}$ with $r_K(\tilde b)=r$ all give the same tracked state, and that such records exist. For such $\tilde b$, the record $\beta(\tilde b)$ of $\mathsf{Stay}$ is accepted and positive with the same $r_K$ (\Cref{lem:port-codes}(b), (c)), so $K_b|\chi\rangle\in|\psi_0(r)\rangle\otimes\mathcal H_U$, and by (b) $K_{\tilde b}|\chi\rangle\in\Theta|\psi_0(r)\rangle\otimes\mathcal H_U$, where $\Theta|\psi_0(r)\rangle$ depends only on $r$. Such records exist by \Cref{lem:positive}(b), applied to $\mathsf{Grow}$.
\end{proof}

It is worth pausing on why we have gone to such lengths to abstract out and identify the tracked states and their algebra. The states of $\mathsf{Grow}$ look like lifts of those of
$\mathsf{Stay}$, and so do the operators we track on them: the tracked generators of $\mathsf{Grow}$ are the copies
$\tau\bar X_j$, $\tau\bar Z_j$.  One might hope to compare the two experiments directly, copying the tracked state along with
its operators.  Instead, we have split off an abstract tracked space $\mathcal H_T$ in each experiment, and related the two
through the comparison map $J$.  The reason for this boils down to the fact that the copy does not respect the algebra of the operators:
$i\,\tau\bar X\,\tau\bar Z=(-1)^{(h-1)/2}\,\tau\bar Y$ for $\bar Y=i\bar X\bar Z$ (\Cref{lem:sign-ratio}(a)), so for
$h\equiv3\pmod4$ the copy of $\bar Y$ is not the product of the copies.  Copying element by element is therefore not an
identification of the tracked algebras, and there is no canonical way to carry a tracked state from $\mathsf{Stay}$ to
$\mathsf{Grow}$, hence leading to all this effort in re-identifying the tracked algebras.

\subsubsection{The theorem}

\begin{proposition}[Run by run]
\label{prop:run}
Let $F$ be a fault set of $\mathsf{Grow}$ and $\tilde b$ a record of
$\mathsf{Grow}$ accepted and reached under $F$, and put $b=\beta(\tilde b)$.  Then:
\begin{enumerate}[label=(\alph*),nosep]
  \item $b$ is an accepted record of $\mathsf{Stay}$, with $r_K(b)=r_K(\tilde b)$, and it is reached under
  $\Phi F$ for $|\chi\rangle$;
  \item for every $|\psi\rangle\in\mathcal H_T$, $K^{\mathsf{Grow},F}_{\tilde b}|\chi\rangle\in\Theta|\psi\rangle\otimes\mathcal H_U$ if and only if
  $K^{\mathsf{Stay},\Phi F}_b|\chi\rangle\in|\psi\rangle\otimes\mathcal H_U$, and the fault-free tracked states are related by $\Theta$.
\end{enumerate}
So, for such $\tilde b$, $F$ is harmful at $\tilde b$ if and only if $\Phi F$ is harmful at $\beta(\tilde b)$.
\end{proposition}

\begin{proof}
Put $\tilde b'=\tilde b+m(F)$ and $b'=\beta(\tilde b')=b+m(\Phi F)$ (\Cref{lem:beta}(c)).  Since
$\tilde b$ is reached, $\tilde b'$ is positive for $|\chi\rangle$ (\Cref{lem:faulty-run}), hence admissible; so
$b'$ is admissible and positive (\Cref{lem:port-codes}).

\par\noindent (a) $b$ is accepted, with $r_K(b)=r_K(\tilde b)$, by \Cref{lem:port-codes}(c).  $b$ is reached under $\Phi F$, since $b+m(\Phi F)=b'$ is positive (\Cref{lem:faulty-run}).
\par\noindent (b) We push each fault to the output and compare the fault-free branches with \Cref{cor:product}(b).
Fix $|\psi\rangle\in\mathcal H_T$, and write $P_T=\varphi_{\rm out}(F)_T=\varphi_{\rm out}(\Phi F)_T$, which agree by
\Cref{lem:tracked-faults}.  By \Cref{lem:faulty-run}, each faulty run is a fault-free run at the shifted record, followed by
its output Pauli:
\[
  K^F_{\tilde b}|\chi\rangle=\zeta_F\,\varphi_{\rm out}(F)\,K_{\tilde b'}|\chi\rangle,\qquad
  K^{\Phi F}_b|\chi\rangle=\zeta_{\Phi F}\,\varphi_{\rm out}(\Phi F)\,K_{b'}|\chi\rangle .
\]
Since $\tilde b'$ is admissible and $\beta(\tilde b')=b'$, we have
\begin{align*}
  K^F_{\tilde b}|\chi\rangle\in\Theta|\psi\rangle\otimes\mathcal H_U
  &\iff K_{\tilde b'}|\chi\rangle\in P_T^\dagger\Theta|\psi\rangle\otimes\mathcal H_U &&\text{(\Cref{lem:tracked-part})}\\
  &\iff K_{\tilde b'}|\chi\rangle\in\Theta P_T^\dagger|\psi\rangle\otimes\mathcal H_U &&\text{(Paulis commute up to sign)}\\
  &\iff K_{b'}|\chi\rangle\in P_T^\dagger|\psi\rangle\otimes\mathcal H_U &&\text{(\Cref{cor:product}(b))}\\
  &\iff K^{\Phi F}_b|\chi\rangle\in|\psi\rangle\otimes\mathcal H_U &&\text{(\Cref{lem:tracked-part})}.
\end{align*}
This proves the first statement.  The fault-free statement is \Cref{cor:product}(c).

Taking $|\psi\rangle=|\psi_0(r)\rangle$ in (b), whose image $\Theta|\psi_0(r)\rangle$ is the fault-free tracked state of $\mathsf{Grow}$, the condition of \Cref{def:harmful} on the tracked state holds in $\mathsf{Grow}$ at
$\tilde b$ exactly when it holds in $\mathsf{Stay}$ at $b$.  Since $\tilde b$ is accepted and reached under $F$ by hypothesis, and $b$ is accepted and reached under $\Phi F$ by (a), this gives the last statement.
\end{proof}

\begin{theorem}[Growing costs no fault distance]
\label{thm:growth-full}
Let $\widetilde C$ be a valid lift of $C$ of odd degree $h$ along a Tanner multigraph $\widehat T$, $\sigma$ a
schedule of $C$ along $\widehat T$, $r\ge1$, and $K$ a prefix with input $|\chi\rangle$, acceptance set
$\mathsf{Acc}_K$, readout set $\mathcal O$ and tracked generators as in
Sec.~\ref{sec:experiments}, with $K$ well posed (\Cref{def:wellposed}).  If $F$ is harmful at $\tilde b$ in $\mathsf{Grow}(K)$, then
$\Phi F$ is harmful at $\beta(\tilde b)$ in $\mathsf{Stay}(K)$.  Hence
\[
  f\big(\mathsf{Grow}(K)\big)\ \ge\ f\big(\mathsf{Stay}(K)\big),
\]
for the fault distance of \Cref{def:harmful}, with the weight of Sec.~\ref{sec:circuits} or that of
\Cref{rem:weights}.
\end{theorem}

\begin{proof}
Let $F$ be harmful at $\tilde b$ in $\mathsf{Grow}(K)$.  Then $\tilde b$ is accepted and reached under $F$, so by \Cref{prop:run}, $\Phi F$ is harmful at $\beta(\tilde b)$ in $\mathsf{Stay}(K)$.  Since $|\Phi F|\le|F|$, every harmful fault set of $\mathsf{Grow}(K)$ gives one of $\mathsf{Stay}(K)$ of no larger weight, so $f(\mathsf{Grow}(K))\ge f(\mathsf{Stay}(K))$.  By \Cref{cor:skeleton}, the statement for the skeleton is the statement for the real prefix.
\end{proof}

\subsection{Deferred proofs}
\label{sec:deferred}

This section collects proofs of statements that the argument needs but whose proofs add little to it.

\subsubsection*{Proof of \Cref{lem:layer} (one layer)}

\begin{proof}[Proof of \Cref{lem:layer}]
By \Cref{lem:choi}, the ancestries of the layer are the stabilizers of its records-Choi state that are $Z$-type on
the records. We consider the stabilizers of the records-Choi state before and after the layer, using
the standard update rules for stabilizer states, and at the end pick out those that are $Z$-type on the records.

We start from $|\Phi\rangle$ on the input ports and their copy $\mathsf{In}'$. Since this is a product of Bell states, we know that its stabilizer group comprises $W(S)\otimes W(S)^{\mathsf T}$ for every Pauli $S$ on the input ports.

\emph{Fresh qubits and $U$.}  Adding the fresh qubits in $|0\rangle$ adds the stabilizers $Z^s$ on them, for any
$s\in\Ftwo^{f}$, and $U$ conjugates the first tensor factor. After these two steps the stabilizer group is
\[
  \Big\{\pm\,W\big(\overline U(S\oplus z_s)\big)\otimes W(S)^{\mathsf T}\ :\ \forall \ S,\ s\in\Ftwo^{f}\Big\}.
\]

\emph{Measurements.}  We write the measurement of $W(q_i)$ in deferred form onto a record qubit $i$ in $|0\rangle$. This turns the record qubit's stabilizer $Z_i$ into $W(q_i)\otimes Z_i$. It leaves unchanged
the stabilizers that commute with $W(q_i)$, and it attaches $X_i$ to those that anticommute with it. Since the $q_i$
commute with each other, after all $r$ measurements a stabilizer $\pm W\big(\overline U(S\oplus z_s)\big)\otimes
W(S)^{\mathsf T}$ carries $X_i$ on exactly those record qubits $i$ whose $q_i$ anticommutes with
$\overline U(S\oplus z_s)$.

\emph{Picking out the ancestries.}  The stabilizer group after the layer is generated by the $W(q_i)\otimes Z_i$ and by
the stabilizers of the previous step, with their attached $X_i$. A product of these is $Z$-type on the records exactly
when the attached $X_i$ cancel, that is, when the Pauli $\overline U(S\oplus z_s)$ of the product commutes with every
$q_i$. So the stabilizers that are $Z$-type on the records are the products
\[
  \pm\,\Big(\textstyle\prod_iZ_i^{a_i}\Big)\otimes W\Big(\overline U(S\oplus z_s)+\textstyle\sum_ia_iq_i\Big)\otimes W(S)^{\mathsf T},
  \qquad \overline U(S\oplus z_s)\ \text{commuting with every }q_i .
\]
By \Cref{lem:choi}, these are exactly the ancestries $(S,a,S')$ with $S'$ of the stated form.
\end{proof}

\subsubsection*{Proof of \Cref{lem:skeleton} (the skeleton)}

\begin{proof}[Proof of \Cref{lem:skeleton}]
  First we note that a single gadget, with its outcomes postselected, acts as $c_jG_j$ on its input, tensored with a fixed state of its measured qubits. Then we replace the gadgets of the skeleton by these operators one at a time, which follows closely the technique used in Ref.~\vcite{BaladaGaggioli_arXiv_2026_cultivation_limits}.

Let $G=G_j$ act on qubits $q_1,\dots,q_k$, with resource state $|\chi_j\rangle$ on the resource ports $a$ (and $b$).
Eq.~(1) and the proof of Prop.~16 of \vcite{BaladaGaggioli_arXiv_2026_cultivation_limits} give, for every state
$|\phi\rangle$ of $q$,
\begin{align*}
  \langle0|_a^{\otimes k}\,\textstyle\prod_i\mathrm{CX}_{q_i\to a_i}\big(|\phi\rangle_q\otimes|\chi_j\rangle_a\big)
    &=2^{-k/2}\,G|\phi\rangle_q &&\text{($G$ diagonal, $|\chi_j\rangle=G|+\rangle^{\otimes k}$)},\\
  \langle\Phi^+|^{\otimes k}_{q,a}\big(|\phi\rangle_q\otimes|\chi_j\rangle_{a,b}\big)
    &=2^{-k}\,G|\phi\rangle_b &&\text{($|\chi_j\rangle=(I_a\otimes G_b)|\Phi^+\rangle^{\otimes k}_{a,b}$)}.
\end{align*}
Here $|\Phi^+\rangle=(|00\rangle+|11\rangle)/\sqrt2$ is normalized, unlike the $|\Phi\rangle$ of Sec.~\ref{sec:ancestries}.
They state the first identity for basis states $|x\rangle$, but it straightforwardly extends to every $|\phi\rangle$ by linearity. In the second
identity the output is on $b$; in the skeleton we relabel $b$ as $q$ (alternatively, imagine a noiseless SWAP gate), with the measured qubits becoming
spent qubits of the gadget.  The measurements of the gadget, with their outcomes
fixed to the postselected values, project its measured qubits onto a fixed state $|s_j\rangle$; so the gadget acts
on $|\phi\rangle\otimes|\chi_j\rangle$ as $c_j\,G|\phi\rangle\otimes|s_j\rangle$, for every $|\phi\rangle$.

Now $K^F_{r|_K}$ is the product of the layers of $K$, with the measurement projections determined
by $r|_K$ and the faults $F$ between them.  $K^{{\rm sk},F}_r$ is the same product with each $G_j$
replaced by its gadget, with outcomes fixed by $r$.  The qubits of $|\chi_j\rangle$ are untouched before
gadget $j$, so we can imagine tensoring it in at the point of the gadget. A fault at the location of $G_j$ is mapped to one that acts after
the gadget \vcite[App.~B]{BaladaGaggioli_arXiv_2026_cultivation_limits}. The identities above hold for any
$|\phi\rangle$, so it does not matter whether the state at the point of the gadget had previously experienced faults.  With all this in mind, replacing the gadgets one at a time by
$c_jG_j\otimes|s_j\rangle$ turns the skeleton's product into $c\,K^F_{r|_K}\otimes|s\rangle=c\,|\psi^F_K(r|_K)\rangle\otimes|s\rangle$, with
$c=\prod_jc_j$ and $|s\rangle=\bigotimes_j|s_j\rangle$.

\end{proof}

\subsubsection*{Proof of \Cref{lem:Phi-push} ($\Phi$ intertwines pushing)}

\begin{proof}[Proof of \Cref{lem:Phi-push}]
Both sides of both identities are additive, so we can take $F$ to be a single fault. Flips of measurements are immediate. A flip of a measurement, which does not leave any Pauli on the output, maps under $\Phi$ to a flip of its image, and $\pi_{\rm rec}$ sums
the copies of a measurement, so $\pi_{\rm rec}m(F)=m(\Phi F)$. Subsequently, the rest of this proof does casework for Pauli faults.

Let $\tilde\varphi$ be a Pauli fault of $\mathsf{Grow}$, and write $\tilde\varphi_t$ for its push
to cut $t$, and $(\Phi\tilde\varphi)_t$ for the push of $\Phi\tilde\varphi$ in $\mathsf{Stay}$. We claim that
\[
  \pi(\tilde\varphi_t)=(\Phi\tilde\varphi)_t\qquad\text{at every cut $t$ from $t_B$ onwards (i.e., after $K$).}\tag{$\ast$}
\]
To show this, we check it at a \emph{starting cut} for the fault, and then check that each later step preserves it.
The starting cut is $t_B$ for faults placed up to $t_B$, and the cut just after its location for a fault of the rounds.
\begin{itemize}[nosep]
  \item \emph{Faults in $K$.}  $\Phi$ is the identity on such a fault, and it is pushed through $K$ in the same way in
  both experiments.  Between the end of $K$ and $t_B$, $\mathsf{Grow}$ only runs the Bell preparation, which does not
  act on sheet $0$, and $\mathsf{Stay}$ idles.  So at $t_B$ both pushes are the same Pauli, on sheet $0$, and $\pi$ leaves it unchanged.
  \item \emph{Faults of the Bell preparation.}  Such a fault has push $\overrightarrow{\varphi}$ at the cut
  $t_B$, such that $\pi\big(\overrightarrow{\varphi}\big)$ is $\Phi\varphi$ by the definition of $\Phi$.
  \item \emph{Faults of the rounds.}  A fault at the lift of a location $v$ has $\pi\tilde\varphi=\Phi\tilde\varphi$, again
  by the definition of $\Phi$.
\end{itemize}

Pushing through a lifted unitary layer commutes with $\pi$ by \ref{A:rounds}(b).
Pushing through a measurement layer or preparation of fresh qubits does not change a Pauli. This proves $(\ast)$.

With $(\ast)$ in hand, we can now give the identities. A fault flips a measurement of $q$ at cut $t$ exactly when its push $\varphi_t$ has
$\omega(\varphi_t,q)=1$. Take a measurement $q$ of the rounds or the readout of $\mathsf{Stay}$. By \eqref{eq:lift-measured},
$\tau q$ is the product of the copies of $q$, so using $(\ast)$ we get,
\[
  \sum_{\text{copies }\tilde q\text{ of }q}\omega(\tilde\varphi_t,\tilde q)=\omega(\tilde\varphi_t,\tau q)=\omega(\pi\tilde\varphi_t,q)
  =\omega\big((\Phi\tilde\varphi)_t,q\big).
\]
The left side is the number of flipped copies, modulo $2$, that is, $(\pi_{\rm rec}m(\tilde\varphi))_q$, and the right
side is $m(\Phi\tilde\varphi)_q$. The measurements of $K$ are flipped only by faults in $K$, where $\Phi$ is the
identity. This gives the first identity. The second identity is obtained simply by taking $t$ in $(\ast)$ to be the final time step.
\end{proof}

\subsubsection*{Proof of \Cref{cor:skeleton} (skeleton and real prefix)}

\begin{proof}[Proof of \Cref{cor:skeleton}]
The two experiments differ only in the prefix, so we compare their runs record by record using \Cref{lem:skeleton},
and then check the three conditions of harm (\Cref{def:harmful}).

Both experiments run the prefix, then the same remaining circuit (the idle step or the Bell preparation, the rounds
and the readout), which never acts on the measured qubits of the gadgets.  By \Cref{lem:skeleton}, for every fault set
$F$ and every record $b$ whose gadget outcomes take their postselected values, the run of $\mathsf E$ at $b$ is $c$ times
the run of $\mathsf E^{\rm real}$ at $b^{\rm real}$, tensored with the fixed state $|s\rangle$ of the gadgets' measured qubits, with
$c>0$ and $|s\rangle$ independent of $F$ and $b$.
\begin{itemize}[nosep]
  \item \emph{Reached.}  One run is nonzero if and only if the other is, since $c\neq0$.
  \item \emph{Accepted.}  Acceptance is defined through the acceptance set and detectors of the skeleton in both
  experiments, and records with other gadget outcomes are never accepted.
  \item \emph{Tracked state.}  The scalar $c$ is nonzero, and $|s\rangle$ lies in the untracked factor. So, for every $|\psi\rangle\in\mathcal H_T$, the run of $\mathsf E$ lies in $|\psi\rangle\otimes\mathcal H_U$ if and only if the run of $\mathsf E^{\rm real}$ does, and with $F=\emptyset$ the fault-free tracked states $|\psi_0(r)\rangle$ agree.
\end{itemize}
So $F$ is harmful for $\mathsf E$ at $b$ if and only if it is harmful for $\mathsf E^{\rm real}$ at $b^{\rm real}$.
Finally, fault sets correspond location by location with the same weights: a fault at a non-Clifford gate of the real
prefix is the corresponding Pauli fault of the skeleton (Sec.~\ref{sec:experiments}).  So the harmful fault sets, and the
fault distances, agree.
\end{proof}

\subsubsection*{Proof of \Cref{lem:signs-pauli} (fixed signs force a Pauli)}

\begin{proof}[Proof of \Cref{lem:signs-pauli}]
We compute $J$ on the basis vectors $|x\rangle\otimes|w\rangle$, with $x\in\Ftwo^k$ and $|w\rangle\in W$. We will do so in three
steps: first, we see where $|0\rangle\otimes|w\rangle$ goes, which defines $\iota$; then where $|x\rangle\otimes|w\rangle$ goes;
and finally we identify the result with $\Theta\otimes\iota$.

Since $Z_j|0\rangle=|0\rangle$, the $Z_j$ relation gives, for every $|w\rangle\in W$,
\[
  (Z_j\otimes I)\,J(|0\rangle\otimes|w\rangle)=\eta_{Z_j}\,J(Z_j|0\rangle\otimes|w\rangle)=\eta_{Z_j}\,J(|0\rangle\otimes|w\rangle).
\]
This tells us $J(|0\rangle\otimes|w\rangle)$ is an eigenvector of every $Z_j\otimes I$ with eigenvalue $\eta_{Z_j}$.  These vectors are exactly
$|z_0\rangle\otimes|w'\rangle$ with $|w'\rangle\in W'$, so $J(|0\rangle\otimes|w\rangle)=|z_0\rangle\otimes\iota|w\rangle$ for some $\iota|w\rangle\in W'$.  This
defines $\iota$. The fact that $\iota$ is linear and isometric follows from the fact that $J$ is.

Next we check an arbitrary $x$. The $X_j$ relation can be rewritten as $J(X_j\otimes I)=\eta_{X_j}(X_j\otimes I)J$. Write
$|x\rangle=X^x|0\rangle$ and move each $X_j$ through $J$:
\[
\begin{aligned}
  J(|x\rangle\otimes|w\rangle)&=\Big(\prod_j\eta_{X_j}^{x_j}\Big)(X^x\otimes I)\,J(|0\rangle\otimes|w\rangle)\\
  &=(-1)^{\langle g,x\rangle}(X^x\otimes I)\big(|z_0\rangle\otimes\iota|w\rangle\big)\\
  &=(-1)^{\langle g,x\rangle}\,|x+z_0\rangle\otimes\iota|w\rangle .
\end{aligned}
\]

Finally, we can check the proposed form of $\Theta$. The Pauli $\Theta=X^{z_0}Z^g$ acts as $\Theta|x\rangle=(-1)^{\langle g,x\rangle}|x+z_0\rangle$, so
$J(|x\rangle\otimes|w\rangle)=\Theta|x\rangle\otimes\iota|w\rangle$ for every basis vector, that is, $J=\Theta\otimes\iota$.
\end{proof}

\section{Circuits, decoders, and post-selectors for cultivation in the Gross code}
\label{sec:gross-methods}
In this section, we describe the Gross code example of the main text. This is kept deliberately qualitative and light; the explicit circuits, check matrices, detectors, and so on will be made available in the accompanying repository~\vcite{Lee_quotient_cultivation_repo}.

\subsection{Two-block codes}
\label{sec:two-block}

Let $G$ be a finite group.  Its regular representation has a basis vector $|g\rangle$ for every $g\in G$ and a
left and a right action,
\begin{equation}
L(g)\,|h\rangle=|gh\rangle,\qquad R(g)\,|h\rangle=|hg\rangle ,
\end{equation}
which extend linearly to the group algebra $\mathbb F_2[G]$.  For $a,b\in\mathbb F_2[G]$, the two-block
group-algebra code $C(a,b)$~\vcite{Lin_PRA_2024_2bga,Lee_arXiv_2026_bicycle_race} has $n=2|G|$ qubits in a left and
a right block, each indexed by $G$, and check matrices
\begin{equation}
H_X=\bigl(L(a)\ \big|\ R(b)\bigr),\qquad H_Z=\bigl(R(b)^{\mathsf T}\ \big|\ L(a)^{\mathsf T}\bigr).
\label{eq:two-block}
\end{equation}
The $X$ checks and the $Z$ checks are also indexed by $G$.  Writing $a=\sum_i a_i$ and $b=\sum_j b_j$ as sums of
group elements, the $X$ check at $g$ acts on the left qubits $a_i^{-1}g$ and on the right qubits $gb_j^{-1}$, and
the $Z$ check at $g$ acts on the left qubits $gb_j$ and on the right qubits $a_ig$.  Every check has weight
$|a|+|b|$, the number of terms of $a$ and $b$.  When $G$ is a product of two cyclic groups these are the bivariate
bicycle codes~\vcite{Bravyi_Nature_2024_bb_codes}.

In the main text we described a more general notion of quotient on a Tanner multigraph. Here we will only need the group algebraic notion, which on a code more or less coincides with the same notion on a group. Let $N$ be a normal subgroup of $G$, and let $\bar a,\bar b\in\mathbb F_2[G/N]$ be the
images of $a$ and $b$ in the group algebra of the quotient by $N$.  Then $C(\bar a,\bar b)$ over $G/N$ is a quotient of $C(a,b)$ of degree $|N|$, in the sense
of the main text: the cell of the qubit or check at the coset $gN$ consists of the $|N|$ qubits or checks at the
elements of $gN$. Conversely, $C(a,b)$ is a lift of $C(\bar a,\bar b)$ with these cells as fibers.  The lift is
strict exactly when the terms of $a$ remain distinct modulo $N$, and likewise those of $b$, so that the two codes
have the same check weight. This is the case for the quotient of the Gross code that we use.

\subsection{The Gross code and its fold}
\label{sec:gross-codes}

The Gross code~\vcite{Bravyi_Nature_2024_bb_codes} is the two-block code $C(a,b)$ of
\eqref{eq:two-block} over $G=\mathbb Z_{12}\times\mathbb Z_6$, with generators $x$ of order $12$ and $y$ of order
$6$, and
\begin{equation}
a = x^3+y+y^2,\qquad b = y^3+x+x^2 .
\end{equation}
It has parameters $[[144,12,12]]$ and checks of weight six.

\paragraph*{The quotient code ---}  Let $N=\langle x^4y^4\rangle=\{1,\,x^4y^4,\,x^8y^2\}$, which is a subgroup of $\mathbb Z_{12}\times\mathbb Z_6$ of order three.
The quotient group $G/N$ has order $24$ and is isomorphic to $\mathbb Z_{12}\times\mathbb Z_2$.
The six terms of $a$ and $b$ remain distinct modulo $N$, so the Gross code is a strict lift of this quotient.  The quotient has parameters $[[48,8,4]]$. This, along with other distances mentioned in this work, were calculated using tropidist~\vcite{Cheng_arXiv_2026_tropidist}.

\begin{figure}[!ht]
\centering
\includegraphics[width=0.95\textwidth]{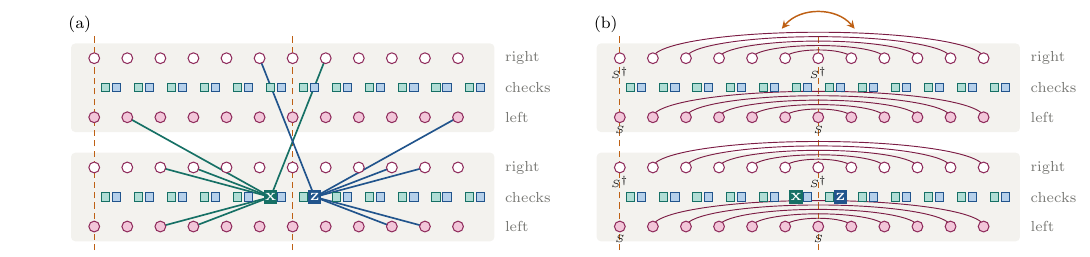}
\caption{The $[[48,8,4]]$ quotient of the Gross code and its fold.  The element $g=x^iy^j$ of $G/N$ is drawn
at horizontal position $u=i-j$ modulo $12$, in the lower band for even $j$ and in the upper band for odd $j$. The bands are glued by $(u,j+2)\equiv(u+6,j)$.  Each band has a row of left-block qubits (filled), a row of
$X$ checks (green) and $Z$ checks (blue), and a row of right-block qubits (open); the rows are offset horizontally so that
the fold $\sigma$ of \eqref{eq:fold} is the reflection $u\mapsto-u$, with mirror lines at $u=0$ and $u=6$ (dashed).
(a) One $X$ check with its six qubits, and the $Z$ check that is its image under the fold.  (b) The fold-transversal
gate: $CZ$ on each pair of mirror-image qubits (arcs) and $S$ or $S^\dagger$ on the eight qubits on the mirror
lines; the two checks of (a) are exchanged.}
\label{fig:fold}
\end{figure}
\paragraph*{The fold --- }  The following automorphism was found via numerical enumeration using nauty~\vcite{McKay_JSC_2014_nauty} through pynauty~\vcite{pynauty}. Let $\varphi$ be the automorphism of $G/N$ with $\varphi(x)=x^{-1}$ and $\varphi(y)=x^2y$.
Let
$P_\varphi$ be the permutation matrix with $P_\varphi|g\rangle=|\varphi(g)\rangle$.  The permutation
\begin{equation}
\sigma=\begin{pmatrix} P_\varphi & 0\\ 0 & L(y^{2})\,P_\varphi\end{pmatrix}
\label{eq:fold}
\end{equation}
of the left and right blocks of qubits of the quotient is an involution that exchanges its $X$ checks with its $Z$ checks.  It swaps $20$
pairs of qubits and fixes $8$, four in each block.  The fold-transversal gate
$F$~\vcite{Breuckmann_arXiv_2022_fold_transversal} applies $CZ$ to every swapped pair, $S$ to the fixed qubits of the
left block and $S^\dagger$ to those of the right block.  \Cref{fig:fold} shows the Tanner graph of the quotient and
the fold in a layout chosen to make $\sigma$ a reflection.

\paragraph*{Tracked and parked qubits --- }  As discussed in the main text, in this work we focus on cultivating one logical qubit. The remaining logical qubits are parked in $| + \rangle$ (two of them) and $| 0 \rangle$ (five of them). The tracked qubit has logical operators $\overline X_t=X(x_t)$ and $\overline Z_t$, both of weight eight, where $x_t$ denotes the support of $\overline X_t$. The exact supports of the chosen representatives will be made available in the repository.

\paragraph*{The check --- }  We perform the check by measuring $e^{-i\pi/4}U$ with $U=Z(w)\,F\,X(x_t)$, where the $Z$-type Pauli operator $Z(w)$ is needed to preserve the signs of the parked operators.  It has eigenvalues $\pm1$ on the code
space with the parked qubits fixed, and its $+1$ eigenstate on the tracked qubit is a $T$-type state.  The operator
$e^{-i\pi/4}U$ is measured by controlling $U$ on an ancilla prepared in a GHZ state and applying one $T^\dagger$ to
the ancilla, following the fold checks of Ref.~\vcite{Sahay_PRXQ_2026_fold_cultivation}. Controlled on an ancilla
qubit, a swapped pair receives a $CZ$ gate and a fixed qubit an $S^{\pm1}$ gate, preceded by a CNOT on
the qubits of $x_t$ and followed by a $CZ$ on the qubits of $w$.

\subsection{The circuit}
\label{sec:gross-circuit}

\begin{figure}[!ht]
\centering
\input{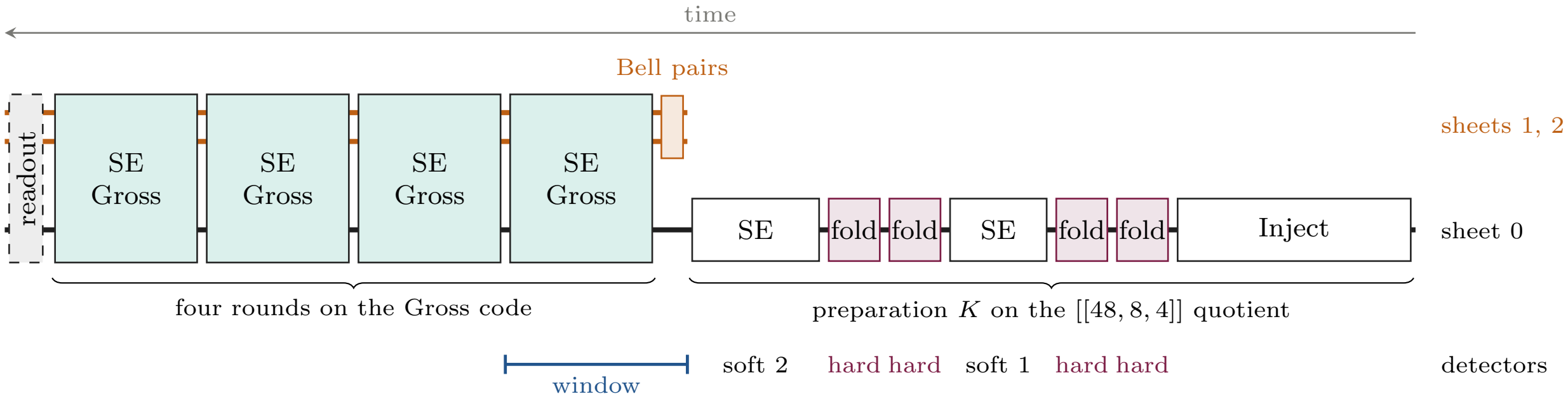}%
\begin{tikzpicture}[x=1cm,y=1cm,font=\scriptsize,
  blk/.style={inner sep=0pt,outer sep=0pt,align=center,minimum height=6.5mm},
  br/.style={decorate,decoration={brace,amplitude=3pt}}]
\draw[fig wire] (14.22,0)--(-0.474,0);
\draw[fig sheetwire] (6.636,1.22)--(-0.474,1.22);
\draw[fig sheetwire] (6.636,0.92)--(-0.474,0.92);
\node[fig op,blk,minimum width=2.428cm] (inj) at (12.956,0) {Inject};
\node[fig opmagic,blk,minimum width=0.532cm] (f1) at (11.376,0) {fold};
\node[fig opmagic,blk,minimum width=0.532cm] (f2) at (10.744,0) {fold};
\node[fig op,blk,minimum width=1.006cm] (s1) at (9.875,0) {SE};
\node[fig opmagic,blk,minimum width=0.532cm] (f3) at (9.006,0) {fold};
\node[fig opmagic,blk,minimum width=0.532cm] (f4) at (8.374,0) {fold};
\node[fig op,blk,minimum width=1.322cm] (s2) at (7.347,0) {SE};
\node[fig op,blk,draw=figSheet,fill=figSheet!14,minimum width=0.226cm,minimum height=6.5mm] (bell) at (6.478,1.07) {};
\node[figSheet,anchor=south] at (6.478,1.45) {Bell pairs};
\node[fig op,blk,fill=figXfill!45,minimum width=1.480cm,minimum height=17.5mm] (r1) at (5.530,0.535) {SE\\Gross};
\node[fig op,blk,fill=figXfill!45,minimum width=1.480cm,minimum height=17.5mm] (r2) at (3.950,0.535) {SE\\Gross};
\node[fig op,blk,fill=figXfill!45,minimum width=1.480cm,minimum height=17.5mm] (r3) at (2.370,0.535) {SE\\Gross};
\node[fig op,blk,fill=figXfill!45,minimum width=1.480cm,minimum height=17.5mm] (r4) at (0.790,0.535) {SE\\Gross};
\node[fig opgray,blk,dashed,minimum width=0.350cm,minimum height=17.5mm] (ro) at (-0.253,0.535) {\rotatebox{90}{readout}};
\node[anchor=west] at (14.370,0) {sheet 0};
\node[anchor=west,figSheet] at (14.370,1.07) {sheets 1, 2};
\draw[fig time] (14.22,2.05)--(-0.474,2.05) node[midway,above,figMute] {time};
\draw[br] (14.200,-0.5)--(6.656,-0.5) node[midway,below=3pt] {preparation $K$ on the $[[48,8,4]]$ quotient};
\draw[br] (6.300,-0.5)--(0.020,-0.5) node[midway,below=3pt] {four rounds on the Gross code};
\node[anchor=west] at (14.370,-1.4) {detectors};
\foreach \n in {f1,f2,f3,f4} \node[figTwist] at (\n |- 0,-1.4) {hard};
\node at (s1 |- 0,-1.4) {soft 1};
\node at (s2 |- 0,-1.4) {soft 2};
\draw[figZline,line width=0.9pt] (6.636,-1.4)--(4.740,-1.4) node[midway,below] {window};
\draw[figZline,line width=0.9pt] (6.636,-1.3)--(6.636,-1.5) (4.740,-1.3)--(4.740,-1.5);
\end{tikzpicture}
\caption{Stages of the circuit, time flowing right to left.  The lower row is the sheet of the Gross code that
holds the $[[48,8,4]]$ quotient, the upper row the other two sheets.  ``Inject'' is the unitary injection, ``fold''
one measurement of the checked operator with its GHZ ancilla, and ``SE'' one round of syndrome extraction, on the
quotient or on the Gross code.  Injection, the four fold measurements and the two rounds on the quotient form the
preparation $K$.  Block widths are proportional to the number of gate steps.  Below, the detector classes of \Cref{sec:gross-decoding}: hard (the ancilla readouts of the fold
measurements), soft 1 and soft 2 (the two groups of soft detectors, from the rounds on the quotient), and the window (the growth step and
the first round on the Gross code).}
\label{fig:blocks}
\end{figure}

The circuit has the following stages, shown in \Cref{fig:blocks}.
\begin{enumerate}[nosep]
\item \emph{Injection.} We prepare one physical qubit in the $T$-type magic state, and use a unitary encoding circuit, as in Refs.~\vcite{Gidney_arXiv_2024_cultivation,Sahay_PRXQ_2026_fold_cultivation}, to map it into the tracked logical qubit of the quotient, with the other seven logical qubits in their parked states.
\item \emph{Checks.}  The operator $e^{-i\pi/4}U$ of \Cref{sec:gross-codes} is measured four times in two pairs, interspersed by syndrome extraction rounds. 
Each measurement uses a separate ancilla of seven qubits prepared in a GHZ state. After the ancilla is disentangled,
we read one qubit as the outcome and the other six serve as flags.  As in the pipelining of Ref.~\vcite{Sahay_PRXQ_2026_fold_cultivation}, the GHZ states are prepared ahead of time and disentangled in parallel with the operations on the data, to reduce unnecessary waiting time. The syndrome extraction circuit was found via brute-force search. 
\item \emph{Growth.}  The quotient occupies one sheet of the Gross code.  The qubits of the other two sheets
are prepared in Bell pairs, as in $\Grow$.
\item \emph{Rounds on the Gross code.} We perform four rounds of syndrome extraction using the schedule of
Ref.~\vcite{Bravyi_Nature_2024_bb_codes}.  It is the layer-by-layer lift of the schedule used on the quotient.
\item \emph{Readout.}  As in the main text, we end the circuit with a noiseless readout of every check of the Gross code and of the copies
of the parked logical operators.
\end{enumerate}
Stages 1 and 2 form $K$ of the main text. 

\paragraph*{Noise --- }  We use circuit-level depolarizing noise with idling, with a single strength $p=10^{-3}$: a
one-qubit depolarizing channel of strength $p$ after every one-qubit gate, a two-qubit depolarizing channel of
strength $p$ after every two-qubit gate, a flip with probability $p$ after every reset and of every measurement
outcome, and a one-qubit depolarizing channel of strength $p$ on every idle qubit in every gate step.  A
controlled-$S^{\pm1}$ gate is followed by a two-qubit depolarizing channel. We comment on one deviation from standard practice: instead of a three-qubit channel, a $CCZ$ gate on an ancilla qubit $g$
and data qubits $u,v$ is followed by two two-qubit depolarizing channels, on $(u,v)$ and on $(g,u)$. Apart from this convention for the three-qubit gate, this is the uniform depolarizing model
(SD6) of Ref.~\vcite{Sahay_PRXQ_2026_fold_cultivation}, which applies a three-qubit depolarizing channel after a
$CCZ$ gate. Our convention was chosen to have the proxy and full non-Clifford simulations match up as closely as possible. It gives a total error probability of about $2p$ per $CCZ$ gate instead of $p$, so we expect this noise model to be harsher in a very, very mild sense.

\paragraph*{Clifford proxy --- }  The Clifford proxy of the circuit has the same gate steps and the same noise channels
at the same locations.  The injected state is replaced by an eigenstate of $Y$ and the controlled gates of the check
by controlled Pauli gates, with no $T^\dagger$ on the ancilla.

\subsection{Simulation}
\label{sec:gross-simulation}

\paragraph*{Clifford proxy --- }  The proxy circuit is a stabilizer circuit and is sampled with
stim~\vcite{Gidney_Quantum_2021_stim}.  Direct Monte Carlo sampling was costly at the logical error rates of
interest, so we use stratified sampling in the spirit of Ref.~\vcite{Beverland_arXiv_2025_fail_fast}. In particular, we sampled fault sets at
fixed numbers of faults, with the contributions to the failure rates summed over these strata with their exact
weights~\vcite{Trout_NJP_2018_ion_trap_surface_code}.  The estimate is a sum over strata of failure counts with known weights, and each count, being a number of rare
independent failures, is close to Poisson; we therefore use the intervals of
Ref.~\vcite{Fay_StatMed_1997_gamma_intervals} for a weighted sum of independent Poisson counts.

\paragraph*{Full non-Clifford simulation ---}  The whole noisy circuit was also sampled directly with xtim~\vcite{Kim_xtim,Kim_arXiv_2026_extended_dem}.  Each shot
that passes the postselection rule (\Cref{sec:gross-decoding}) was decoded the way it would have been in an experiment. We then applied the decoder's correction and evaluated the fidelity
of the resulting $144$-qubit state against the ideal encoded state. We considered a shot an error if the fidelity fell below $0.999$.  
We note that the stratified sampling used for the proxy did not carry over to the full non-Clifford simulation, as it relied on faults having definite detector patterns, which does not hold for the non-Clifford simulation. This forces a direct sampling method.  One consequence is that decoder settings and postselection strategies were explored
mostly on the Clifford proxy, as we could test far fewer variants on the full circuit.

\subsection{Decoding and postselection}
\label{sec:gross-decoding}

\paragraph*{Detector classes --- }  The circuit has $779$ detectors. The exact number is not that interesting, more important is that we divide these detectors into four classes relevant to decoding and postselection. \Cref{fig:blocks} marks where the
first three arise in the circuit.  We had $28$ \emph{hard} detectors, which were the ancilla readouts of the four check measurements, outcomes and flags. We had $96$ \emph{soft} detectors, which were the detectors in the two syndrome rounds on the quotient, in a first group of $48$ after the first pair of check measurements and a second group of $48$ after the second pair.  The
\emph{window} consisted of the $72$ detectors after these, whose measurements were complete and before the second round on
the Gross code began, i.e. those of the growth step and of the first round.  The remaining $583$ detectors came from the later Gross code syndrome extraction rounds and the final readout.

\paragraph*{Decoder.}  We decoded with Relay-BP~\vcite{Muller_arXiv_2025_relay_bp} on the detector error model of the whole circuit, which included hard detectors  (in case of cancelling faults).  We discarded shots for which
Relay-BP did not converge, which counted towards our spacetime volume overhead.  We ran a first leg of $80$ iterations with uniform memory strength $0.1$, followed by up to $300$ further legs of
$60$ iterations each, with the memory strength of every variable drawn uniformly at random from $[-0.24,0.66]$ in
each leg; the decoder stopped after $10$ legs had converged and returned the solution of lowest weight.  We chose
these settings by comparing variants on the Clifford proxy, starting from those of
Ref.~\vcite{Muller_arXiv_2025_relay_bp} for the Gross code.

\paragraph*{Postselection rule --- }  A shot of the circuit with its non-Clifford gates was kept if
\begin{enumerate}[nosep]
\item no hard detector fired;
\item no soft detector of the first group fired;
\item at most six soft detectors of the second group fired;
\item Relay-BP converged; and
\item fewer than four of the error mechanisms in the decoder's correction touched a detector of the window.
\end{enumerate}
In this rule the first group of soft detectors is thus in effect treated as hard; it is tolerated only in the rule
for the proxy (the nomenclature comes from our initial run of the Clifford proxy).  Conditions 1--3 are parities of measurement outcomes and can be evaluated as the measurements arrive, without
decoding. We note that conditions 1--3 are in fact empirically found. Condition 5 is the \emph{window rule} of the main text, and has a bit of a more reasoned origin. In particular, logical errors that act around the growth step are inherited from
the $[[48,8,4]]$ code and can be as light as its logical operators, while later ones must have the weight of a
logical operator of the Gross code. The former class of errors we expect to be concentrated in the window, and thus we more postselected on this window specifically.   The rule took the place of the
complementary gap that is usually applied after the
escape~\vcite{Gidney_arXiv_2024_cultivation,Sahay_PRXQ_2026_fold_cultivation}. Of course the complementary gap is also an excellent way to postselect -- our choice was made after comparing the error gain vs spacetime volume increase for each postselection method. In particular, we did tried the complementary gap, with forced Relay-BP decodes into
the opposite logical class~\vcite{Wills_arXiv_2026_forced_gap} on the Clifford
proxy. The main issue that arose was that the forced decode failed to converge on about half of the failures. In contrast, the window count easily separated failures from ordinary shots at no extra decoding.

\paragraph*{Proxy postselection --- } As mentioned in the main text, we tuned the Clifford and non-Clifford cases separately. Postselection on the Clifford proxy used a different rule: we required that at most five of the
$96$ soft detectors fired, in either group, conditions 1, 4 and 5 held, and a flag of two further decoder runs, (described below) found no lighter correction of the opposite logical class. These rules gave logical errors of $\sim 10^{-3}$ when applied directly to the non-Clifford circuit, leading to our retuning for that case.

\paragraph*{Flags --- } Flags, mentioned earlier, referred to further decoding runs. Here we return to the discussion of the non-Clifford circuit. For each run, we decoded kept shots five more times on the same detector pattern: three times with the
settings above and other seeds for the random draw of memory strengths, once with a larger ensemble ($1000$ legs, stopping after $50$ converged solutions), and once with other memory strengths (uniform strength $0.3$, interval $[-0.5,0.9]$). These other runs formed the \textit{flags}. In particular, we would discard the shot if one of these runs converged to a correction of strictly lower weight that left a state in a different class.  

\paragraph*{Clifford vs non-Clifford --- } We briefly remark on the difference between the Clifford proxy and the full non-Clifford circuit. The two rules share the decoder settings and the window threshold.  The essential difference is condition 2, which was arrived at empirically by inspecting failed shots of the full circuit.

\paragraph*{Spacetime volume.}  The volume is the expected number of active qubits times gate steps per delivered
state, in the convention of Ref.~\vcite{Sahay_PRXQ_2026_fold_cultivation}, with a shot abandoned at the gate step in
which it first violates one of conditions 1--3.  The acceptance rate for the non-Clifford runs was $0.157$.

\section{Other cultivatable codes}
\label{sec:other-codes}

As emphasized in the main text, the main result of this work is not just cultivating in the Gross code, but rather a general recipe for finding cultivatable codes.  \Cref{tab:other-codes} lists further pairs of a
code and an odd-degree quotient that admits a magic-state check, found among two-block group-algebra codes (\Cref{sec:two-block}) and
among the mitten codes of Ref.~\vcite{Bhardwaj_arXiv_2026_high_rate_processors}.  In each, the magic check is built from a
fold-transversal gate \vcite{Breuckmann_arXiv_2022_fold_transversal}. However, we emphasize that any source of magic~\vcite{Breuckmann_arXiv_2022_fold_transversal,Breuckmann_CMP_2026_cups_gates,Chang_arXiv_2026_magic_surgery} on the quotient code will do. The check matrices of all codes will be made available in the repository~\vcite{Lee_quotient_cultivation_repo}. However, we leave end-to-end circuit design and simulation to future work.

We note that the \emph{cap} listed in the table is the least weight of a logical operator that changes the tracked qubit undetected, with the other logical qubits ignored.  We give it in two conventions: counting an error on one gate of the fold, including a two-qubit $CZ$, as weight one (first value), and counting every qubit separately (second value). Finally, we note that in principle some of these quotients admit several independent fold checks, and so could be used to cultivate several magic states in the same block, in the sense of
Refs.~\vcite{Sullivan_arXiv_2026_injection,Yu_arXiv_2026_addressable_cultivation,Butt_inprep_parallel_embedding}; we do not pursue this here.

\begin{table}[h]
\centering
\caption{Further pairs of a code and an odd-degree quotient with a fold check.  Groups are those of the
two-block presentation; $w$ is the check weight of the quotient, $h$ the degree.  All lifts are strict except the
mitten pair, whose quotient has checks of weight 5 and 7 under checks of weight 9.  Caps are for one tracked
logical qubit (see text); in the last row they are those of $[[30,4,4]]$ and of $[[90,12,6]]$, in that order.}
\label{tab:other-codes}
\resizebox{\textwidth}{!}{%
\begin{tabular}{llllccl}
\hline
quotient & cover & groups & $w$ & $h$ & cap & fold checks in the repository \\
\hline
$[[30,6,5]]$ & $[[90,14,9]]$ & $\mathbb Z_{15}\leftarrow\mathbb Z_3\times\mathbb Z_{15}$ & 8 & 3 & 5 / 5 & one \\
$[[42,6,6]]$ & $[[126,6,14]]$ & $\mathbb Z_{21}\leftarrow\mathbb Z_{63}$ & 6 & 3 & 5 / 6 & two, on distinct folds \\
$[[30,2,6]]$ & $[[90,2,13]]$ & $\mathbb Z_{15}\leftarrow\mathbb Z_{45}$ & 8 & 3 & 6 / 6 & one; self-dual \\
$[[40,8,3]]$ & mitten $[[200,40,12]]$ & $C_4\times C_2\leftarrow C_4\times D_{10}$ & 5, 7 & 5 & 3 / 3 & two \\
$[[30,4,4]]$ & $[[90,12,6]]\leftarrow[[270,12,16]]$ & $\mathbb Z_{15}\leftarrow\mathbb Z_{15}\times\mathbb Z_3\leftarrow\mathbb Z_{45}\times\mathbb Z_3$ & 6 & 3, 3 & 4 / 4, 6 / 8 & two on $[[30,4,4]]$, their lifts on $[[90,12,6]]$ \\
\hline
\end{tabular}}
\end{table}

\twocolumngrid

\end{document}